\pdfoutput=1
\def\includeappendices{}

\documentclass[sigplan,10pt,nonacm]{acmart}
\setcopyright{cc}
\setcctype{by-nc-nd}

\usepackage{booktabs}
\usepackage{todonotes}
\usepackage{caption}

\usepackage[vlined,ruled,linesnumbered,noresetcount]{algorithm2e}
\DontPrintSemicolon
\usepackage{subcaption}
\SetAlgoHangIndent{0pt}
\let\oldnl\nl \newcommand{\nonl}{\renewcommand{\nl}{\let\nl\oldnl}}

\usepackage{cleveref}

\usepackage{tikz}
\usetikzlibrary{shapes.geometric, arrows}

\usepackage{multicol}
\usepackage{multirow}
\usepackage{graphicx}
\usepackage{schemata}
\usepackage{moresize}
\usepackage{makecell}
\usepackage{tablefootnote}
\usepackage{nicematrix}
\usepackage{lscape}
\usepackage{enumitem}

\usepackage{nicefrac}
\usepackage{tabularx}
\usepackage{tabularray}
\UseTblrLibrary{varwidth}
\UseTblrLibrary{booktabs}
\usepackage{tblr-extras}
\UseTblrLibrary{caption}
\NewColumnType{H}[1]{>{\iffalse}c<{\fi}@{}}

\usepackage{threeparttable}
\usepackage{newfloat}
\DeclareFloatingEnvironment[placement={!ht}]{myalgo}
\newtheorem{assumption}{\textbf{Assumption}}

\usepackage[vlined,ruled,linesnumbered,noresetcount]{algorithm2e}
\DontPrintSemicolon

\SetCommentSty{mycommentfont}
\SetAlFnt{\footnotesize}
\SetAlgoNlRelativeSize{-3}
\crefalias{AlgoLine}{line}

\newcommand{\alref}[1]{\NlSty{\ref{#1}}}
\newcommand{\lref}[1]{line~\NlSty{\ref{#1}}}

\newcommand{\llref}[2]{lines~\NlSty{\ref{#1}}--\NlSty{\ref{#2}}}

\SetKw{Await}{await}
\SetKw{Goto}{goto}

\SetKw{CAS}{CAS}
\SetKw{DCAS}{DCAS}
\SetKw{FAS}{FAS}
\SetKw{FAA}{FAA}
\SetKw{FAF}{FA\ensuremath{\phi}}
\SetKw{OPODISdFAF}{OPODISdetectable-FA\ensuremath{\phi}}
\SetKw{dFAF}{detectable-FA\ensuremath{\phi}}
\SetKw{dFAI}{detectable-FAI}
\SetKw{dFAD}{detectable-FAD}
\SetKw{dFAS}{detectable-FAS}
\SetKw{dCAS}{detectable-CAS}
\SetKw{dWrite}{detectable-Write}
\SetKw{RGI}{ResolveGlobalInfo}
\SetKw{FPdFAF}{FP-detectable-FA\ensuremath{\phi}}
\SetKw{SPdFAF}{SP-detectable-FA\ensuremath{\phi}}
\SetKw{Write}{Write}
\SetKw{FAO}{FAO}
\SetKw{FAI}{FAI}
\SetKw{FASAS}{FASAS}
\SetKw{Decide}{Decide}
\SetKw{OPODISresolve}{OPODISresolve}
\SetKw{resolve}{resolve}
\SetKw{recover}{recover}
\SetKw{sAdd}{add}
\SetKw{sContainsUnlocked}{contains}
\SetKw{sClearUnlocked}{clear}
\SetKw{sGetSetUnlocked}{getSet}
\newcommand{\lin}{linearizability}

\newcommand{\op}{\ensuremath{op}}

\SetKw{KWTrue}{\small{true}}
\SetKw{KWFalse}{\small{false}}

\SetKwBlock{Loop}{loop}{end loop}
\SetKw{Int}{int}
\SetKw{Bool}{Boolean}
\SetKw{Array}{array}
\SetKw{Of}{of}
\SetKw{Const}{const}
\SetKw{Define}{Define}
\SetKw{Init}{init}
\SetKw{Goto}{goto}
\SetKw{Await}{await}
\SetKw{Break}{break}
\SetKw{True}{true}
\SetKw{False}{false}
\SetKw{Cont}{continue loop}
\SetKw{Local}{local}
\SetKw{Shared}{shared}
\SetKw{Null}{null}
\SetKw{Swap}{FAS}
\SetKw{CAS}{CAS}
\SetKw{Refto}{ref to}
\SetKwData{Side}{side}
\SetKwData{Left}{left}
\SetKwData{Right}{right}
\SetKwData{Other}{other}
\SetKw{Await}{await}
\SetKw{Goto}{goto}

\newcommand{\Am}{\ensuremath{\mathcal{A}}}
\newcommand{\Tm}{\ensuremath{\mathcal{T}}}
\newcommand{\Rm}{\ensuremath{\mathcal{R}}}
\renewcommand{\S}{\ensuremath{\mathcal{S}}}

\SetKw{Retire}{retire}
\SetKw{Read}{read}
\SetKw{FAIfull}{Fetch-And-Increment}
\SetKw{Freeze}{freeze}
\SetKw{Recover}{Recover}
\SetKw{Enter}{Enter}
\SetKw{Exit}{Exit}
\SetKw{Barrier}{Barrier}

\newif\ifcolourdraft
\colourdrafttrue  

\ifcolourdraft

\else

\fi

\newcommand{\remove}[1]{}
\newcommand{\bc}[1]{\left\{ #1 \right\}}
\newcommand{\bg}[1]{\left< #1 \right>}

\makeatletter
\newcommand{\removelatexerror}{\let\@latex@error\@gobble}
\makeatother

\SetKwRepeat{RepeatFor}{repeat}{for}

\SetKwFunction{Reset}{Reset}
\SetKwFunction{BeginExecution}{BeginExecution}
\SetKwFunction{EndExecution}{EndExecution}
\SetKwFunction{Detect}{Detect}
\SetKwFunction{CheckpointEnter}{CheckpointEnter}
\SetKwFunction{CheckpointExit}{CheckpointExit}
\SetKwFunction{RecordArguments}{LogArguments}

\SetAlCapFnt{\small}

\ifdefined\includeappendices
\newcommand{\appref}[1]{\Cref{#1}}
\newcommand{\apprefs}[2]{\Cref{#1,#2}}
\else
\newcommand{\appref}[1]{the supplementary material}
\newcommand{\apprefs}[2]{the supplementary material}
\fi

\title[Faster Detectable Read-Modify-Write Objects for Persistent Memory]{A Faster Universal Construction of Detectable Read-Modify-Write Objects for Persistent Memory}
\titlenote{This is the extended version of a paper appearing in the Proceedings of the 32nd ACM SIGPLAN Annual Symposium on Principles and Practice of Parallel Programming (PPoPP~'27).}

\author{Kahbod Aeini}
\affiliation{\institution{University of Waterloo}
	\city{Waterloo}
	\country{Canada}}
\email{kaeini@uwaterloo.ca}

\author{Brianna Wang}
\affiliation{\institution{University of Waterloo}
	\city{Waterloo}
	\country{Canada}}
\email{b382wang@uwaterloo.ca}

\author{Wojciech Golab}
\affiliation{\institution{University of Waterloo}
	\city{Waterloo}
	\country{Canada}}
\email{wgolab@uwaterloo.ca}

\author{Neeraj Mittal}
\affiliation{\institution{The University of Texas at Dallas}
	\city{Dallas}
	\country{USA}}
\email{neerajm@utdallas.edu}

\acmConference[PPoPP '27]{ACM SIGPLAN Symposium on Principles and Practice of Parallel Programming}{March 20--24, 2027}{Salt Lake City, UT, USA}
\acmYear{2027}
\copyrightyear{2027}



\begin{document}
\begin{abstract}
Modern multiprocessors incorporate high-density persistent memories and disaggregated architectures to reduce capital costs, which imposes new challenges on the design and implementation of data structures.
In addition to synchronizing concurrent access by multiple threads, the data structures must also recover from inconsistencies that arise from the loss of state in volatile layers of the memory hierarchy during crash failures.
Fault-tolerant realizations of atomic read-modify-write primitives are increasingly recognized as important building blocks of such structures, and have been implemented in several earlier works.
In this paper, we extend the lock-based generic construction of Fetch-And\mbox{-}$\phi$ primitives by Dhoked, Fahmy, Golab, and Mittal (OPODIS'24) by integrating a fast path that leverages hardware transactional memory.
Our experimental evaluation on an Intel multiprocessor demonstrates significant speedups, especially in the oversubscribed regime where conventional lock-based solutions are inferior to non-blocking alternatives.
\end{abstract}
\maketitle

\section{Introduction}

Main memory is increasingly becoming a constrained resource due to the rapid growth of data-intensive workloads, notably in the domains of machine learning and artificial intelligence.
In response to this trend, the past decade has seen significant advances in memory technologies and interconnect architectures, leading to the commercialization of persistent memory by Intel and the standardization of the Compute Express Link (CXL).
Persistent memory improves memory density by replacing conventional charge-based memory cells with alternative storage media, such as phase-change memory.
Disaggregation further increases available capacity by allowing processors to access memory devices over the system expansion bus, including externally attached resources.
Although persistent and disaggregated memories are largely driven by the need to lower infrastructure costs for hyperscale cloud and AI service providers, they also confer persistence across system failures, including power loss.
As a consequence, they introduce a novel failure mode---computation failing independently of data---that fundamentally complicates the design, implementation, and verification of algorithms and systems.

Recovering data stored in persistent or disaggregated memory following a system-wide failure requires repairing partially completed operations, such as insertions, updates, and deletions performed on complex data structures.
At a high level, this challenge can be addressed using traditional recovery mechanisms developed for database systems, which record redo or undo information during normal execution and subsequently use this information to either complete or roll back interrupted operations after a failure.
However, the direct application of these legacy techniques exposes performance limitations.
Conventional database recovery schemes are built around relatively slow secondary storage, whereas modern persistent and disaggregated memory technologies offer substantially lower access latencies while supporting high degrees of parallelism across multiple processing cores.
Consequently, recent years have witnessed the emergence of recoverable data structures specifically designed for modern memory hierarchies, resulting in a diverse landscape of solutions ranging from manually crafted data structures~\cite{fhmp18,second} to software transactional memories (STMs)~\cite{trinquad,cocci25nvhalt} and universal constructions (UCs)~\cite{combper}.

This paper focuses on \emph{detectable} objects, introduced by Friedman, Herlihy, Marathe, and Petrank~\cite{fhmp2017detect,fhmp18}, which provide not only recoverability but also the ability to resolve the status of specific operations interrupted by a failure.
Such objects serve as valuable building blocks for higher-level recoverable abstractions, simplifying their design, implementation, and verification.
For example, Ben{-}David, Blelloch, Friedman, and Wei~\cite{delayfree} use a detectable compare-and-swap primitive to implement \emph{capsules}---sections of code that are re-executed safely after a crash---and build several lock-free data structures on top of them; Dhoked, Fahmy, Golab, and Mittal~\cite{detobj} construct a queue-based recoverable mutual exclusion lock from a detectable Fetch-And-Store object; and Moridi, Wang, Cui, and Golab~\cite{dss2} solve producer--consumer synchronization using a detectable queue.
At the same time, because detectable objects often reside on the critical path of common data-structure operations, their implementations must be optimized heavily for performance.

We focus on detectable synchronization objects that support fundamental read-modify-write (RMW) primitives, including compare-and-swap (CAS), fetch-and-store (FAS), and fetch-and-add (FAA), which are widely used to synchronize operations on more complex in-memory data structures.
Existing approaches based on software transactional memory or universal constructions are often unnecessarily heavyweight in this setting, as they are designed to support complex operations involving multiple memory accesses across several memory locations, such as updates to balanced search trees.
In contrast, manually crafted solutions are scarce in this region of the design space and have largely focused on conditional synchronization primitives, such as CAS,
	leveraging algorithmic principles that do not readily extend to unconditional primitives such as FAS and FAA.

The main contributions of this paper are as follows:
\begin{itemize}[leftmargin=*,noitemsep,topsep=6pt]
	\item Building on the lock-based universal construction of detectable RMW primitives by Dhoked, Fahmy, Golab, and Mittal \cite{detobj},
		  we present a novel construction that leverages hardware transactional memory (HTM) to boost performance under low contention.
		  The new algorithm carefully synchronizes the HTM-based fast path with the lock-based slow path to maintain safety.
\smallskip
	\item We implement the algorithms on an Intel Optane testbed and compare against several alternatives: the lock-based constructions from \cite{detobj},
		  an HTM-enabled persistent transactional memory \cite{cocci25nvhalt}, a persistent multi-word swap \cite{pmwcas}, recoverable lock-free locks \cite{rlfl},
		  and flat combining \cite{combper,rfcomb}.
		  Our novel construction achieves higher peak throughput than \cite{detobj} and yields stable throughput even when the system is oversubscribed.
		  We also demonstrate performance gains against the general techniques \cite{cocci25nvhalt,pmwcas,rlfl,combper,rfcomb}.
\end{itemize} 

\section{Background and Model Overview}\label{sec:prelim}

We consider an asynchronous shared memory multiprocessor with up to $N$ processes (or threads).
The shared memory is \emph{persistent}, meaning that in-memory data can survive computation in the event of a failure.
We consider \emph{system-wide failures}, which cause all processes to halt, and erase all data in volatile layers of the memory hierarchy (CPU registers and cache).
One of the fundamental and widely-studied problems in this model is the implementation of data structures (also called objects) that are both concurrent and \emph{recoverable}, meaning that they preserve their fundamental safety property despite the inconsistencies that may arise as a result of system-wide failures.
We focus specifically on \emph{detectable}~\cite{fhmp2017detect,fhmp18} data structures, which expose specialized facilities for resolving the outcomes of operations interrupted by a crash.
Such objects are increasingly recognized in systems research as key building blocks of software applications for emerging memory hierarchies (e.g., see \cite{lupin}).

In recent work \cite{tracking,nesting,upperlower,delayfree,rdswap,rfdaa,rfcomb}, detectability is interpreted in the context of a crash-restart failure model where a process either resumes or restarts its execution and attempts to resolve its \emph{own} operation.
This implies that some form of identity survives system-wide crashes, in our case a \emph{logical identifier} in the set $\{1, 2, \ldots, N\}$.
Independently, the operating system assigns physical process identifiers that need not be consecutive or preserved across crashes.
In our work, a crashed process can only restart from the beginning, which avoids relying on non-standard hardware and software features such as persistent call stacks and page tables.

We consider two cases of the system-wide crash-restart model.
In \emph{centralized recovery}, a special recovery procedure is executed in a critical section before any process restarts.
This typically occurs in the main thread of a program where the ``processes'' are in fact the worker threads spawned by the main thread.
In \emph{independent recovery}, processes also fail together but can be restarted at different times and are individually responsible for addressing any inconsistencies caused by the crash.
This occurs in a collection of separate processes running on the same host.
Prior work (e.g., \cite{gr:rme,detobj,cw:rmermr1,cgw:rmermr2}) has also considered the \emph{independent failure} model, where one process may crash while others continue execution (e.g., in CXL 3.0 systems), which necessitates independent recovery.

We realize detectability in the crash-restart model by extending the shared object's sequential specification using a \resolve{} method that returns the signature and return value of the last operation applied by a process \cite{dss,dss2}.
Additionally, \resolve{} can return a disambiguation tag, such as a sequence number or persistent pointer, that is passed to operations by an application when the signature is otherwise insufficient to distinguish multiple operation invocations.
To define the safety property of a shared object under concurrent access, we pair the augmented sequential specification with \emph{strict linearizability} \cite{sven}---the illusion that all operations take effect between their invocation and response, except that an operation interrupted by a crash must take effect either before the crash or never.
Strict linearizability is a deliberate design goal, which is the strongest among the correctness conditions that do model crashes. It settles the fate of an interrupted operation at the crash: one that has not taken effect by then never does, so \resolve{} merely reports the outcome, which is never invalidated later. Weaker conditions either do not account for processes that restart under the same identifier, as durable linearizability~\cite{durablelin}, or allow an interrupted operation to take effect after the crash, as both durable and recoverable linearizability~\cite{berry}, and NRL~\cite{nesting} relies on the system to resume the interrupted operation on the process's behalf, which commodity systems do not support. Strict linearizability by itself implies durability -- every operation that took effect survives all later crashes -- and, paired with the augmented sequential specification, it yields detectability (see \Cref{sec:universal}).

For correctness of the concurrent objects introduced in this paper, we assume in some cases that a process must call \resolve{} upon recovering from a crash, and retry as many times as necessary for such a call to complete (see \appref{sec:model}).
For example, this is required if the process had a pending operation (other than \resolve{}) at the time of failure.
The requirement is imposed on the software application, not on the hardware or operating system.

Our model of the memory hierarchy is inspired by commodity Intel systems with Optane persistent memory, as well as future CXL-based systems where computation may similarly fail independently of memory.
We assume the cache layer is volatile, and that programs use explicit \emph{persistence barriers} (denoted by $PERSIST$ in our pseudocode) to flush or write back dirty cache lines to the persistent memory, as well as to order writes.
In addition, we assume that the hardware may spontaneously flush any cache line at any time, for example due to eviction.
As in several prior works \cite{second,cocci25nvhalt,trinquad,logging}, we leverage the property of Intel systems that the order of writes to the \emph{same cache line} is automatically preserved in persistent memory, meaning that a ``younger'' store can never pass an ``older'' one. 

Our algorithm implements a fast path that leverages hardware transactional memory.
The interface is modeled after Intel's Transactional Synchronization Extensions (TSX), and comprises three primitives: \FuncSty{TXN\_START()} starts the transaction,
\FuncSty{TXN\_ABORT()} aborts it explicitly, and \FuncSty{TXN\_COMMIT()} attempts to commit it.
If a transaction aborts at any time, it is \emph{rolled back} to its start point and the return value of \FuncSty{TXN\_START()} indicates that an abort occurred.
We assume that transactions cannot execute persistence barriers since cache line flushes, and in some cases (e.g., Intel Cascade Lake) even cache line writebacks, invalidate the cache line and cause an abort.
This restriction combined with the possibility of spontaneous flushes (between the commit point and subsequent persistence barriers) makes it inherently challenging to control the persistence order of stores applied by a transaction that touches multiple cache lines.

The time complexity of lock-based synchronization algorithms is often quantified using the remote memory references (RMRs) metric, which counts all memory accesses that cannot be resolved locally.
For a cache-coherent multiprocessor, this includes reads that incur cache misses as well as writes that invalidate remote cache lines.

\section{Related Work} \label{sec:related}

With the emergence of byte-addressable persistent memory (pmem)~\cite{condit,pmemprog,pmdk}, there has been a surge of research endeavors focused on designing algorithms that leverage the unique properties of this technology.
Pmem offers the essence of recoverability by allowing data to persist across system failures, but it also introduces challenges in terms of ensuring consistency and durability~\cite{persistency,wsp}.
Recoverable objects and algorithms have been a focal point of research in this area~\cite{berry,durablelin,nesting,robem,recon,dss}, as they provide a framework for designing systems that can recover from failures without losing data or compromising consistency.

A system-wide crash failure destroys the contents of CPU registers, including the register that holds the return value of an operation interrupted by the crash. This technicality complicates the design of recoverable algorithms: upon recovery, a process may be unable to determine whether its interrupted operation on a data structure took effect, let alone what response it produced. The concept of \textit{detectable} algorithms, introduced by Friedman, Herlihy, Marathe, and Petrank~\cite{fhmp2017detect,fhmp18}, compensates for precisely this loss: a detectable object allows each process to determine, after a crash, whether its interrupted operation took effect and to recover that operation's response, thereby simplifying the design of higher-level recoverable algorithms~\cite{nesting,delayfree,dss,dss2,jjj:disc23,detobj,tracking}.

Li and Golab~\cite{dss} introduced the notion of \textit{Detectable Sequential Specification} (DSS), which provides a formal framework for reasoning about the correctness of detectable algorithms. Later, Moridi, Wang, Cui, and Golab~\cite{dss2} introduced \textit{Unified Detectable Sequential Specification} (UDSS), which extends the DSS framework to encompass a wider range of algorithms and data structures. These frameworks have been instrumental in guiding the design and analysis of detectable algorithms for persistent memory.
Two alternative formalizations of detectability are also worth noting. Jayanti, Jayanti, and Jayanti~\cite{jjj:disc23} gave a method-based formulation that, like DSS and UDSS, specifies the recovery interface as part of the object's sequential specification, and used it to construct durable writable load-linked/store-conditional and compare-and-swap objects that admit dynamic joining. Attiya, Ben{-}Baruch, and Hendler's \emph{nesting-safe recoverable linearizability} (NRL)~\cite{nesting} instead assumes that upon restart the system invokes a recovery routine on behalf of the interrupted operation, with the same arguments as the original invocation; the routine completes the operation, so operations may take effect after a crash, and an interrupted operation that did not take effect before the crash is required to take effect during its recovery -- even an operation interrupted immediately after its invocation, whose recovery routine simply executes it from scratch. Under the specification-based formulations, in contrast, an interrupted operation is resolved after the fact and may be abandoned without ever taking effect. We adopt UDSS in this paper because it cleanly separates detectability from concurrency control and is compatible with strict linearizability, which is the strongest of the relevant correctness conditions.

Correct recovery hinges on the gap between the moment an operation's effect becomes \emph{visible} in volatile memory and the moment it becomes \emph{durable} in pmem: a cache-line flush may lag the corresponding store arbitrarily, so a crash can erase an update that other threads have already seen.
Izraelevitz, Mendes, and Scott~\cite{durablelin} capture this gap at the level of correctness conditions: \emph{durable linearizability} requires the effect of every completed operation to survive a crash, while its \emph{buffered} variant allows the recovered state to reflect only a prefix of the operations that took effect, trading durability for fewer flushes.
On the verification side, several works pair each operation's linearization point with a second, later \emph{persistence point} at which its effect becomes durable~\cite{verifpersist,pathdl}; these techniques target durable linearizability, under which an operation that has linearized may still be lost to a crash.
Our treatment avoids maintaining two points per operation: we place the linearization point itself at the first persist of the operation's record, so that linearization and durability coincide by construction.
An operation's volatile writes may precede its linearization point, but our algorithms guarantee that no process observes them before the operation linearizes; consequently the construction satisfies full strict linearizability -- no completed operation is ever lost, every operation that linearizes before a crash remains durable after it, and no operation takes effect during or after recovery.

A growing body of work develops concrete constructions of detectable objects. Ben{-}David, Blelloch, Friedman, and Wei~\cite{delayfree} introduced wait-free detectable comparison primitives by partitioning programs into \emph{capsules} that are checkpointed at boundaries, yielding a delay-free CAS suitable for lock-free recovery. Attiya, Ben{-}Baruch, Fatourou, Hendler, and Kosmas~\cite{tracking} developed a tracking-based generic transformation that adds detectability to lock-free data structures using only read, write, and CAS. Guerraoui, Kogan, Marathe, and Zablotchi~\cite{gkmz:mcas} designed an efficient multi-word compare-and-swap that requires only $k{+}1$ CAS instructions per $k$-CAS in the uncontended case and supports persistence with just two fences per operation; Wang, Levandoski, and Larson's PMwCAS~\cite{pmwcas} is a closely related, practically oriented implementation used in non-volatile indexing. Lehman, Attiya, and Hendler~\cite{rdswap} contributed a detectable self-implementation of Fetch-And-Store, while Rusanovsky, Attiya, Ben{-}Baruch, Gerby, Hendler, and Ramalhete~\cite{rfcomb} adapted the flat-combining paradigm to non-volatile memory, where a single combiner process applies and persists batches of operations on behalf of other processes, yielding detectable persistent data structures.
Fatourou, Kallimanis and Kosmas improved on this design by applying a collection of performance-oriented design principles and also extending the combining paradigm to support wait-freedom \cite{combper}.
The most direct predecessor of our work is Dhoked, Fahmy, Golab, and Mittal's RMR-efficient construction of detectable read-modify-write objects from a recoverable mutex~\cite{detobj}.
Closest to our use of hardware transactions, Coccimiglio, Brown, and Ravi's NV-HALT~\cite{cocci25nvhalt} is a persistent transactional memory that integrates locks with hardware transactions, similarly to our algorithms; it is one of the baselines in our experimental evaluation (\Cref{sec:experiments}).

Our construction uses a recoverable mutual exclusion (RME) lock as a building block; RME was introduced by Golab and Ramaraju~\cite{gr:rme}, who gave the first $O(\log N)$-RMR algorithm under independent failures. Dhoked, Golab, and Mittal~\cite{rme:mod} subsequently showed how RME locks can be constructed modularly from simpler primitives under the system-wide failure model, achieving constant RMR complexity, and several other works develop RME algorithms with tight complexity bounds, fairness properties, or adaptivity to small failure counts~\cite{dhomit:adaptiverme,jjj:locks,gh:rme2,jjj:sublog,cgw:rmermr2,cw:rmermr1}. In a complementary line of work, Ben{-}David, Blelloch, and Wei~\cite{lockfreelock} showed how lock-based programs can be transformed into lock-free ones, which inherently tolerate even permanent process crashes, and Attiya, Fatourou, Kosmas, and Wei~\cite{rdtlock} recently brought this idea to the persistent memory setting with the first recoverable lock-free lock.

Several libraries and frameworks aim to simplify the development and deployment of persistent algorithms. Intel's Persistent Memory Development Kit (PMDK)~\cite{pmdk} provides low-level support for byte-addressable persistent memory and is the foundation on which our implementation is built. The FliT library of Wei, Ben{-}David, Friedman, Blelloch, and Petrank~\cite{flit} eliminates redundant persistence fences by tracking which volatile writes still need to be flushed.
Finally, although orthogonal to detectability, Attiya, Fern{\'a}ndez Anta, Milani, Rapetti, and Travers~\cite{audit} recently studied \emph{auditable} shared objects, which expose the history of accesses by clients. Auditability can be thought of as a complementary form of introspection on operation history that shares with DSS the high-level idea of augmenting an object's interface with a dedicated meta-operation. 

\tikzstyle{sty} = [rectangle, rounded corners, minimum width=3cm, minimum height=0.5cm,text centered, draw=black, fill=gray!25]

\section{Results} \label{sec:results}

To the best of our knowledge, detectable constructions of Fetch-And-$\phi$ primitives for $N$ processes that achieve optimal RMR complexity in failure-free executions are presented only in \cite{detobj}, in three versions: two based on a recoverable mutual exclusion (RME) lock---with and without the critical section reentry (CSR) property (Fig.~2 of \cite{detobj})---and one based on a volatile lock (Fig.~3 of \cite{detobj}).
These differ in their failure models, recovery types, and RMR complexities; \Cref{tab:comparison} summarizes their properties.

Our construction likewise comes in an RME-lock variant and a volatile-lock variant (\Cref{sec:universal}), summarized in the last two columns of \Cref{tab:comparison}. Both variants trade off RMR complexity of recovery---achieving $O(k)$ RMRs for $k$ active participants instead of $O(1)$---for better throughput in the absence of failures (see \Cref{sec:experiments}).

Additional related work appears in \cite{rdswap}, which presents a partly wait-free construction of Fetch-And-Store with $O(N)$ RMR complexity, which is suboptimal in the realm of lock-based synchronization for persistent memory \cite{cw:rmermr1}.

\begin{table*}[ht]
\centering
\small
\setlength{\tabcolsep}{4.5pt}
\begin{tabular}{@{}l ccccc@{}}
    \toprule
                                      & \multicolumn{2}{c}{\cite{detobj} Fig.~2}
                                      & \cite{detobj} Fig.~3
                                      & \multicolumn{2}{c}{This work} \\
    \cmidrule(lr){2-3} \cmidrule(lr){5-6}
                                      & \multicolumn{2}{c}{(RME lock)}
                                      & (volatile lock)
                                      & (RME lock) & (volatile lock) \\
    \midrule
    Underlying RME lock               & no CSR        & CSR           & N/A       & no CSR        & N/A \\
    \cmidrule(l){2-6}
    Failure model                     & independent   & independent   & system-wide  & system-wide   & system-wide \\
    \cmidrule(l){2-6}
    Recovery type                     & decentralized & decentralized & centralized  & decentralized & centralized \\
\cmidrule(l){2-6}
RMR complexity (failure-free)     & $O(\frac{\log N}{\log \log N})$        & $O(\frac{\log N}{\log \log N})$        & $O(1)$       & $O(1)$        & $O(1)$ \\
    \cmidrule(l){2-6}
    RMR complexity (finite failures)  & $O(\frac{\log N}{\log \log N})$        & $O(\frac{\log N}{\log \log N})$        & $O(1)$
                                      & \makecell[c]{$O(k)$ for \resolve\\$O(1)$ for \textbf{det-FA$\phi$}}
                                      & \makecell[c]{$O(k)$ for \resolve\\$O(1)$ for \textbf{det-FA$\phi$}} \\
    \cmidrule(l){2-6}
    \makecell[c]{Speed-up over \cite{detobj} when \#threads $\leq$ \#cores}
    								  & ---           & ---           & ---
									  & \makecell[c]{up to $\sim$2$\times$ faster\\than \cite{detobj} Fig.~2}
                                      & \makecell[c]{up to $\sim$50\% faster\\than \cite{detobj} Fig.~3} \\
    \cmidrule(l){2-6}                 
    \makecell[c]{Stable performance when \#threads $\geq$ \#cores}  & no           & no           & no   & yes  & yes
     \\
    \bottomrule
\end{tabular}
\vspace{12pt}
\caption{Comparison of RMR-efficient Fetch-And-$\phi$ constructions for $N$ processes and $k$ active processes.}
\label{tab:comparison}
\end{table*}
 \section{Universal Construction} \label{sec:universal}

In this section, we present our universal construction of detectable Fetch-And-$\phi$ objects for persistent memory.

The construction comes in two variants that differ in exactly two properties: the lock used in the implementation, and whether recovery is performed individually or jointly (both referring to system-wide crash failures). The \emph{RME-lock variant} uses as its slow-path lock a starvation-free recoverable mutex~\cite{gr:rme}, which need not have the critical-section-reentry (CSR) property, and requires each process to invoke \resolve{} independently upon returning from a crash; recovery in this variant is therefore \emph{decentralized}.
 The \emph{volatile-lock variant} uses a volatile MCS lock~\cite{mcs} as its slow-path lock, and instead has a special recovery procedure that performs the global part of recovery on behalf of the entire system after each crash; recovery in this variant is therefore \emph{centralized}. The former suits independently restarted processes (\Cref{sec:prelim}), among which no process is designated to run recovery for the whole system; the latter suits a program whose main thread recovers before restarting its workers, and has the cheaper slow path (\Cref{sec:experiments}).

Our construction shares its high-level interface with \cite{detobj} but differs substantially in design. Its main new ingredient is a hardware-transactional-memory (HTM) \emph{fast path} for Fetch-And-$\phi$, backed by a lock-protected \emph{slow path} that is invoked when the fast-path transaction fails or is deliberately skipped. The \resolve{} operation is protected by the same recoverable mutex $RM$ as the slow path, which lets it safely access the shared coordination variables described below. The main design challenge is to make the two paths coexist without violating correctness or liveness; this coordination is handled through two shared synchronization variables introduced below, together with a sparse set structure that bounds the amount of work \resolve{} performs after a crash.

The state of the implemented object is stored in a shared register $S$, and the global register $Cnt$ counts the state transitions applied to $S$. Two shared variables synchronize the two paths. The register $dirtyP$ holds the id of the process whose fast-path update to $S$ has been committed but whose entry in $A$ has not yet been persisted, and $\bot$ when there is no such process; the boolean $anySlow$ is true while some process executes the body of the slow path of Fetch-And-$\phi$ or of \resolve{} inside the critical section of $RM$ (\llref{txn_phi:anyslowTrueSP}{txn_phi:anyslowFalseSP} and \llref{txn_phi:anyslowTrue}{txn_phi:anyslowFalse}). Each fast-path transaction opens by reading both variables and aborts if either indicates a conflict, and since both are in the transaction's read set, the transaction is also aborted by any subsequent write to them. A process that committed a fast-path update clears $dirtyP$ only with a CAS that succeeds if $dirtyP$ still holds its own id, so a delayed process can never clear an indicator that by then refers to a different process. A volatile flag $globalResolved$ is initialized to true and, residing in DRAM, is reset to false by every crash; the first resolver after each crash sets it back to true, and subsequent resolvers use it to skip the global-recovery step, which therefore runs exactly once after each crash and never before the first crash.
The variables $S$, $Cnt$, $dirtyP$, and $anySlow$ reside on the same cache line. This placement is a performance choice only: these variables are never persisted explicitly, and recovery never relies on their persisted values. Instead, \resolve{} maintains a persistent \emph{checkpoint} $\bg{ckS, ckCnt}$ on a cache line of its own, which records the state and transition count that recovery most recently installed; it is written only by \resolve{} and is the fallback that recovery uses when no newer per-process record exists.

Each process $p_i$ maintains an entry $A[i]$ that records information about its most recent Fetch-And-$\phi$ invocation, which \resolve{} uses to reconstruct the correct state after a crash. $NextOp$, $NextTag$, and $NextRet$ hold the operation signature, the caller-supplied tag, and the return value of the current invocation, i.e., the triplet that \resolve{} returns; the signature is a one-byte opcode identifying $\phi$ among the supported operations, the tag is 8 bytes wide so that it can hold a persistent pointer as well as a counter, and the return value is a value of the object's state and hence as wide as $S$ (8 bytes, the same single-word restriction as hardware RMW instructions). $PrevOp$, $PrevTag$, and $PrevRet$ (1, 8, and 8 bytes) hold the same three values for the process's previous completed invocation; they are needed because the $Next$ fields are overwritten before the current invocation takes effect and must be restored if it is interrupted. The one-byte checkpoint $C \in \{0, 1, 2, 3\}$ indicates how far the current invocation has progressed. The sequence number $Seq$ equals $u$ if $p_i$'s last intended update to $S$ was the $u$-th update to $S$ in the execution, and $PrevSeq$ is its value before the current invocation; both are 8 bytes wide, since \resolve{} identifies the most recent update by comparing sequence numbers across records (as described below), so sequence numbers must never wrap around. $Help$ (8 bytes, as wide as $S$) stages $p_i$'s intended new state for $S$ in case a crash occurs before the update is persisted, which is necessary because $S$ itself is never persisted, and the one-byte $HelpSeq$ is the parity of the corresponding sequence number. The combination of $Seq$ and $HelpSeq$ allows \resolve{} to determine whether the record of a mid-flight slow-path operation was \emph{sealed} before the crash -- that is, whether $Seq$, the last field written by an operation, had already been updated -- in which case its effect is re-installed, or not, in which case the operation is rolled back. Altogether the record occupies $7 \times 8 + 4 \times 1 = 60$ bytes (the four small fields need at most two bits each, but a byte-sized field is written with a single store), so it fits in one 64-byte cache line on our experimental platform (\Cref{sec:experiments}); in our implementation each record is aligned to a cache-line boundary (in fact to Optane's 256-byte internal block, which avoids false sharing between records). A single cache-line flush therefore persists all the fields of $A[i]$ together~\cite{second,cocci25nvhalt,trinquad,logging}, which is what allows the record to serve as the sole source of truth for recovery without any multi-location failure-atomicity support.

We define an \emph{execution session} as a maximal interval of the execution history that contains no crash step: the system begins its first session at startup, and every crash ends the current session and starts the next. A sparse set $participantSet$ (described in \appref{sec:sparse_set}) tracks the ids of processes that have invoked Fetch-And-$\phi$ at least once in the current session, so that \resolve{} iterates over \textit{active} participants rather than over all $N$ processes. We denote the number of active participants in the current session by $k$. Because $participantSet$ is persistent, it survives crashes; the first resolver in each new session clears the entries carried over from the previous session before any fresh registrations accumulate. Entries carried over from earlier sessions are never needed again, because the checkpoint $\bg{ckS, ckCnt}$ records the state installed by the most recent recovery: a record whose sequence number does not exceed $ckCnt$ is already reflected in the checkpoint and is ignored by the recovery scan. A volatile per-process boolean $isRegistered[i]$ (which is reset to false by every crash) lets each process avoid the registration cost on subsequent calls in the same session.

We now present the algorithm. \Cref{fig:uni:main} shows the shared variables and the principal operation of the universal construction, \dFAF{}; \Cref{fig:uni:helper} shows the two helper operations, the fast path (\FPdFAF{}, or FP-FA$\phi$ for short) and the slow path (\SPdFAF{}, or SP-FA$\phi$ for short); and \Cref{fig:uni:resolve} shows the \resolve{} operation. The main operations \dFAF{} and \resolve{} are executed by the application processes, while the helper operations are invoked only by \dFAF{}. The figures depict the RME-lock variant.

\begin{figure}[h!]
\AlFnt
\begin{flushleft}
		\textbf{Shared variables:}
		\begin{itemize}\remove{[leftmargin=5mm]}
			\item $S$: read/write register, initialized to the designated initial state $s_0$
			\item $Cnt$: read/write register, initialized to 0
			\item $dirtyP$: read/write register, initialized to $\bot$
\item $anySlow$: boolean read/write register, initialized to false
			\item $ckS$, $ckCnt$: read/write registers residing on a cache line of their own, initialized to $s_0$ and 0 (recovery checkpoint, written only by \resolve{})
            \item $RETRY\_MAX$: constant integer
			\item $A[1..N]$: Struct containing read/write registers $PrevOp$, $PrevTag$, $PrevRet$, $NextOp$, $NextTag$, $NextRet$, $Help$ initialized to $\bot$ and $C$, $Seq$, $HelpSeq$, $PrevSeq$ initialized to 0
			\item $RM$: starvation-free RMR-optimal recoverable mutex
			\item $participantSet$: sparse set, initialized to $\emptyset$ \item $isRegistered[1..N]$: volatile array of boolean read/write registers, initialized to false
			\item $globalResolved$: volatile boolean read/write register, initialized to true, reset to false by a crash
		\end{itemize}

\end{flushleft}

	\AlFnt

		\removelatexerror
\begin{procedure}[H]
			\caption{() \protect \dFAF{}($tag$: integer) for process $p_i$}
			\If{$isRegistered[i] = false$}{
				$RM$.\Recover{}()\; \label{txn_phi:dfaf_rec}
				$RM$.\Enter{}()\; \label{txn_phi:dfaf_ent}
				$participantSet.\sAdd{}(i)$\; \label{txn_phi:registerThread}
				$RM$.\Exit{}()\; \label{txn_phi:dfaf_ex}
				$isRegistered[i] := true$\; \label{txn_phi:markRegistered}
			}
			$A[i].C := 1$\; \label{txn_phi:C1}
			$A[i].PrevSeq := A[i].Seq$\; \label{txn_phi:prseq}
			$A[i].PrevOp := A[i].NextOp$\; \label{txn_phi:prop}
			$A[i].PrevTag := A[i].NextTag$\; \label{txn_phi:prtag}
			$A[i].PrevRet := A[i].NextRet$\; \label{txn_phi:prret}
			$A[i].C := 2$\; \label{txn_phi:C2}
			$A[i].NextOp := \phi$\;  \label{txn_phi:nxop}
			$A[i].NextTag := tag$\; \label{txn_phi:nxtag}
$j := 0$\; \label{txn_phi:j_init}
			\While{$j \leq RETRY\_MAX$}{
				$ret := \text{\FPdFAF{}(tag)}$\; \label{phi:dfaf_fast}
				\If {$ret \neq \bot$} {
					\Return $ret$\; \label{phi:dfaf_fast_ret}
				}
				$j++$\; \label{txn_phi:j_inc2}
			}
			$ret := \text{\SPdFAF{}(tag)}$\; \label{phi:dfaf_slow}
			$A[i].C := 0$\; \label{txn_phi:C0}
			$PERSIST(A[i])$\; \label{txn_phi:persist_det}
			\Return $ret$\; \label{phi:dfaf_slow_ret}

		\end{procedure}
		\caption{Variable declaration and principal method of the strictly linearizable detectable Fetch-And-$\phi$ implementation.} \label{fig:uni:main}
\end{figure}

\begin{figure}[h!]

		\removelatexerror
\begin{procedure}[H]
			\caption{() \protect \FPdFAF{}($tag$: integer) for process $p_i$}
				$status := \text{\FuncSty{HARDWARE\_TXN\_START()}}$\;
				\If{$status \neq \text{STARTED}$} {
					\Return $\bot$\; \label{txn_phi:returnbot}
				}
                \If {$anySlow \vee dirtyP \neq \bot$} { \label{txn_phi:ifAbort}
                    \FuncSty{HARDWARE\_TXN\_ABORT()}\; \label{txn_phi:abort}
                    \Return $\bot$\; \label{txn_phi:abort_return}
                }
                $s := S$\; \label{txn_phi:readS}
                $A[i].NextRet := s$\; \label{phi:nxret}
                $Cnt := Cnt + 1$\; \label{txn_phi:cnt_inc1}
                $A[i].Seq := Cnt$\; \label{txn_phi:seq_set}
                $A[i].HelpSeq := Cnt \text{ mod } 2 $\; \label{txn_phi:helpSeq_set}
                $S := \phi(s)$\; \label{txn_phi:setS}
                $A[i].Help := S$\; \label{txn_phi:helpS}
                $A[i].C := 0$\; \label{txn_phi:C0_fast}
                $dirtyP := i$\; \label{txn_phi:setDirtyP}
                $cmtd :=$ \FuncSty{HARDWARE\_TXN\_COMMIT()}\; \label{txn_phi:commit}
				\If{$cmtd = false$} {
					\Return $\bot$\; \label{txn_phi:commit_false_return}
				}
                $PERSIST(A[i])$\; \label{txn_phi:persist_fp}
                \CAS{$(dirtyP, i, \bot)$}\; \label{txn_phi:clearDirtyP}
				\Return $s$\; \label{txn_phi:break}
		\end{procedure}

\begin{procedure}[H]
			\caption{() \protect  \SPdFAF{}($tag$: integer) for process $p_i$}

			$RM$.\Recover{}()\; \label{txn_phi:sprec}
			$RM$.\Enter{}()\; \label{txn_phi:spent}
			$anySlow := true$\; \label{txn_phi:anyslowTrueSP}
			$lastP := dirtyP$\; \label{txn_phi:sp_lastP}
			\If{$lastP \neq \bot$}{ \label{txn_phi:sp_ifDirty}
				\If{$lastP \neq i$}{
					$PERSIST(A[lastP])$\; \label{txn_phi:persist_sp1}
				}
				$dirtyP := \bot$\; \label{txn_phi:clearDirtyP_sp}
			}
			$s := S$\; \label{txn_phi:readS2}
			$A[i].NextRet := s$\; \label{txn_phi:nxret2}
$A[i].C := 3$\; \label{txn_phi:C3}
			$nextS := \phi(s)$\; \label{txn_phi:temps}
			$nextSeq := Cnt + 1$\; \label{txn_phi:nextSeq_set}
			$A[i].HelpSeq := nextSeq \text{ mod } 2$\; \label{txn_phi:helpSeq_set2}
			$A[i].Help := nextS$\;  \label{txn_phi:helpS2}
			$Cnt := nextSeq$\; \label{txn_phi:cnt_inc2}
			$S := nextS$\; \label{txn_phi:setS2}
			$A[i].Seq := nextSeq$\; \label{txn_phi:seq_set2}
			$PERSIST(A[i])$\; \label{txn_phi:persist_sp2}
			$anySlow := false$\; \label{txn_phi:anyslowFalseSP}
			$RM$.\Exit{}()\; \label{txn_phi:spex}
			\Return $s$\; \label{txn_phi:sp_return}
		\end{procedure}
\caption{Fast path and slow path helper functions for strictly linearizable detectable Fetch-And-$\phi$ implementation.} \label{fig:uni:helper}

\end{figure}

\begin{figure}[h!]

\removelatexerror
	\begin{procedure}[H]
		\caption{() \protect  \resolve{}() for process $p_i$}
		
		$RM$.\Recover{}()\; \label{txn_phi:rrec}
		$RM$.\Enter{}()\; \label{txn_phi:rent}
		$anySlow := true$\; \label{txn_phi:anyslowTrue}
		$lastP := dirtyP$\; \label{txn_phi:r_lastP}
		\If{$lastP \neq \bot$}{ \label{txn_phi:r_ifDirty}
			\If{$lastP \neq i$}{
				$PERSIST(A[lastP])$\; \label{txn_phi:sp_persist}
			}
			$dirtyP := \bot$\; \label{txn_phi:clearDirtyP_r}
		}
		
		\If{$globalResolved = false$}{ \label{txn_phi:if_rgi}
			$lastP := -1$\; \label{txn_phi:rgi_lastP}
			$lastSeq := ckCnt$\; \label{txn_phi:rgi_lastSeq}
			\For {$j \in participantSet.\sGetSetUnlocked{}()$} { \label{txn_phi:rgi_for}
				\If{$A[j].Seq > lastSeq$}{ \label{txn_phi:rgi_cmp}
					$lastP := j$\; \label{txn_phi:rgi_updateP}
					$lastSeq := A[j].Seq$\; \label{txn_phi:rgi_updateSeq}
				}
			}
			\uIf {$lastP \neq -1$}{ \label{txn_phi:rgi_seq_check}
				\uIf {$A[lastP].Seq \text{ mod } 2 = A[lastP].HelpSeq$}{ \label{txn_phi:rgi_helpseq_check}
					$S := A[lastP].Help$\; \label{txn_phi:rgi_setS}
				} \Else { \label{txn_phi:rgi_helpseq_check_else}
					$S := A[lastP].NextRet$\; \label{txn_phi:rgi_setS2}
				}
				$Cnt := A[lastP].Seq$\; \label{txn_phi:rgi_setCnt}
			} \Else { \label{txn_phi:rgi_seq_check_else}
				$S := ckS$\; \label{txn_phi:rgi_setS_ck}
				$Cnt := ckCnt$\; \label{txn_phi:rgi_setCnt_ck}
			}
			$ckS := S$\; \label{txn_phi:ck_setS}
			$ckCnt := Cnt$\; \label{txn_phi:ck_setCnt}
			$PERSIST(ckS, ckCnt)$\; \label{txn_phi:persist_resolve}
			$participantSet.\sClearUnlocked{}()$\; \label{txn_phi:clearSet}
			$globalResolved := true$\; \label{txn_phi:rgi_done}
		}
		$anySlow := false$\; \label{txn_phi:anyslowFalse}
		$RM$.\Exit{}()\; \label{txn_phi:rex}
		
		\uIf {$A[i].C = 1$} { \label{txn_phi:case1}
			$A[i].C := 0$\; \label{txn_phi:Cr1}
			$PERSIST(A[i])$\; \label{txn_phi:case1_persist}
		} \uElseIf {$A[i].C = 2$} { \label{txn_phi:case2}
			$A[i].NextOp := A[i].PrevOp$\; \label{txn_phi:case2op}
			$A[i].NextTag := A[i].PrevTag$\; \label{txn_phi:case2tag}
			$A[i].NextRet := A[i].PrevRet$\; \label{txn_phi:case2ret}
			$A[i].C := 0$\; \label{txn_phi:Cr2}
			$PERSIST(A[i])$\; \label{txn_phi:case2_persist}
		} \ElseIf {$A[i].C = 3$} { \label{txn_phi:case3}
			\If {$A[i].Seq = A[i].PrevSeq$} { \label{txn_phi:ifCmp}
				$A[i].NextOp := A[i].PrevOp$\; \label{txn_phi:case3op}
				$A[i].NextTag := A[i].PrevTag$\; \label{txn_phi:case3tag}
				$A[i].NextRet := A[i].PrevRet$\; \label{txn_phi:case3ret}
			}
			$A[i].C := 0$\; \label{txn_phi:Cr3}
			$PERSIST(A[i])$\; \label{txn_phi:case3_persist}
		}
		\Return $\bg{A[i].NextOp, A[i].NextTag, A[i].NextRet}$\; \label{txn_phi:resret}
	\end{procedure}
\caption{Resolution procedure of strictly linearizable detectable Fetch-And-$\phi$ implementation.} \label{fig:uni:resolve}

\end{figure}

In FP-FA$\phi$, processes utilize the hardware transactional memory capabilities of the underlying architecture to achieve a fast path for the Fetch-And-$\phi$ operation. However, the HTM transaction is not always committed. Failure or abort of the transaction can occur due to various reasons. One obvious reason is that the transaction may conflict with another transaction and the underlying architecture rejects it.
In the FP-FA$\phi$ operation, the process first starts a hardware transaction. Then, it checks if there is any dirty or slow process in the system. If there is, the process aborts the transaction and returns $\bot$. Otherwise, it reads the current state of $S$, sets the necessary fields in its entry in $A$, increments $Cnt$, and records its own id in $dirtyP$. It also computes and updates the new state of $S$ using the function $\phi$. Finally, it attempts to commit the transaction. If the transaction is committed successfully, it persists the changes of $A[i]$ and then clears $dirtyP$ with a CAS from its own id to $\bot$. Otherwise, it returns $\bot$ to indicate that the operation did not take effect, and the process may retry the operation or fall back to the slow path.
The linearization point of the operation is the first persist of $A[i]$ after the commit -- at the explicit persist, by a helping process, or by a system flush; between the commit and this point, $dirtyP$ guarantees that no other process observes the new state of $S$.

The SP-FA$\phi$ operation uses the recoverable lock $RM$ to ensure mutual exclusion is preserved when processes are executing the slow path. Further synchronization mechanisms are used inside the critical section and the body of the transaction of the fast path to coordinate the actions of processes executing the slow and fast path, such as the use of shared variables to indicate whether there is any process executing the slow path or any process that has updated the state of the abstract data structure without persisting it.
In the SP-FA$\phi$ operation, the process first recovers the lock and enters the critical section and marks itself as a slow process by setting the shared $anySlow$ flag. Then, it reads $dirtyP$; if it names a process, the slow-path process helps that process by persisting its entry in $A$ on its behalf and then clears $dirtyP$. After that, it reads the current state of $S$, sets fields $NextRet$ and $C$ in its entry in $A$, computes the new state of $S$, $\phi(S)$, and its corresponding sequence number. Then, it updates its own entry of $HelpSeq$ in $A$ to the parity of the corresponding sequence number of $\phi(S)$, and updates its own entry of $Help$ to $\phi(S)$. Both are written before $Seq$, so after a crash in between, the parities of $HelpSeq$ and $Seq$ in the most recent record differ, which tells \resolve{} not to install $Help$. After that, it updates $Cnt$ and applies the new state to $S$. It then seals its record by writing the new sequence number to $A[i].Seq$ -- the last field of the record to be updated -- and persists $A[i]$. The first persist of the sealed record, whether the explicit persist or an earlier system flush, is the linearization point of the operation (see \appref{sec:model}): since the seal is written after the update to $S$, a persisted sealed record implies that the write to $S$ was already executed, so once the record is durable the operation has taken effect in both the volatile and persistent memory, and a later \resolve{} can re-install the new state of $S$ from $A[i].Help$ without ever linearizing an operation during recovery. Until the record is persisted, the $anySlow$ flag remains set and the process still holds $RM$, so no fast-path transaction can commit and no other slow-path operation can run; hence no process observes the new state of $S$ before the operation linearizes, and a crash occurring before the record is persisted erases the operation without any other process having observed it.

The Fetch-And-$\phi$ operation is the main entry point of the universal construction and coordinates the fast-path/slow-path dispatch. It begins with the process registering itself in the sparse set $participantSet$ if it has not already done so in the current session; this registration is what later allows the \resolve{} operation to iterate over the actually participating processes rather than over all $N$ processes in the system. The registration is performed exactly once per process per session and is guarded by the critical section of $RM$ so that concurrent registrations do not interfere with each other or with an ongoing \resolve{}.
Subsequently, the process sets the checkpoint field $A[i].C$ to 1 to indicate the start of a new invocation, copies its current $NextOp$, $NextTag$, $NextRet$, and $Seq$ fields into their $Prev$ counterparts (so that a future \resolve{} can roll back to the previous operation's state if the current invocation is interrupted at a critical moment), sets $A[i].C$ to 2, and records the intended operation signature $\phi$ and the caller-supplied $tag$ in $NextOp$ and $NextTag$. It then attempts to execute the operation on the fast path by calling FP-FA$\phi$ up to $RETRY\_MAX + 1$ times, returning the result of the first successful attempt (in which case the reset of $A[i].C$ and the persist of $A[i]$ have already been performed inside the FP-FA$\phi$). If all fast-path attempts fail, the process falls back to the slow path by calling SP-FA$\phi$ exactly once, and afterward resets $A[i].C$ to 0, persists $A[i]$, and returns the result to the caller.

The \resolve{} operation performs two distinct pieces of recovery work: a \emph{global} recovery part that repairs the shared state $S$ and $Cnt$ after a crash, and a \emph{per-process} recovery that restores the executing process's own entry $A[i]$ to a consistent value and computes the triplet to return. The global part is executed only by the first resolver after each crash; subsequent resolvers skip it via the volatile flag $globalResolved$.
Under independent recovery, a process $p_i$ must call \resolve{} upon restarting even if it had no pending operation when the crash occurred: the global recovery part must precede any Fetch-And-$\phi$ of the new session, and only a \resolve{} call can determine whether it has already run. The global recovery is executed if $globalResolved$ is still false, and is skipped otherwise. This requirement is part of our model (see \appref{sec:model}).

The \resolve{} operation begins with a process recovering and entering the lock $RM$, and setting $anySlow$ to true, which prevents any concurrent fast path Fetch-And-$\phi$ transaction from committing while recovery is in progress. If $dirtyP$ names a process, an earlier fast path commit by that process did not yet persist its entry in $A$; the resolver helps by persisting that entry on its behalf and then clears $dirtyP$. After that, if $globalResolved$ is false, the process enters the global recovery part: it iterates over the entries of $participantSet$ to find the process $p_j$ with the largest persisted $A[j].Seq$ among the records whose sequence number exceeds the checkpointed count $ckCnt$ -- records with sequence numbers at or below $ckCnt$ were already accounted for by an earlier recovery, and skipping them ensures that a stale record of a process that re-registered after that recovery can never override newer state. If such a record exists, then based on whether $A[j].HelpSeq$ has the same parity as $A[j].Seq$, it either re-installs the most recent durable update by writing $A[j].Help$ into $S$ (parity match: the record was sealed and persisted before the crash, so its operation linearized and its write to $S$ had already been executed) or rolls back the partial update by writing $A[j].NextRet$ into $S$ (parity mismatch: the record was never sealed, so its operation never linearized and the pre-update state must be restored); in either case it also copies $A[j].Seq$ into $Cnt$. If no such record exists, no operation has linearized since the checkpoint was written, and the process installs $ckS$ and $ckCnt$ into $S$ and $Cnt$; this guards against a persisted copy of $S$ that was evicted spontaneously after a fast-path commit whose record never reached persistent memory. It then writes the new checkpoint -- $ckS$ first and $ckCnt$ second, so that a spontaneous flush of the checkpoint line between the two writes, which by the ordering of stores to a single cache line (\Cref{sec:prelim}) can only expose the new $ckS$ together with the old $ckCnt$, is harmless: the set is cleared only after the explicit persist, and a repeated scan after such a crash finds the same record -- persists the checkpoint, clears $participantSet$, and sets $globalResolved$ to true so that subsequent resolvers skip this step in this execution session. Finally, the process resets $anySlow$, exits the critical section of $RM$, and proceeds to the per-process step, which is a case analysis on $A[i].C$: if $A[i].C = 1$, the interrupted invocation had barely started and no rollback is needed, so the process simply resets $A[i].C$ to 0; if $A[i].C = 2$, the interrupted invocation had recorded its intent in $Next$ but not yet acted on it, so the process restores $Next$ from $Prev$ before resetting $A[i].C$ to 0; and if $A[i].C = 3$, the interrupted invocation was a slow path attempt, so the process tests whether $A[i].Seq$ equals $A[i].PrevSeq$: if yes, the record of the interrupted SP-FA$\phi$ never reached persistent memory, so the operation did not take effect and $Next$ is restored from $Prev$; if no, the sealed record was persisted before the crash, so the operation linearized before the crash and took effect, and $Next$ is left untouched. In every case, the process then resets $A[i].C$ to 0, persists $A[i]$, and returns the triplet $\bg{A[i].NextOp, A[i].NextTag, A[i].NextRet}$ to the caller.
The variables $S$, $Cnt$, and $dirtyP$ deserve a closer look, since they are updated at different points of the code -- lines~\alref{txn_phi:cnt_inc1}, \alref{txn_phi:setS}, and \alref{txn_phi:setDirtyP} inside a hardware transaction, and lines~\alref{txn_phi:clearDirtyP_sp}, \alref{txn_phi:cnt_inc2}, and \alref{txn_phi:setS2} on the slow path -- and are never persisted explicitly. Because the hardware may evict their cache line at any moment, for instance between two of these writes on the slow path or right after a transaction has committed, their persisted copies at the time of a crash may be arbitrarily stale and mutually inconsistent: $Cnt^P$ may already count a slow-path transition whose new state never reached $S^P$, or $S^P$ may hold the state written by a fast-path transaction whose record $A[i]$ was never persisted. The construction does not need these copies to be consistent, or to be persisted atomically, because recovery never reads them. The first \resolve{} after a crash overwrites $S$ and $Cnt$ unconditionally (\llref{txn_phi:rgi_seq_check}{txn_phi:rgi_setCnt_ck}), and it reads $dirtyP$ (\lref{txn_phi:r_lastP}) only as a hint naming a process whose record may still have to be persisted on its behalf: a stale hint costs at most one redundant persist, and $dirtyP$ is reset to $\bot$ afterwards (\lref{txn_phi:clearDirtyP_r}). Keeping the four variables on one cache line is thus a performance choice and not a correctness requirement. The checkpoint $\bg{ckS, ckCnt}$ is the only global state that \resolve{} persists deliberately, yet it does not require an atomic two-word persist either. It is written only inside the global recovery step, $ckS$ first and $ckCnt$ second (\llref{txn_phi:ck_setS}{txn_phi:ck_setCnt}), on a cache line of its own, so by the ordering of stores to a single cache line a spontaneous flush between the two writes can expose only the new $ckS$ together with the old $ckCnt$, never the reverse. This combination is harmless: $participantSet$ is cleared only after the explicit persist at \lref{txn_phi:persist_resolve}, so if the system crashes before that point the next recovery scans the same records, finds the same largest sequence number above the old $ckCnt$, and never reads $ckS$; and if no record exceeds the old $ckCnt$, then the interrupted recovery was rewriting $ckS$ with its current value, so nothing has changed. The dangerous combination -- a new $ckCnt$ with an old $ckS$, which would make the scan skip records it still needs -- is exactly the one that the write order rules out.

The information that must survive a crash is carried instead by the per-process records and by the checkpoint, and recovery reconstructs the state of the object from them as follows. Every operation that took effect in the current session persisted a sealed record before returning (lines~\alref{txn_phi:persist_fp} and \alref{txn_phi:persist_sp2}), and the next invocation by the same process overwrites that record only after the persist and with a larger sequence number; therefore every process that performed a transition that took effect since the last recovery is a member of $participantSet$ and holds a persisted record with $Seq > ckCnt$, which describes the last such transition it performed. Conversely, a transition whose record has not been persisted has not taken effect, and no process has observed its state: a fast-path commit sets $dirtyP$, which prevents any further commit until the record is persisted and forces the next slow-path or recovering process to persist that record before reading $S$ (\llref{txn_phi:sp_lastP}{txn_phi:clearDirtyP_sp}), and a slow-path update is performed under $RM$ with $anySlow$ set, so that no process reads $S$ before the record is persisted at \lref{txn_phi:persist_sp2}. Hence the largest persisted sequence number $m$ above $ckCnt$ identifies the last transition that took effect, and the correct state of the object is the state after that transition. The parity test at \lref{txn_phi:rgi_helpseq_check} locates this state within the record: if the record is sealed, $Help$ holds it; otherwise the record has been partially overwritten by a later slow-path invocation of the same process that crashed before sealing it -- the only way in which the fields of a persisted record can disagree, since $Seq$ is written last and $A[j]$ is persisted as a unit -- in which case $HelpSeq$ carries the parity of $m+1$ (\lref{txn_phi:helpSeq_set2}) and $NextRet$ holds the state that invocation read under the lock (\lref{txn_phi:nxret2}), which is the state after transition $m$. If no record exceeds $ckCnt$, no transition took effect since the last recovery and the checkpoint supplies the state. This argument is formalized in \appref{app:correctness}.

Our universal construction satisfies two main properties: strict linearizability and liveness.
Strict linearizability requires that every \dFAF{} or \resolve{} appears to take effect instantaneously between its invocation and response, and that any operation interrupted by a crash either takes effect before the crash or not at all. The full proof of strict linearizability is deferred to \appref{app:correctness}. Each operation's linearization point is placed at the first persist of its record.
At a high level, the proof then establishes by induction on history length a state invariant that relates the abstract UDSS state of each process to the per-process bookkeeping in $A[i]$ and the global state in $S$ and $Cnt$. The induction has separate cases for the persist steps that fire linearization points, for the volatile steps inside a pending \dFAF{} that precede them (including the writes to $S$ themselves), for the repair of $S$ performed by \resolve{} after a crash, and for crash steps.

\begin{theorem} \label{thm:strict_lin}
	If processes call \resolve{} after every crash before any other operation, then the universal construction in \Cref{fig:uni:main,fig:uni:helper,fig:uni:resolve} is strictly linearizable.
\end{theorem}

Beyond strict linearizability, the construction is also live: every non-crashing invocation of \dFAF{} or \resolve{} eventually returns in any \emph{fair} history, in which a process stops taking steps mid-operation only by crashing, and then eventually restarts. The proof, deferred to \appref{app:liveness}, partitions each call into five segments---the prologue of \dFAF{}, a single \FPdFAF{} attempt, a single \SPdFAF{} call, the epilogue of \dFAF{}, and a single \resolve{}---and shows that each segment terminates in a finite number of $p_i$'s steps. Two ingredients carry the argument: starvation-freedom of $RM$ bounds every lock access, and the built-in termination of hardware transactions bounds each \FPdFAF{} attempt independently of contention.

\begin{theorem} \label{thm:liveness}
	In any fair history of the generic construction in \Cref{fig:uni:main,fig:uni:helper,fig:uni:resolve}, every invocation of \dFAF{} or \resolve{} eventually returns a response or terminates in a crash failure.
\end{theorem}

Durability and detectability are not stated as separate theorems because both follow from \Cref{thm:strict_lin,thm:liveness} and from the way the specification and the linearization points are set up. Durability: by \Cref{thm:strict_lin}, every history, crash steps included, has a linearization that respects the UDSS, in which every operation that took effect before a crash keeps its place and no operation is linearized during or after recovery, because the linearization point of an update is the first persist of its record (\appref{sec:model}). Hence the abstract state at the beginning of each session is the state reached by all operations that took effect in earlier sessions, and an operation that produced a response, whose linearization point precedes that response, is never lost; concretely, the state that \resolve{} installs in $S$ after a crash is the state after the last persisted record, and every later operation builds on it. Detectability: the sequential specification of the object is the UDSS, in which \resolve{} returns the triplet describing the caller's most recent operation that took effect, or $\bg{\bot, \bot, \bot}$ if there is none. \Cref{thm:strict_lin} therefore guarantees that every \resolve{} call returns exactly this triplet with respect to the linearization: it reports an interrupted \dFAF{} if and only if that operation took effect before the crash, together with its signature, tag, and response, and since an operation that did not take effect before the crash never takes effect later, the answer is final. \Cref{thm:liveness} completes the argument: every \resolve{} call issued after a crash terminates, so the outcome of every interrupted operation is eventually resolved.

\Cref{thm:strict_lin,thm:liveness} are proved for the RME-lock variant. In the volatile-lock variant, the recovery procedure runs alone after each crash, before any process restarts: it resets the lock, executes the global recovery part (\llref{txn_phi:rgi_lastP}{txn_phi:persist_resolve}) and the per-process step (\llref{txn_phi:case1}{txn_phi:case3_persist}) on behalf of every member of $participantSet$, and only then clears the set (\lref{txn_phi:clearSet}). Processes thus perform no recovery of their own, and \resolve{} reduces to \lref{txn_phi:resret}. The argument carries over to this variant, with the recovery procedure in the role of the first resolver (\appref{app:correctness}).

\section{Experimental Evaluation} \label{sec:experiments}

We instantiate our construction to a Fetch-And-Store object, which is representative of other unconditional RMW primitives such as atomic increments, and compare against several alternatives:
the lock-based algorithms of Dhoked, Fahmy, Golab and Mittal \cite{detobj};
the PMwCAS persistent multi-word compare-and-swap of Wang, Levandoski and Larson \cite{pmwcas}; the NV-HALT persistent transactional memory of Coccimiglio, Brown and Ravi \cite{cocci25nvhalt}; the recoverable lock-free locks of Attiya, Fatourou, Kosmas and Wei \cite{rlfl};
the flat-combining-based DFC algorithm of Rusanovsky, Attiya, Ben{-}Baruch, Gerby, Hendler and Ramalhete \cite{rfcomb}; and
the flat-combining-based PBcomb algorithm of Fatourou, Kallimanis and Kosmas \cite{combper}.

Our construction has separate variations for independent and centralized recovery, like \cite{detobj},
	whereas \cite{cocci25nvhalt,pmwcas} both employ centralized recovery.
We use Dhoked, Golab, and Mittal's algorithm \cite{rme:mod} as the recoverable mutex lock for independent recovery, and replace it with a more efficient volatile lock (i.e., one that resides in pmem but does not use persistence barriers) for centralized recovery where the lock can be reset easily after a system-wide crash.

The testbed platform is a four-socket Intel Xeon Gold 6230 server at 2.10\,GHz (20 hyper-threaded cores per socket) with Intel Optane Data Center Persistent Memory (DCPM).
The software environment includes Ubuntu Linux 24.04, kernel version 6.8.0.
All implementations are compiled with \texttt{g++} 13.3 (C++17, \texttt{-O2 -DNDEBUG}), and use PMDK 1.7.
We leveraged open source code for PMwCAS and NV-HALT \cite{pmwcas:code,nvhalt:code}, and created our own preliminary implementation of recoverable lock-free locks due to lack of stable alternatives.
We also implemented the two flat-combining-based algorithms.
Although an open-source implementation of PBComb is available \cite{flat:code}, it does not support crash recovery because it uses the deprecated \texttt{libvmem} library.

The workload is a microbenchmark in which each thread repeatedly invokes \dFAS{} (i.e., Fetch-And-Store) operations in a tight loop, replacing the stored value with its own process identifier.
Threads perform no local work between invocations, and we take no measures to suppress long runs of operations by the same thread.
Throughput is reported in operations per second as the mean over five failure-free runs of 5s duration, with error bars (often too small to be visible) indicating one sample standard deviation.
Threads are pinned to cores as follows: for $1 \leq i \leq 80$, thread $i$ is on NUMA Node $\lceil i/20 \rceil \bmod 4$;
for $81 \leq i \leq 160$, thread $i$ is the hyperthread sibling of thread $i-80$;
for $161 \leq i \leq 320$, thread $i$ shares the same logical core as thread $i - 160$, leading to oversubscription by a factor of 2$\times$.
For all experiments, the algorithms were instantiated with support for up to 320 threads, regardless of the level of parallelism used during execution.

\paragraph{Single-object scalability}

\begin{figure}[ht!]
	\IfFileExists{plots/benchmark-threads-det-fig_scala.pdf}
	{
		\centering
\includegraphics[width=\columnwidth]{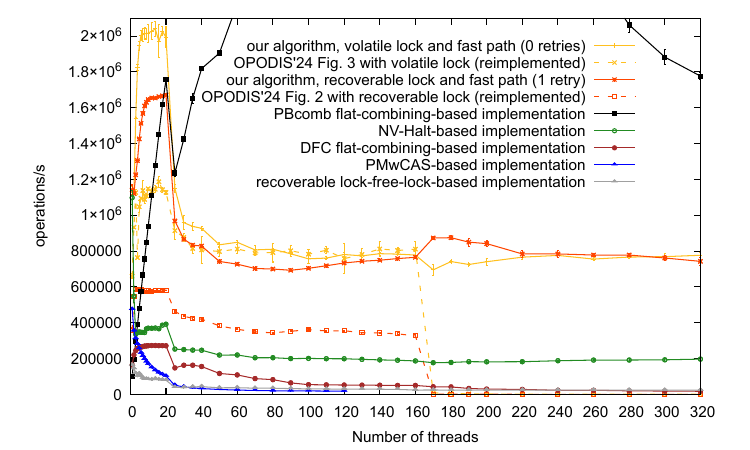}
		\vspace{-16pt}
	}
	{
		\center \large \textbf{\textcolor{red}{Please run gnuplot on plots/plot-threads-det.plt}}
	}
	\caption{Detectable FAS throughput, one object.}
	\label{plot:scala_main}
\end{figure}

\Cref{plot:scala_main} presents our high-contention experiment, where all threads share a single FAS object.
The throughput curves exhibit noticeable NUMA effects beyond 20 threads. The locks used in our implementations, as well as our reimplementations of \cite{detobj,combper}, are \emph{not} NUMA-aware, and can be optimized further.

Our algorithm for centralized recovery (solid gold curve) achieves an average speedup of 70\% at 1-20 threads over the baseline corresponding to Figure~3 in \cite{detobj} (dotted gold curve) thanks to the transactional fast path.
Moreover, we obtain stable performance in the oversubscribed region (170-320 threads) as the fast path enables high throughput even when the lock-based slow path stalls due to preemption (i.e., a thread is descheduled while holding the slow path lock, which blocks other threads entering the slow path).
In contrast, the purely lock-based approach of \cite{detobj} quickly collapses to around 1K ops/s beyond 160 threads.

Our algorithm for independent recovery (solid red curve) uses a recoverable lock, which increases the slow path penalty as compared to centralized recovery with a volatile lock.
In this case, we outperform the baseline corresponding to Figure~2 in \cite{detobj} (dotted red curve) by a wider margin, on average 2.4$\times$ at 1-160 threads, while also maintaining stable performance in the oversubscribed region.
In fact, our throughput increases slightly after 160 threads because slow path stalls have the beneficial side-effect of reducing fast path contention, hence lowering the hardware transaction abort rate.
We corroborate this reasoning by plotting the hardware transaction abort rate later on in \Cref{plot:txnabort_main}.
The heavier recoverable lock exacerbates this effect by lengthening the window of opportunity for preemption between a thread seizing the lock at \llref{txn_phi:sprec}{txn_phi:spent} and marking the slow path as occupied at \lref{txn_phi:anyslowTrueSP}, which disables the fast path.

The NV-HALT hybrid transactional memory (green curve) roughly matches our fastest algorithm (gold curve) at one thread with throughput around 1M ops/s, which is expected since both implementations exploit hardware transactions for strong contention-free performance.
However, as parallelism increases, NV-HALT throughput approaches levels several-fold slower than our algorithms.
The PMwCAS-based (blue) and lock-free lock-based (gray) implementations are slower as they do not leverage hardware transactions, and their lock-free design---particularly the use of helping mechanisms for progress---suffers under contention.
PMwCAS memory management limits parallelism to 128 threads.

The two algorithms based on flat combining yield vastly different results.
DFC (maroon) is slower than NV-HALT, but the more heavily optimized PBcomb algorithm (black) is the fastest of the third-party solutions.
Compared to our algorithms, the latter scales more gradually for 1-20 threads.
However, as the workload spreads across multiple NUMA nodes for 25-160 threads, we observe a rapid gain in throughput due to the inherent efficiency of combining,
culminating in performance that significantly exceeds our algorithms (up to $3.9$M ops/s) when hardware parallelism is maximized at 160 threads.
This result comes at the cost of a weaker correctness guarantee: PBcomb provides durable linearizability and requires a monotonic sequence number to identify operations for detectability.
By contrast, our algorithms provide strict linearizability and support arbitrary application-defined tags.

\paragraph{Impact of fast path and transaction retries}
The design of our algorithm balances two opposing pressures: on one hand, the HTM-based fast path reduces latency by avoiding expensive locking; on the other hand, as contention increases, aborted transactions and retries waste CPU cycles and memory bandwidth.
Thus, the performance impact of the fast path depends on the degree of parallelism, overhead of the lock implementation, and maximum number of retries.

\begin{figure}[ht!]
	\IfFileExists{plots/benchmark-threads-det-fig_retries.pdf}
	{
		\centering
\includegraphics[width=\columnwidth]{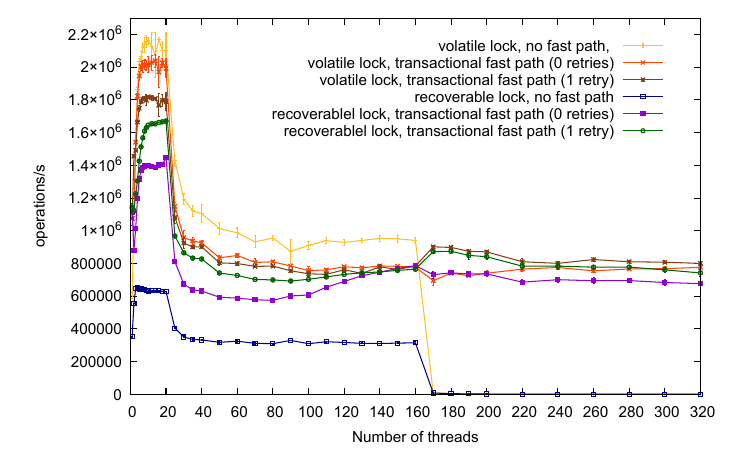}
		\vspace{-16pt}
	}
	{
		\center \large \textbf{\textcolor{red}{Please run gnuplot on plots/plot-threads-det.plt}}
	}
	\caption{Impact of fast path and transaction retries on throughput.}
	\label{plot:retries_main}
\end{figure}

\begin{figure}[h!]
	\IfFileExists{plots/benchmark-threads-det-fig_txnabort.pdf}
	{
		\centering
		\vspace{-12pt}
		\includegraphics[width=\columnwidth]{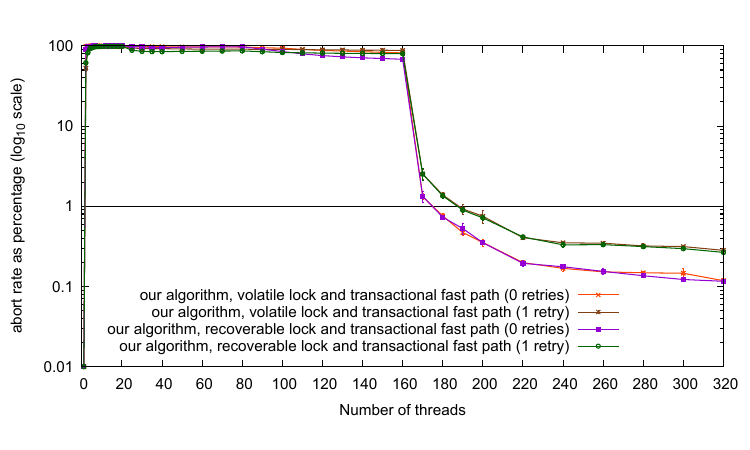}
		\vspace{-24pt}
	}
	{
		\center \large \textbf{\textcolor{red}{Please run gnuplot on plots/plot-threads-det.plt}}
	}
	\caption{Hardware transaction abort rate.}
	\label{plot:txnabort_main}
\end{figure}

\Cref{plot:retries_main} presents a sensitivity analysis of our implementations to the number of transactional retries, and also measures the impact of the fast path.
For independent recovery (blue/purple/green curves) with the slower recoverable lock, the fast path with a single retry improves throughput by 2.4$\times$ on average for 1-160 threads.
Additional retries (not shown) have minor impact, hence we chose one retry in \Cref{plot:scala_main}.
For centralized recovery (gold/red/brown curves), where the recoverable lock is replaced with an efficient volatile lock, the fast path hurts performance for 3-160 threads, and throughput generally decreases for 1-20 threads with additional retries.
Nevertheless, we enable the fast path in \Cref{plot:scala_main} with zero retries to gain stable performance in the oversubscribed region of 170-320 threads, sacrificing roughly 10\% of peak throughput for greater robustness.

A direct comparison of Figures~\ref{plot:scala_main}~and~\ref{plot:retries_main} reveals that our algorithms sometimes outperform the baselines from \cite{detobj} even when the fast path is disabled.
	This is due to differences in the slow path arising from the integration of transactional and lock-based synchronization in our work.
	In particular, we persist less of the shared state, and shift the cost of persistence towards the recovery procedure.
	We observe the greatest speedups for centralized recovery (solid gold in \Cref{plot:retries_main} vs.\ dashed gold in \Cref{plot:scala_main}) and 1-160 threads:
	$1.5\times$ on average and $2.4\times$ maximum. 

\Cref{plot:txnabort_main} presents hardware transaction abort data for the four fast-path-enabled algorithm variations evaluated in \Cref{plot:retries_main}.
We observe that a higher number of retries usually corresponds to a higher abort rate since retrying increases contention on the shared state variables.
However, this tends to also correlate with higher throughput, since retrying increases the proportion of operations that commit in the fast path.
As noted earlier, the abort rate decreases drastically in response to oversubscription due to slow path stalls.

\paragraph{Multi-object scalability}

\begin{figure}[h!]
	\IfFileExists{plots/benchmark-threads-det-fig_scala_100obj.pdf}
	{
		\centering
		\vspace{-12pt}
		\includegraphics[width=\columnwidth]{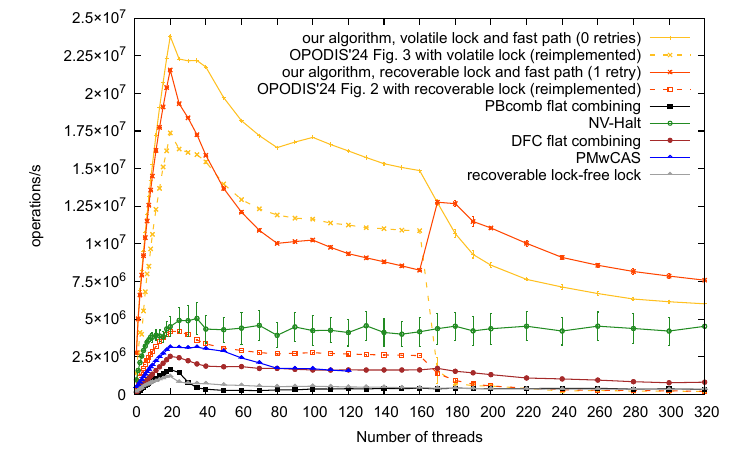}
		\vspace{-16pt}
	}
	{
		\center \large \textbf{\textcolor{red}{Please run gnuplot on plots/plot-threads-det.plt}}
	}
	\caption{Detectable FAS throughput, 100 objects.}
	\label{plot:scala_main2}
\end{figure}

In this setting, operations are distributed uniformly at random across a collection of objects.
The resulting reduction in contention favors algorithms that leverage hardware transactions, namely ours and NV-HALT, while reducing the effectiveness of flat combining.
Indeed, our algorithms eventually outperform flat combining as the number of objects grows from 1 to 10.
At the same time, NV-HALT becomes the top performer for 170-320 threads because its shorter hardware transactions, which merely acquire and validate sets of fine-grained locks, are more resilient to oversubscription than ours.
However, NV-HALT does not scale as well as our algorithms when the number of objects continues to increase.
\Cref{plot:scala_main2} presents throughput for 100 objects, where our algorithms achieve the best performance at all levels of parallelism.

\paragraph{Discussion}
NV-HALT \cite{cocci25nvhalt}, PMwCAS \cite{pmwcas}, recoverable lock-free locks \cite{rlfl}, and flat combining \cite{rfcomb, combper} are general abstractions for implementing concurrent objects.
As a result, they suffer from a \textbf{fundamental inefficiency} with respect to detectability: they treat all memory locations as \emph{potentially shared} by threads and requiring synchronization, whereas much of the state in a detectable implementation is single-reader/single-writer.
Notably, our implementations of Fetch-And-Store on top of these frameworks use only a single variable $S$ to store a shared value, and private arrays to record details of the last operation applied by a process.
The arrays are inherently free from data races, since each entry is written only by its owner, but they must be updated \emph{failure-atomically} with $S$: a Fetch-And-Store must behave as though the new value of $S$ and the new values of $A[i]$ become durable in one indivisible step, although they reside on different cache lines and the system may crash, or spontaneously flush any of these lines, between any two stores. Otherwise a crash could durably advance $S$ while the record of $p_i$ still describes its previous operation, or vice versa, and \resolve{} would report an outcome inconsistent with the state of the object, violating strict linearizability and detectability.

The hardware guarantees failure atomicity only for a single aligned 8-byte store \cite{pmemfaq,illusive}, so the baselines obtain multi-location failure atomicity in software, through the generic mechanism of their framework:
a persistent transaction in NV-HALT, a descriptor-based multi-word CAS with helping in PMwCAS, a logged critical section that other processes can help complete in recoverable lock-free locks, and shadow copying in persistent flat combining.
The cost of these mechanisms is paid for every operation, including for the single-writer state components. Our construction, in contrast, assumes no multi-location failure atomicity at all. The hardware transaction of the fast path provides atomicity only in volatile memory, and we never rely on the writes to $S$ and $A[i]$ of a committed transaction reaching persistent memory together; we assume (\Cref{sec:prelim}) that single-word stores are persisted atomically, and that stores to words in the same cache line persist in program order. Failure atomicity of each operation then follows from the design rather than from the hardware: all fields of $A[i]$ share one cache line and are sealed by the last write, $A[i]$ is the sole source of truth for recovery, and $S$ is reconstructed from the records instead of its correctness relying on being persisted (\Cref{sec:universal}).

Additional performance comparisons against prior work can be made when our Fetch-And-$\phi$ construction is instantiated to a \emph{conditional} primitive.
In particular, Ben-David, Blelloch, Friedman and Wei's detectable Compare-And-Swap \cite{delayfree} achieves roughly double the throughput of our construction.
However, the comparison is not fair on our testbed since their algorithm implicitly assumes a \emph{failure-atomic} double-width CAS (DCAS) instruction, which exceeds the single-word failure atomicity guarantee of the Intel platform \cite{pmemfaq,illusive}.

Comparisons against Lehman, Attiya and Hendler's detectable swap \cite{rdswap} as well as a lock-free simulation of Fetch-And-Store from detectable CAS \cite{delayfree} are omitted.
These solutions are slower than the baselines from \cite{detobj}, which in turn are slower than our algorithms.
The PWFComb algorithm from \cite{combper} was also omitted, as it is consistently outperformed by PBComb, which is included in our evaluation.

\section{Conclusion} \label{sec:conc}
We have shown how to integrate an HTM-based fast path into a lock-based construction of detectable read-modify-write primitives for persistent memory.
Our improved algorithms yield substantial speed-ups over prior lock-based and non-blocking solutions, and expose a performance limitation of generic techniques (software/hybrid transactional memories, multi-word conditional swaps, and recoverable lock-free locks) in the context of detectability, paving the way to optimizations in future work.
 
\begin{acks}
We acknowledge the support of the Natural Sciences and Engineering Research Council of Canada (NSERC), [funding reference number RGPIN-2026-05018].
\end{acks}

\ifdefined\includeappendices
\newpage
\appendix

\section{Detailed Model} \label{sec:model}

In this work we consider an asynchronous shared memory system with $N$ processes, where each process has a unique identifier from the set $\{1, 2, \ldots, N\}$.
Processes might crash at any time, and they can recover from crashes; we assume that the system can experience an unbounded number of crashes and recoveries.
Our model combines Herlihy and Wing's classic framework for linearizable data structures~\cite{hw:linear} with features borrowed from recent research on crash recovery for persistent memory~\cite{berry,durablelin,gr:rme:j,nesting,dss}.
Processes communicate by applying operations on shared \emph{base objects}, which we also refer to as \emph{shared variables}, each of which has a \emph{sequential specification} describing its possible states and state transitions.
Each base object is initialized to a designated initial state, and its operations are atomic; such operations may be supported directly in hardware or emulated in software via shared object implementations that specify an access procedure for each emulated operation.

In this paper we consider only \emph{system-wide} crashes, meaning that every crash failure simultaneously affects all processes in the system.
When a system-wide crash happens, every process loses its private state -- including its program counter and local variables -- and resets to its initial state; shared variables, however, retain their most recently persisted values, since persistent memory is unaffected by crashes. We make the interaction between the volatile and persistent copies of a variable precise in the memory model described later in this section.

We assume that after a crash, a \emph{recovery procedure} that repairs the shared state of the object is executed to completion by a single process before any process invokes an operation other than \resolve{} on the object. The two variants of the construction in \Cref{sec:universal} realize this assumption differently. Under centralized recovery, a dedicated recovery routine performs the procedure before the worker threads are restarted. Under independent recovery, no process is designated: every process calls \resolve{} when it restarts (Assumption~\ref{ass:rme2det} below), the procedure is the global-recovery part of whichever \resolve{} call first acquires the lock $RM$ after the crash, and mutual exclusion of $RM$ makes every other \resolve{} call wait until that part has completed; the later calls skip the global part and only resolve the outcome of their own caller's operation. Any operation invocation that was in flight at the time of the crash is terminated by the crash: no response is returned to the caller. On recovery, a process may re-invoke the same operation, or invoke a different one, as if starting from scratch. In particular, unlike in the nesting-safe recoverable linearizability (NRL) model~\cite{nesting}, where a system-supplied recovery routine completes the interrupted operation on the process's behalf, our recovery mechanism only reports which operation was in flight and what (if anything) it accomplished, via the resolution operation \resolve{} defined below.

We assume the availability of three kinds of primitives: registers, recoverable mutex locks (RME), and hardware transactional memory (HTM).
\emph{Registers} are read/write shared variables that can be accessed atomically.
A \emph{recoverable mutex lock} is a mutex whose internal state is preserved across crashes and whose entry, exit, and recovery access procedures are safe to re-invoke on recovery; it provides mutual exclusion under the same failure model as the rest of the system.
Our construction relies only on the mutual exclusion and starvation freedom of the lock; in particular, it does not require the \emph{critical section reentry} (CSR) property~\cite{gr:rme}, under which a process that crashes while holding the lock re-enters the critical section before any other process can acquire it.
\emph{Hardware transactional memory} allows a process to execute a sequence of memory operations atomically: a process starts a transaction, executes a sequence of instructions, and then commits.
If the transaction commits successfully, all of its operations take effect atomically; if it fails or aborts, none of them take effect.

We model executions of an algorithm using \emph{histories}, which are sequences of \emph{system states} and \emph{steps}. A system state is the combination of values assigned to all program variables, shared and private, including program counters. There are four kinds of steps:
a \emph{base object step}, which represents the execution of one shared-memory operation by a process together with bounded local computation (\emph{e.g.}, arithmetic and access to private volatile variables);
a \emph{transactional step}, which represents the successful commit of an HTM transaction, atomically applying the sequence of shared-memory operations executed inside the transaction and appearing in the history as a single point at the commit instruction (a transaction that fails or aborts does not correspond to a step, since no shared-state change is made visible);
an \emph{invocation} or \emph{response} step, which represents the invocation of an operation on an implemented object or its response, respectively;
and a \emph{crash step}, which represents a crash failure.

The algorithm we present and analyze in this paper is a \emph{shared object implementation}, modeled as a collection of access procedures, one for each operation of the implemented object; its histories contain base object steps, crash steps, and the invocation and response steps of the implemented operations. As a building block, our implementation relies on a \emph{recoverable mutual exclusion} (RME) lock~\cite{gr:rme}, which we treat as a black box and do not analyze here. We recall its relevant properties next.

An RME lock is accessed by a process that repeatedly executes a \emph{non-critical section (NCS)}, \emph{recovery section (RS)}, \emph{entry section (ES)}, \emph{critical section (CS)}, and \emph{exit section (XS)}. Its safety property is \emph{mutual exclusion}: at most one process can be in the CS at a given time.
Liveness means that executions of the RS, ES, and XS eventually terminate, and is predicated on two assumptions:
(1) the CS is bounded, and (2) the history is \emph{fair}, meaning that if a process leaves the NCS, it continues taking steps until it completes the XS and returns to the NCS without crashing.
The latter implies that if a process crashes during a \emph{passage}, which is a sequence of consecutive executions of the RS, ES, CS, and XS, then it eventually begins another passage.

Our main safety property for shared object implementations is \emph{strict linearizability}~\cite{sven}, which requires that implemented operations appear to take effect instantaneously between their invocation and response steps, and that any operation interrupted by a crash failure either takes effect prior to the failure or not at all.

In the presence of crashes, the placement of linearization points requires care: a crash destroys volatile memory, so an operation may apply its effect to the volatile shared state and yet leave no durable trace.
In this paper we therefore place the linearization point of each operation that modifies the abstract state at the step that makes the operation \emph{durable}: the first persist instruction -- explicit, executed by a helping process, or performed spontaneously by the system -- that commits the operation's record to persistent memory.
Operations that do not modify the abstract state have no effect requiring durability, and linearize at an ordinary read or response step.
With this choice, every linearized operation is guaranteed to survive all subsequent crashes, an operation interrupted by a crash before its linearization point leaves no effect at all, and no operation is ever linearized during or after recovery; strict linearizability is therefore preserved across crashes.
The price is that an operation may write to the volatile shared state before its linearization point; the constructions in this paper guarantee that no other process observes such writes before the writer linearizes, which makes the chosen placement indistinguishable from a placement at the write itself.
Finally, since strict linearizability forbids erasing an operation that has produced a response, each operation's linearization point must precede its response step; our constructions satisfy this requirement.

Progress conditions for shared object implementations in this model are predicated on the history being fair, meaning that if a process invokes an operation then it must continue taking steps until the operation produces a response or the process crashes.

A shared object implementation is \emph{detectable}~\cite{fhmp2017detect,fhmp18} if the outcome of every operation that was interrupted by a crash can be precisely resolved.
We formalize detectability using the sequential specification, following the trend established in~\cite{delayfree,dss,dss2,jjj:disc23}, by augmenting the object's interface with a dedicated \emph{resolution operation}, denoted \resolve.
Specifically, we adopt Moridi et al.'s \emph{unified detectable sequential specification} (UDSS)~\cite{dss2}: a call to \resolve by a process $p_i$ returns the triplet $\bg{\op, tag, res}$ describing $p_i$'s most recent detectable operation that took effect, where $\op$ is the operation, $res$ is its response, and $tag$ is an auxiliary argument supplied by the application at invocation time to disambiguate successive invocations of $\op$ that would otherwise be indistinguishable.
If no detectable operation by $p_i$ has taken effect, \resolve returns $\bg{\bot, \bot, \bot}$.
The correctness of our construction relies on the following access restriction, which strengthens the standard one of~\cite{dss,dss2} by also requiring processes that were idle at the time of a crash to resolve before resuming.

\begin{assumption} \label{ass:rme2det}
	After a crash, every process must complete a call to \resolve{} before invoking any other operation on the object. In particular, a process that fails inside \dFAF{} resolves the outcome of the interrupted operation before invoking \dFAF{} again, and a process that was idle at the time of the crash still calls \resolve{} before its next \dFAF{}, since it cannot tell whether the global recovery step of \Cref{sec:universal} has already been carried out by another process.
\end{assumption}

We measure complexity along two axes: \emph{space}, given by the number of persistent base objects used, and \emph{time}, given by the number of \emph{remote memory references} (RMRs) -- shared-memory operations that trigger communication on the interconnect between processors and memory.
In the \emph{cache-coherent} (CC) model, RMRs correspond closely to cache misses and invalidations: for upper bounds, every shared-memory operation is conservatively counted as an RMR except for a read by a process of a value it has previously read and that has not been overwritten since.
In addition, a cache-line flush instruction (\emph{e.g.}, $CLWB$ or $CLFLUSH$, used by our $PERSIST$ primitive) evicts or downgrades the affected line from the executing process's cache and invalidates copies held by other processes' caches, so the flush is counted as an RMR for the flushing process, and the next access to that line by any other process is likewise counted as an RMR.
An algorithm (or a portion of one) is \emph{wait-free}~\cite{waitfree} if it terminates within a bounded number of its own steps in every execution.

In this system, a hierarchy of memory is used to store the value of each variable.
There are two memory levels: the volatile memory and the persistent memory.
The volatile memory is modified by the processes during the execution of operations. The persistent memory is not affected by crashes and retains the value of a variable across crashes; upon a crash, the volatile copy of each variable is reloaded from its persistent copy.
We denote the value of variable $var$ in the volatile memory as $var^V$ and the value of $var$ in the persistent memory as $var^P$.
For the sake of simplicity, we use $var$ to refer to the value of $var$ in the volatile memory.
We have only the following assumptions on the relationship between $var^V$ and $var^P$:
(I) $var^V = var^P$ at the beginning of the execution, immediately after any execution of $PERSIST(var)$, and immediately after a crash step (i.e., on recovery);
(II) at any point in time, $var^P$ equals a past-or-current value of $var^V$, and once $var^P$ has advanced to reflect a given volatile value it never rolls back to an older one. Formally, for any two times $t_1 \le t_2$, there exist times $t_1' \le t_2' \le t_2$ such that $var^P$ at time $t_k$ equals the value $var^V$ held at time $t_k'$, for $k \in \{1, 2\}$; equivalently, the sequence of values $var^P$ takes over time is a subsequence of the sequence $var^V$ takes over time; and
(III) if two variables $u$ and $v$ reside on the same cache line, then any flush of that cache line commits the current volatile values of $u$ and $v$ to persistent memory jointly and atomically: $u^P$ and $v^P$ are updated in a single instant to $u^V$ and $v^V$, as of that instant.
The operating system can also flush the value of a variable from the volatile memory to the persistent memory at any time, which means that $var^P$ can be updated to the value of $var^V$ at arbitrary points in time, regardless of the execution of $PERSIST(var)$ by the processes.
Finally, we assume that an access (read or write) to a variable $var$ takes effect on the value of $var^V$.
Therefore, when a process reads a variable $var$, it reads the value of $var^V$; when a process writes to a variable $var$, it modifies the value of $var^V$. \section{Sparse Set} \label{sec:sparse_set}

\begin{figure}[h!]
\AlFnt
\begin{flushleft}
		\textbf{Shared variables:}
		\begin{itemize}\remove{[leftmargin=5mm]}
			\item $k$: read/write register, initialized to 0
			\item $dense[1..N]$: array of read/write registers, initialized to $\bot$
			\item $sparse[1..N]$: array of read/write registers, initialized to $\bot$
		\end{itemize}

\end{flushleft}

	\AlFnt

		\removelatexerror
\begin{procedure}[H]
			\caption{() \protect \sAdd{}($i$: integer) for process $p_i$}
			\If{$\sContainsUnlocked{}(i)$}{ \label{sparse_set:add_if_contains}
				\Return \label{sparse_set:add_exit_early_ret}
			}
			$dense[k + 1] := i$\; \label{sparse_set:add_set_dense}
			$sparse[i] := k + 1$\; \label{sparse_set:add_set_sparse}
			$PERSIST(dense[k + 1])$\; \label{sparse_set:add_persist_dense}
			$PERSIST(sparse[i])$\; \label{sparse_set:add_persist_sparse}
			$k := k + 1$\; \label{sparse_set:add_inc_n}
			$PERSIST(k)$\; \label{sparse_set:add_persist_n}
		\end{procedure}

		\removelatexerror
\begin{procedure}[H]
			\caption{() \protect \sContainsUnlocked{}($i$: integer) for process $p_i$}
			\If{$sparse[i] = \bot \vee sparse[i] > k$}{ \label{sparse_set:containsUnlocked_if_sparse}
				\Return false \label{sparse_set:containsUnlocked_ret_early1}
			}
			\If{$dense[sparse[i]] \neq i$}{ \label{sparse_set:containsUnlocked_if_dense}
				\Return false \label{sparse_set:containsUnlocked_ret_early2}
			}
			\Return true\; \label{sparse_set:containsUnlocked_ret}
		\end{procedure}

\begin{procedure}[H]
			\caption{() \protect \sClearUnlocked{}() for process $p_i$}
			$k := 0$\; \label{sparse_set:clear_set_n}
			$PERSIST(k)$\; \label{sparse_set:clear_persist_n}
		\end{procedure}

\begin{procedure}[H]
			\caption{() \protect \sGetSetUnlocked{}() for process $p_i$}
			$result := \emptyset$\; \label{sparse_set:getSet_init}
			\For{$j := 1$ \KwTo $k$}{ \label{sparse_set:getSet_for}
				$result := result \cup \{dense[j]\}$\; \label{sparse_set:getSet_add}
			}
			\Return $result$\; \label{sparse_set:getSet_ret}
		\end{procedure}

\vspace{6pt}
	\vspace{6pt}
	\caption{Sparse set operations.} \label{fig:sparse_set_ops}
	\end{figure}

	\vspace{18pt}
    \begin{figure*}
	\begin{center}
	\small
	\begin{tabular}{@{}l >{\raggedright\arraybackslash}p{2.2in} >{\raggedright\arraybackslash}p{1.85in}@{}}
		\toprule
		Operation & Case & Linearization Point \\
		\midrule
		\multirow{3}{*}{\sAdd}
			& condition at line \ref{sparse_set:add_if_contains} is true
			& response step at line \ref{sparse_set:add_exit_early_ret} \\
			\cmidrule(l){2-3}
			& $k$ updated at line \ref{sparse_set:add_inc_n} and persisted before the next crash
			& the first persist of $k$ after line \ref{sparse_set:add_inc_n} (at line \ref{sparse_set:add_persist_n} or by a system flush) \\
			\cmidrule(l){2-3}
			& remaining cases
			& N/A (does not take effect) \\
		\midrule
		\multirow{2}{*}{\sClearUnlocked}
			& $k$ updated at line \ref{sparse_set:clear_set_n} and persisted before the next crash
			& the first persist of $k$ after line \ref{sparse_set:clear_set_n} (at line \ref{sparse_set:clear_persist_n} or by a system flush) \\
			\cmidrule(l){2-3}
			& remaining cases
			& N/A (does not take effect) \\
		\midrule
		\multirow{2}{*}{\sGetSetUnlocked}
			& operation completed
			& response step at line \ref{sparse_set:getSet_ret} \\
			\cmidrule(l){2-3}
			& remaining cases
			& N/A (does not take effect) \\
		\bottomrule
	\end{tabular}
	\end{center}

	\vspace{4pt}
	\captionof{table}{Linearization points for sparse set operations. The update operations linearize at the first persist of $k$ following their write to $k$, in line with the placement of \Cref{sec:model}; the write itself precedes the linearization point inside the same operation, which the caller executes under mutual exclusion.
	The helper method {\protect \sContainsUnlocked{}} is invoked internally from {\protect \sAdd{}}, lies outside the sequential specification of the sparse set, and therefore does not require its own linearization point.
	}
	\label{tab:sset:lin_points}

\end{figure*}
 
A sparse set is a data structure that maintains a set of ids and supports operations to add new ids, get the set of ids, and clear the set.
In this work, we use the sparse set to track the ids of processes that have invoked an operation on the implemented object since the last clear operation. Specifically, the sparse set is used in the universal construction presented in Section \ref{sec:universal} to keep track of which processes have added their ids to the set since the last clear, and to allow processes to check whether their id is already in the set.

Figure \ref{fig:sparse_set_ops} describes the implementation of the sparse set, which is based on the classic sequential sparse set data structure of Briggs and Torczon \cite{briggs:sparse}.
In order to use this data structure in a concurrent setting, the caller must ensure that all operations are called from a critical section, so that no two operations execute concurrently. In Section \ref{sec:universal}, where we utilize the sparse set, we show how to use it in a concurrent setting by calling its operations from critical sections protected by locks.

The sparse set supports operations \sAdd{}($i$), \sGetSetUnlocked{}, and \sClearUnlocked{}, which add an id $i$ to the set, get the set of ids, and clear the set, respectively.
We also added an internal helper method \sContainsUnlocked{}($i$) that checks whether an id $i$ is already in the set without modifying any shared variables; this helper is used by \sAdd{} to determine whether to add the new id or return early.

The implementation in Figure \ref{fig:sparse_set_ops} is designed to be used in a concurrent setting, and it guarantees strict linearizability for the sparse set operations. The proof of strict linearizability is deferred to the appendix.
Two arrays $dense$ and $sparse$ of size $N$ are used to maintain the set of ids, where $N$ is the total number of possible ids.
The variable $k$ tracks the number of ids currently in the set: the first $k$ entries of $dense$ store these ids, while the $sparse$ array maps each id to its index in the $dense$ array if it is in the set, and to $\bot$ otherwise.
In the following example, for the sake of simplicity, we assume the indices of the arrays start from $1$ instead of $0$.
If $k=3$ and the set currently contains ids $\{2, 5, 7\}$, then $dense[1] = 2$, $dense[2] = 5$, $dense[3] = 7$, and $sparse[2] = 1$, $sparse[5] = 2$, $sparse[7] = 3$, while all other entries of $sparse$ are $\bot$.
To search for an id $i$ in the set, we check whether $sparse[i]$ is a valid index into the $dense$ array and whether $dense[sparse[i]] = i$. Both steps take constant time, so the search takes $O(1)$ time.
To add an id $i$ to the set, we first check whether it is already in the set by calling the \textbf{contains({$i$})} operation.
If it is, we return early without modifying the set. Otherwise, we add it to the end of the current set at $dense[k+1]$, update $sparse[i]$ to point to this new index, and increment $k$.
To clear the set, we simply reset $k$ to $0$, which effectively empties the set without modifying the $dense$ and $sparse$ arrays; the next time we add an id, it will overwrite the old values in $dense$ and $sparse$.
To get the set of ids, we iterate through the first $k$ entries of $dense$ and accumulate them into a local variable $result$, which we return at the end.
All operations have a time complexity of $O(1)$, except for \sGetSetUnlocked{}, which has a time complexity of $O(k)$. This implementation uses $O(N \log N)$ bits of space.

Since we use the sparse set to track the ids of processes that have invoked an operation since the last clear, and the number of processes is fixed, we can set the capacity of the sparse set to the total number of processes, and each process can use its unique id.
In the model considered in this work, the history is assumed to be fair, in the sense that if a process invokes an operation then it must continue taking steps until the operation produces a response or the process crashes, and if a process crashes then it eventually recovers (see Section \ref{sec:model}). Under these assumptions, and the fact that sparse set operations are called from critical sections, the liveness properties of the sparse set are straightforward: if a process invokes an operation and does not crash, it will eventually receive a response; if a process crashes while executing an operation, it will eventually recover and be able to invoke a new operation.

The correctness property of the sparse set is strict linearizability. The proof of strict linearizability is deferred to the appendix, but we first give an informal sketch of the proof here.
Informally, the proof argues that the linearization $\mathcal{L}$ obtained from the linearization points in \Cref{tab:sset:lin_points} is a legal history of the abstract sparse set, and then verifies that every linearization point falls strictly between its operation's invocation and response (or before the crash that interrupted it).

Following \Cref{sec:model}, the two update operations linearize at the first persist of $k$ after their write to $k$ -- the explicit persist executed before the operation returns, or an earlier system flush -- as listed in \Cref{tab:sset:lin_points}; the early-return \sAdd{} and \sGetSetUnlocked{} do not modify the abstract state and linearize at their response steps, while the internal helper \sContainsUnlocked{} lies outside the sparse set's sequential specification and requires no linearization point. The write to $k$ precedes the linearization point, but this window lies entirely inside the operation, and the caller invokes all sparse set operations under mutual exclusion; hence no other operation ever observes the effect of an unlinearized update, and a crash occurring before the update is persisted erases the operation without any operation having observed it. Moreover, since \sAdd{} persists $dense[k+1]$ and $sparse[i]$ before writing $k$, the entries exposed by a durable value of $k$ are always durable themselves. Every linearization point precedes its operation's response, and no operation is ever linearized during recovery.
The key technical ingredient is a state invariant: at the end of any history $H$, the abstract set $\S_H$ equals the multiset of the first $k_H$ entries of $dense_H$, and the $dense_H$ and $sparse_H$ arrays are mutual inverses on the indices $1 \le j \le k_H$; the invariant is exempt while an update operation sits between its write to $k$ and its linearization point, a window in which no other operation executes.
We prove this invariant by induction on history length. Each step either (a) fires a linearization point ($\sAdd$'s early return, the first persist of $k$ after $\sAdd$'s increment of $k$ or after $\sClearUnlocked$'s write of $k$, or $\sGetSetUnlocked$'s response), (b) modifies shared state without firing a linearization point (the writes to $dense[k+1]$, $sparse[i]$, and $k$ itself), (c) is an internal step of $\sContainsUnlocked$, or (d) is a crash.
For (b), the writes to $dense[k+1]$ and $sparse[i]$ occur at index $k+1$, which lies outside the invariant's range $1 \le j \le k_H$, so they leave the invariant intact, while the write to $k$ opens the exempt window; for (c), no shared state changes; for (a), the invariant is restored at the persist of $k$ because $k$ is updated only after $dense[k+1]$ and $sparse[i]$ have been set correctly by $\sAdd$, so the new index is consistent the moment the update linearizes, while $\sClearUnlocked$'s write of $k:=0$ vacates the invariant's range entirely and $\sGetSetUnlocked$'s response leaves the state unchanged.
For (d), the explicit persists in lines \ref{sparse_set:add_persist_dense}-\ref{sparse_set:add_persist_sparse} of $\sAdd$ flush $dense$ and $sparse$ before $k$ is written, so whichever subset of writes survives to persistent memory either still satisfies the invariant directly (if the new $k$ has not been flushed, the operation never linearized, is erased by the crash, and the persistent state matches the state before it) or matches a fully-applied operation (if the new $k$ has been flushed, the operation linearized at that flush and takes effect). Subcase~G1 of the appendix proof additionally handles the case in which the crash occurs before the explicit persists, where partial flushes of $dense[k+1]$ or $sparse[i]$ are harmless because they fall outside the invariant's range.
The complete proof, including the formal statements of the state invariant and the per-operation correctness arguments, is given in \Cref{app:sparse_set_proof}.

\section{Proof of Sparse Set Strict Linearizability} \label{app:sparse_set_proof}

\begin{theorem} \label{thm:sset:strict_lin_restated}
	The sparse set implementation described in \Cref{fig:sparse_set_ops} is strictly linearizable.
\end{theorem}

\begin{proof}
	Linearization points for the operations of the sparse set---\sAdd, \sClearUnlocked, and \sGetSetUnlocked---are described in \Cref{tab:sset:lin_points}.

	The sparse set does not use internal locks, and requires the caller to ensure mutual exclusion.
	So, operations \sAdd, \sClearUnlocked, and \sGetSetUnlocked must all be called from a critical section, and no operations can be concurrent with one another.
	As noted earlier, \sContainsUnlocked is only an internal helper method and is excluded from the analysis of linearizability.

	Following \Cref{sec:model}, a non-trivial \sAdd{} and a \sClearUnlocked{} linearize at the first persist of $k$ after their write to $k$ (the explicit persist executed before the operation returns, or an earlier system flush); \sGetSetUnlocked{} and the early-return \sAdd{} do not modify the abstract state and linearize at their response steps.
	An update operation is \emph{pending} between its write to $k$ and the first subsequent persist of $k$; since this window lies inside the operation and the caller ensures mutual exclusion, at most one operation is pending at any time, and no other operation takes a step---in particular, none observes the new value of $k$---while it is.
	Note also that every linearization point falls before its operation's response, and no operation is ever linearized during recovery.

	Let $\mathcal{H}$ be an arbitrary finite history of the sparse set subject to the above restrictions on concurrency.
	Let $\mathcal{L}$ be the linearization of $\mathcal{H}$ with respect to the linearization points described in \Cref{tab:sset:lin_points}.
	Pending \sAdd and \sClearUnlocked operations in $\mathcal{H}$ that have counterparts in $\mathcal{L}$ receive trivial responses, and
		pending \sGetSetUnlocked operations are dropped from the linearization.

	Let $\S_H$ denote the abstract state of the sparse set at the end of $\mathcal{L}$.
	In other words, $\S_H$ is the set of process IDs added since the last \sClearUnlocked operation.

	We will first prove an invariant over $\S$ and the variables of the implementation.
	\begin{lemma} \label{thm:sset:state_invariant}
		For any finite history $H$ of the sparse set at whose end no update operation is pending (i.e., between its write to $k$ and its linearization point),
		\begin{itemize}
\item $\S_H = \bigcup_{j=1}^{k_H} dense_H[j]$ holds.
\item For all $j$ such that $1 \le j \le k_H$, $sparse_H[dense_H[j]] = j$.
		\end{itemize}
		The pending window lies entirely inside a single operation, executed under the caller's mutual exclusion, so no operation ever queries the set while the invariant is exempt.
	\end{lemma}

	\begin{proof}
		We proceed by induction on the number of steps, $c$, in the history $H$.

		In the base case $c=0$, and $H = L = \bg{}$.
		Then $k_H = 0$, and therefore $\S_H = \bigcup_{j=1}^{k_H} dense_H[j] = \emptyset$, so the first clause holds.
		Furthermore, there exists no $j$ such that $1 \le j \le k_H = 0$, so the second clause holds.
		Thus the lemma holds.

		Next, choose an arbitrary $c \geq 0$ and suppose for induction that the lemma holds for any history $H$ of length $c$.
		Fix such a history $H$ and let $H'$ be an extension of $H$ by another step $\sigma$ by some process $p_i$.
		Let $L$ and $L'$ denote the strict linearizations of $H$ and $H'$, respectively.
		We proceed by a case analysis on $\sigma$.

		\noindent\underline{Case~A:} $\sigma$ executes the response step at line \ref{sparse_set:add_exit_early_ret} of \sAdd.
		By \Cref{tab:sset:lin_points}, if the condition at line \ref{sparse_set:add_if_contains} is true, $\sigma$ is the linearization point of $p_i$'s current \sAdd{} call, and so $L'$ extends $L$ by one \sAdd{} operation invoked by $p_i$, which is a trivial state transition where $\S_{H'} = \S_H$.
		The induction hypothesis states that $\S_H = \bigcup_{j=1}^{k_H} dense_H[j]$, and for all $1 \le j \le k_H$, $sparse_H[dense_H[j]] = j$.
		The lemma requires that both its clauses hold at the end of $H'$.
		The lemma follows from the induction hypothesis since $L' = L$, $\sigma$ does not modify $\S_H$ (trivial transition), and does not modify any variables referenced by the invariant.

		\noindent\underline{Case~B:} $\sigma$ assigns $dense[k+1] = i$ or $sparse[i] = k+1$ at line \ref{sparse_set:add_set_dense} - line \ref{sparse_set:add_set_sparse} of \sAdd.
		The induction hypothesis states that $\S_H = \bigcup_{j=1}^{k_H} dense_H[j]$, and for all $1 \le j \le k_H$, $sparse_H[dense_H[j]] = j$.
		The lemma requires that both its clauses hold at the end of $H'$.
		\sAdd reaches these lines only after \sContainsUnlocked{} returns at line \ref{sparse_set:containsUnlocked_ret_early1} or line \ref{sparse_set:containsUnlocked_ret_early2} (meaning $i \notin \S_H$).
Step $\sigma$ maintains $L' = L$, preserves $k$, and does not modify any variable referenced by the invariant within $1 \le j \le k_H$.
		This means $\S_{H'} = \bigcup_{j=1}^{k_{H'}} dense_{H'}[j] = \bigcup_{j=1}^{k_H} dense_H[j] = \S_H$, where $i \notin \bigcup_{j=1}^{k_H} dense_H[j]$, so the first clause holds.
		Step $\sigma$ does not affect any variables in $1 \le j \le k_H$, since $i \notin \S_H$, so the second clause holds.
		Thus, the lemma follows from the induction hypothesis.

		\noindent\underline{Case~C1:} $\sigma$ assigns $k = k + 1$ at line \ref{sparse_set:add_inc_n} of \sAdd.
		By \Cref{tab:sset:lin_points}, $\sigma$ is \emph{not} the linearization point of $p_i$'s current \sAdd{} call: the operation linearizes at the first persist of $k$ after $\sigma$---at line \ref{sparse_set:add_persist_n}, which executes before \sAdd{} returns, or an earlier system flush.
		Hence $L' = L$, and the operation is pending from $\sigma$ until that persist; no other operation takes a step in this window since the caller ensures mutual exclusion, and a crash occurring in it prevents the operation from ever entering the linearization (Case~G).
		At the end of $H'$ an update operation is pending, so the lemma holds vacuously by its exemption.

		\noindent\underline{Case~C2:} $\sigma$ is the first persist of $k$ after the write at line \ref{sparse_set:add_inc_n} of an \sAdd{} call by $p_i$---at line \ref{sparse_set:add_persist_n}, or an earlier system flush of $k$.
		By \Cref{tab:sset:lin_points}, since the condition at line \ref{sparse_set:add_if_contains} was false (meaning $i \notin \S_L$), $\sigma$ is the linearization point of $p_i$'s current \sAdd{} call, and so $L'$ extends $L$ by one \sAdd{} operation invoked by $p_i$, which is the set operation $\S_{H'} = \S_L \cup \{i\}$; the pending window closes at $\sigma$, so the lemma's clauses are again in force at the end of $H'$.
		The induction hypothesis, applied to the prefix of $H$ ending just before the write at line \ref{sparse_set:add_inc_n} (the last point at which the clauses were in force), states that $\S_L = \bigcup_{j=1}^{k_{H'} - 1} dense_H[j]$, and for all $1 \le j \le k_{H'} - 1$, $sparse_H[dense_H[j]] = j$; no variable referenced by the clauses changed since then, other than $k$ itself, which the write incremented to $k_{H'}$.
		It follows from $p_i$'s earlier execution of line \ref{sparse_set:add_set_dense} that $dense_{H'}[k_{H'}] = i$, and from line \ref{sparse_set:add_set_sparse} that $sparse_{H'}[i] = k_{H'}$.
		Therefore
			$\S_{H'} = \S_L \cup \{i\} = \left(\bigcup_{j=1}^{k_{H'} - 1} dense_{H'}[j]\right) \cup \{dense_{H'}[k_{H'}]\} = \bigcup_{j=1}^{k_{H'}} dense_{H'}[j]$, so the first clause holds.
		For the second clause, the range $1 \le j \le k_{H'} - 1$ is unaffected, and for the new index $k_{H'}$,
			$sparse_{H'}[dense_{H'}[k_{H'}]] = sparse_{H'}[i] = k_{H'}$.
		Thus, the second clause holds for all $1 \le j \le k_{H'}$, and the lemma holds.

		\noindent\underline{Case~D:} $\sigma$ executes any step in the helper method \sContainsUnlocked.
		The induction hypothesis states that $\S_H = \bigcup_{j=1}^{k_H} dense_H[j]$, and for all $1 \le j \le k_H$, $sparse_H[dense_H[j]] = j$.
		The lemma requires that both its clauses hold at the end of $H'$.
		The lemma follows from the induction hypothesis since $L' = L$, $\sigma$ does not modify $\S_H$, and does not modify any variables referenced by the invariant.

		\noindent\underline{Case~E1:} $\sigma$ assigns $k = 0$ at line \ref{sparse_set:clear_set_n} of \sClearUnlocked.
		By \Cref{tab:sset:lin_points}, $\sigma$ is \emph{not} the linearization point of $p_i$'s current \sClearUnlocked{} call: the operation linearizes at the first persist of $k$ after $\sigma$---at line \ref{sparse_set:clear_persist_n}, which executes before \sClearUnlocked{} returns, or an earlier system flush.
		Hence $L' = L$, the operation is pending from $\sigma$ until that persist, and a crash occurring in this window prevents the operation from ever entering the linearization (Case~G).
		At the end of $H'$ an update operation is pending, so the lemma holds vacuously by its exemption.

		\noindent\underline{Case~E2:} $\sigma$ is the first persist of $k$ after the write at line \ref{sparse_set:clear_set_n} of a \sClearUnlocked{} call by $p_i$---at line \ref{sparse_set:clear_persist_n}, or an earlier system flush of $k$.
		By \Cref{tab:sset:lin_points}, $\sigma$ is the linearization point of $p_i$'s current \sClearUnlocked{} call, and so $L'$ extends $L$ by one \sClearUnlocked{} operation invoked by $p_i$, which is the set operation $\S_{H'} = \emptyset$; the pending window closes at $\sigma$, so the lemma's clauses are again in force at the end of $H'$.
		Since $k_{H'} = 0$, $\S_{H'} = \bigcup_{j=1}^{0} dense_{H'}[j] = \emptyset$, so the first clause holds.
		There exists no $j$ such that $1 \le j \le k_{H'} = 0$, so the second clause holds.
		Thus, the lemma holds.

		\noindent\underline{Case~F:} $\sigma$ executes the response step at line \ref{sparse_set:getSet_ret} of \sGetSetUnlocked.
		By \Cref{tab:sset:lin_points}, if the operation completes, $\sigma$ is the linearization point of $p_i$'s current \sGetSetUnlocked{} call, and so $L'$ extends $L$ by one \sGetSetUnlocked{} operation invoked by $p_i$, which is a trivial read-only state transition where $\S_{H'} = \S_H$.
		The induction hypothesis states that $\S_H = \bigcup_{j=1}^{k_H} dense_H[j]$, and for all $1 \le j \le k_H$, $sparse_H[dense_H[j]] = j$.
		The lemma requires that both its clauses hold at the end of $H'$.
		The lemma follows from the induction hypothesis since $L' = L$, $\sigma$ does not modify $\S_H$, and does not modify any variables referenced by the invariant.

		\noindent\underline{Case~G:} $\sigma$ is a crash step.
		After $\sigma$, every process stops and loses its private state, and the volatile copy of each variable is reset to its persisted copy.
		First, $L' = L$: no operation linearizes at a crash step, and by \Cref{tab:sset:lin_points} the at most one pending operation---one whose write to $k$ occurred but was not yet persisted---never enters the linearization.
		Its erasure is harmless: the pending operation produced no response, since the explicit persist of $k$ executes before the operation returns, and no other operation took a step---let alone observed the new value of $k$---between its write to $k$ and $\sigma$, so no operation of $L'$ depends on its effect.
		Operations interrupted by $\sigma$ that never wrote $k$ likewise never entered $L$.
		It remains to show that the recovered state---the persistent state at $\sigma$, to which the volatile variables are reset---satisfies the invariant with respect to $L'$, despite possible arbitrary cache line flushes to persistent memory. Observe that the persist operations flushing writes to any shared variables are in lines \ref{sparse_set:add_persist_dense}, \ref{sparse_set:add_persist_sparse}, and \ref{sparse_set:add_persist_n} of \sAdd, and line \ref{sparse_set:clear_persist_n} of \sClearUnlocked.

		\noindent\underline{Subcase~G1:} $\sigma$ is a crash step that occurs before one or both of the explicit persist operations in line \ref{sparse_set:add_persist_dense} - line \ref{sparse_set:add_persist_sparse} of \sAdd.
		If $\sigma$ occurs after the modification of the $dense$ or $sparse$ arrays in line \ref{sparse_set:add_set_dense} - line \ref{sparse_set:add_set_sparse}, but before both get explicitly persisted, one or both of the updates may have been arbitrarily flushed in any order to persistent memory. However, by the same argument as Case B, since neither the modifications of $dense[k+1]$ and $sparse[i]$, nor $\sigma$, modify any variable referenced by the invariant within $1 \le j \le k_H$, the invariant holds from the induction hypothesis.
		Otherwise, if $\sigma$ occurs before any modification of $dense$ or $sparse$, the persistent memory again reflects the state prior to this call to \sAdd, so the invariant always holds.

		\noindent\underline{Subcase~G2:} $\sigma$ is a crash step that occurs before the explicit persist operation in line \ref{sparse_set:add_persist_n} of \sAdd.
		It follows from $p_i$'s earlier execution of line \ref{sparse_set:add_persist_dense} - line \ref{sparse_set:add_persist_sparse} that both the updates to $dense[k+1]$ and $sparse[i]$ must have been flushed to persistent memory.
		If $\sigma$ occurs after the modification of $k$ in line \ref{sparse_set:add_inc_n}, the update may or may not have been flushed to persistent memory.
		If it was, the operation linearized at that flush before $\sigma$ (Case~C2), so it belongs to $L$ and to $L'$, and by the argument of Case~C2 the invariant holds for the recovered state.
		If it was not, the operation is exactly the pending operation that never entered $L'$; the recovered value of $k$ is its pre-operation value, and the persisted updates to $dense[k+1]$ and $sparse[i]$ lie outside the invariant's range $1 \le j \le k_{H'}$ (as in Case~B), so the invariant holds for the recovered state with respect to $L'$.
		Otherwise, if $\sigma$ occurs before any modification of $k$, the operation never linearized, is absent from $L'$, and the persistent memory again reflects the explicit persists of $dense$ and $sparse$ only, so the invariant holds as above.

		\noindent\underline{Subcase~G3:} $\sigma$ is a crash step that occurs before the explicit persist operation in line \ref{sparse_set:clear_persist_n} of \sClearUnlocked.
		If $\sigma$ occurs after the modification of $k$ in line \ref{sparse_set:clear_set_n}, the update may or may not have been flushed to persistent memory.
		If it was, the operation linearized at that flush before $\sigma$ (Case~E2), so it belongs to $L$ and to $L'$, and by the argument of Case~E2 the invariant holds for the recovered state.
		If it was not, the operation is exactly the pending operation that never entered $L'$; \sClearUnlocked{} modifies no variable other than $k$, so the recovered state is the pre-operation persisted state, for which the invariant holds with respect to $L'$ by the induction hypothesis.
		Otherwise, if $\sigma$ occurs before any modification of $k$, the operation never linearized, is absent from $L'$, and the persistent memory reflects the state prior to this call to \sClearUnlocked, so the invariant holds.

		In all cases the recovered state satisfies the invariant with respect to $L'$, thus the lemma holds.

		This concludes the case analysis and the proof of Lemma \ref{thm:sset:state_invariant}.
	\end{proof}

	With \Cref{thm:sset:state_invariant} in hand, we now show that the linearization $\mathcal{L}$ defined by \Cref{tab:sset:lin_points} is a legal history of the sparse set.

	\textbf{Correctness of \sAdd{}.}
	Consider any complete \sAdd{} call by $p_i$.
	Per \Cref{tab:sset:lin_points}, this call may linearize at the response step at line \ref{sparse_set:add_exit_early_ret}.
	This is the case if the condition at line \ref{sparse_set:add_if_contains} is true, which means that lines \ref{sparse_set:containsUnlocked_if_sparse} and \ref{sparse_set:containsUnlocked_if_dense} imply that $1 \le sparse[i] \le k$ and $dense[sparse[i]] = i$, meaning $i \in \S_H$.
	Adding an element already in the set results in a trivial state transition $\S_{H'} = \S_H \cup \{i\} = \S_H$, which matches the action of $\sigma$ in Case A, so this response is correct.
	Otherwise, this call linearizes at the first persist of $k$ after the write at line \ref{sparse_set:add_inc_n}, which occurs no later than the explicit persist at line \ref{sparse_set:add_persist_n}, before the call returns; hence a completed call always takes effect.
	This is the case if the condition at line \ref{sparse_set:add_if_contains} is false, meaning $i \notin \S_H$.
	The response in the abstract state should result in $\S_{H'} = \S_H \cup \{i\}$, which matches the action of $\sigma$ in Case C2, so this response is also correct.

	\textbf{Correctness of \sClearUnlocked{}.}
	Consider any complete \sClearUnlocked{} call by $p_i$.
	This call linearizes at the first persist of $k$ after the write at line \ref{sparse_set:clear_set_n}, which occurs no later than the explicit persist at line \ref{sparse_set:clear_persist_n}, before the call returns; hence a completed call always takes effect.
	Immediately after this point, $k = 0$, which by \Cref{thm:sset:state_invariant} means that the abstract state is $\S_{H'} = \bigcup_{j=1}^{0} dense_{H'}[j] = \emptyset$.
	This matches the specification of a clear operation.

	\textbf{Correctness of \sGetSetUnlocked{}.}
	Consider any complete \sGetSetUnlocked{} call by $p_i$.
	This call linearizes at the response step at line \ref{sparse_set:getSet_ret}.
	The loop from lines \ref{sparse_set:getSet_for} - \ref{sparse_set:getSet_add} iterates over and accumulates the elements of the $dense$ array into the local variable $result$.
	At line \ref{sparse_set:getSet_ret}, $result$ is the value $\bigcup_{j=1}^{k_H} dense_H[j]$, which by \Cref{thm:sset:state_invariant} means the return value equals $\S_H$.
	This matches the value expected from the specification of a get-set operation.

	\textbf{Strict linearizability.}
	By \Cref{tab:sset:lin_points}, every linearization point falls strictly between the invocation and response of its corresponding operation, and no operation is ever linearized during recovery.
	Operations interrupted by a crash that do not take effect -- those that never wrote $k$, and the (at most one) pending operation whose write to $k$ was not persisted before the crash (Case~G) -- do not appear in $\mathcal{L}$; none of them produced a response, and none of their effects was observed by any operation, since the pending window lies inside the operation and the caller ensures mutual exclusion. This satisfies the strict \lin{} requirement that interrupted operations either take effect before the crash or not at all.
	Finally, operations execute under mutual exclusion and each update linearizes before its response, so operations linearize in exactly the order in which their updates become durable, and the state recovered after a crash is the abstract state at the end of $\mathcal{L}$ as of the crash.

	Combining these observations with the legality of $\mathcal{L}$ established by \Cref{thm:sset:state_invariant} concludes the proof.
\end{proof} 

\section{Proof of Universal Construction Liveness} \label{app:liveness}

\begin{proof}[Proof of \Cref{thm:liveness}]
	\emergencystretch=1.5em
	We partition the execution of any \dFAF{} or \resolve{} call into five disjoint segments and argue that each segment terminates within a bounded number of $p_i$'s steps in any fair history:
	\begin{enumerate}
		\item the prologue of \dFAF{} before $p_i$ invokes \FPdFAF{} or \SPdFAF{}, comprising line \ref{txn_phi:dfaf_rec} - line \ref{txn_phi:j_init};
		\item a single invocation of \FPdFAF{};
		\item a single invocation of \SPdFAF{};
		\item the epilogue of \dFAF{} after \FPdFAF{} or \SPdFAF{} returns, comprising line \ref{phi:dfaf_fast_ret} or line \ref{txn_phi:C0} - line \ref{phi:dfaf_slow_ret};
		\item a single invocation of \resolve{}.
	\end{enumerate}
	The overall claim follows by combining these per-segment guarantees with the structure of \dFAF{}, which executes segment~1 once, then segment~2 at most $RETRY\_MAX + 1$ times, then segment~3 at most once, and finally segment~4 once.

	\textbf{Segment~1.}
	Segment~1 accesses the recoverable mutex $RM$ at line \ref{txn_phi:dfaf_rec}, line \ref{txn_phi:dfaf_ent}, and line \ref{txn_phi:dfaf_ex}.
    By the assumed starvation freedom of $RM$ together with the fairness of the history, each of these calls terminates eventually.
	Otherwise, the only step in segment~1 that involves a shared data structure beyond $p_i$'s own entry in the array $A$ is the update to $participantSet$ at line \ref{txn_phi:registerThread}.
	The sparse set implementation of $participantSet$ guarantees that under mutual exclusion, this update completes in a bounded number of $p_i$'s steps.
	All remaining steps of segment~1 access only $A[i]$ (which is logically private to $p_i$ in the sense that no other process writes to it outside of recovery) and the volatile boolean $isRegistered[i]$, neither of which can block $p_i$.
	Hence, segment~1 terminates eventually in any fair history.

	\textbf{Segment~2.}
	A single invocation of \FPdFAF{} attempts one hardware transaction and takes exactly one of three exits, each reached within a bounded number of $p_i$'s steps and without requiring any other process to take a step on $p_i$'s behalf: (i)~the transaction fails to start, in which case $p_i$ returns $\bot$ at line \ref{txn_phi:returnbot}; (ii)~the transaction aborts -- explicitly at line \ref{txn_phi:abort} because $anySlow \vee dirtyP \neq \bot$ holds, in which case $p_i$ returns $\bot$ at line \ref{txn_phi:abort_return}, or because of a conflict, in which case the hardware rolls it back and $p_i$ returns $\bot$ at line \ref{txn_phi:returnbot} -- or the commit at line \ref{txn_phi:commit} does not succeed, in which case $p_i$ returns $\bot$ at line \ref{txn_phi:commit_false_return}; or (iii)~the transaction commits successfully, in which case $p_i$ executes the persist at line \ref{txn_phi:persist_fp} and the single CAS at line \ref{txn_phi:clearDirtyP}, both of which complete in a bounded number of steps, and returns $s \neq \bot$ at line \ref{txn_phi:break}.
	Hence, segment~2 terminates in a bounded number of $p_i$'s steps.

	\textbf{Segment~3.}
	A single invocation of \SPdFAF{} accesses the recoverable mutex $RM$ at line \ref{txn_phi:sprec}, line \ref{txn_phi:spent}, and line \ref{txn_phi:spex}.
	By the assumed starvation freedom of $RM$ together with the fairness of the history, each of these calls terminates eventually.
	The remainder of \SPdFAF{} (line \ref{txn_phi:anyslowTrueSP} - line \ref{txn_phi:sp_return}, excluding the lock accesses just mentioned) has bounded length and only accesses shared variables that, while $p_i$ holds $RM$, cannot be concurrently mutated by any other process in \SPdFAF{} or \resolve{}; concurrent \FPdFAF{} attempts by other processes either abort (because $p_i$ set $anySlow := \KWTrue$ at line \ref{txn_phi:anyslowTrueSP}) or do not contend with $p_i$ in a way that prevents $p_i$ from completing its bounded sequence of steps.
	Hence, segment~3 terminates eventually in any fair history.

	\textbf{Segment~4.}
	The epilogue of \dFAF{} after \FPdFAF{} returns a non-$\bot$ value consists of a single return at line \ref{phi:dfaf_fast_ret}, which involves no shared-memory access.
	The epilogue of \dFAF{} after \SPdFAF{} returns consists of line \ref{txn_phi:C0}, line \ref{txn_phi:persist_det}, and the return at line \ref{phi:dfaf_slow_ret}, which only write to $A[i]$ and execute a persist instruction; none of these steps can be blocked by another process.
	Hence, segment~4 terminates in a bounded number of $p_i$'s steps.

	\textbf{Segment~5.}
	A single invocation of \resolve{} accesses $RM$ at line \ref{txn_phi:rrec}, line \ref{txn_phi:rent}, and line \ref{txn_phi:rex}.
	By the same argument as for segment~3, each of these calls terminates eventually in any fair history.
	The remainder of \resolve{} comprises
	(i) a bounded sequence of accesses to shared variables in line \ref{txn_phi:anyslowTrue} - line \ref{txn_phi:clearDirtyP_r};
	(ii) the global resolution block at line \ref{txn_phi:if_rgi} - line \ref{txn_phi:rgi_done}, whose only loop (at line \ref{txn_phi:rgi_for}) iterates over the entries of $participantSet$ and therefore performs at most $N$ iterations of $O(1)$ steps each, since $participantSet$ contains at most one entry per process, followed by a bounded number of writes and a single persist of the checkpoint;
	(iii) the per-process case analysis on $A[i].C$ at line \ref{txn_phi:case1} - line \ref{txn_phi:case3_persist}, which has bounded length irrespective of the case selected; and
	(iv) the return at line \ref{txn_phi:resret}.
	All of these steps either operate on $p_i$'s private state in $A[i]$ or on shared variables protected by $RM$, and each contributes only a bounded number of $p_i$'s steps.
	Hence, segment~5 terminates eventually in any fair history.

	Combining the per-segment guarantees: every invocation of \dFAF{} by $p_i$ executes segment~1 once, segment~2 at most $RETRY\_MAX + 1$ times, segment~3 at most once, and segment~4 once, each of which terminates in a bounded number of $p_i$'s steps modulo the eventual termination of $RM$ calls in segment~1 and segment~3.
	Hence, every invocation of \dFAF{} eventually returns a response.
	Similarly, every invocation of \resolve{} (i.e., segment~5) eventually returns a response.
	This concludes the proof.
\end{proof} \clearpage
\newpage
\sloppy

\section{Proof of Strict Linearizability of the Universal Construction} \label{app:correctness}

This appendix contains the full proof of strict linearizability of the universal construction presented in \Cref{sec:universal}.
We first establish a sequence of helping lemmas about the bookkeeping variables, then prove the main theorem.

\begin{table*}[ht]
	\centering
	\small
	\begin{tabular}{@{}l >{\raggedright\arraybackslash}p{2.35in} >{\raggedright\arraybackslash}p{1.75in}@{}}
		\toprule
		Operation & Case & Linearization Point \\
		\midrule
		\multirow{2}{*}{\FPdFAF}
		& transaction commits at line \ref{txn_phi:commit}, and $A[i]$ is persisted before the next crash (at line \ref{txn_phi:persist_fp}; at line \ref{txn_phi:persist_sp1} or line \ref{txn_phi:sp_persist}, by a process that observed $dirtyP = i$; or by a system flush)
		& the first persist of $A[i]$ after the commit \\
		\cmidrule(l){2-3}
		& remaining cases
		& N/A (does not take effect) \\
		\midrule
		\multirow{2}{*}{\SPdFAF}
		& the record is sealed at line \ref{txn_phi:seq_set2}, and $A[i]$ is persisted before the next crash (at line \ref{txn_phi:persist_sp2} or by a system flush)
		& the first persist of $A[i]$ after line \ref{txn_phi:seq_set2} \\
		\cmidrule(l){2-3}
		& remaining cases
		& N/A (does not take effect) \\
		\midrule
		\multirow{2}{*}{\resolve}
		& operation runs to completion
		& read of $A[i]$ at line \ref{txn_phi:resret} \\
		\cmidrule(l){2-3}
		& remaining cases
		& N/A (does not take effect) \\
		\bottomrule
	\end{tabular}
	\caption{Linearization points of the operations of the universal construction. Since the seal at line \ref{txn_phi:seq_set2} is written after the update to $S$ at line \ref{txn_phi:setS2}, every linearization point falls after its operation's write to $S$ and before the next crash; no operation is ever linearized during recovery. {\protect \resolve{}} does not modify the abstract state, so it linearizes at the read of $A[i]$ from which its response is computed.}
	\label{tab:lin_point}
\end{table*}

Following \Cref{sec:model}, each operation's linearization point is placed at the first persist of its record after the operation's effect; \Cref{tab:lin_point} lists the linearization points of all operations of the construction.
We refer to the fields of $A[i]$ collectively as $p_i$'s \emph{record}.
Since all fields of $A[i]$ reside on a single cache line, any flush of that line -- whether one of the persist instructions of the algorithm or a flush performed spontaneously by the system -- commits a single point-in-time snapshot of the entire record to persistent memory (assumption (III) of the memory model).
We say that an operation's record is \emph{sealed} once the operation has written its sequence number to $A[i].Seq$ (inside the committed transaction of \FPdFAF{}, or at line \ref{txn_phi:seq_set2} of \SPdFAF{}, which follows the write to $S$ at line \ref{txn_phi:setS2}), and that the record is \emph{persisted} once a snapshot taken at or after the seal, and within the same crash-free interval, has reached persistent memory; by \Cref{tab:lin_point}, the first such flush is exactly the operation's linearization point.
(The crash-free qualification matters: a flush executed after a crash reflects the recovered record, in which the seal of an interrupted operation was never present, and therefore does not persist that operation's record.)
We call an operation that has applied its effect to $S$ (at the \FPdFAF{} commit, or at line \ref{txn_phi:setS2} of \SPdFAF{}) but has not yet linearized \emph{pending-effect}.

\paragraph{Sessions, recovery points, and numbering of transitions.}
We call a maximal crash-free interval of the history a \emph{session}.
In every session other than the first, no process invokes \dFAF{} before the first \resolve{} call of the session has completed (\Cref{sec:model} and Assumption~\ref{ass:rme2det}); we call the execution of line \ref{txn_phi:persist_resolve} by that call the \emph{recovery point} of the session, and we call the start of the execution the recovery point of the first session.
A session that is ended by a crash before any \resolve{} call executes line \ref{txn_phi:persist_resolve} has no recovery point; no \dFAF{} call is invoked, and hence no state transition is applied, in such a session.
Since $globalResolved$ is true initially and, being volatile, reset to false by every crash, and since it is written only at line \ref{txn_phi:rgi_done}, which sets it to true, the global-resolution block (lines \ref{txn_phi:rgi_lastP}--\ref{txn_phi:rgi_done}) is never executed in the first session, and in every later session it is executed at most once, by the first \resolve{} call of the session to enter the critical section of $RM$, which is the call that defines the recovery point if the session has one (Lemma~\ref{lem:globalResolved}).
A \emph{state transition} is an execution of the \FPdFAF{} commit step or of line \ref{txn_phi:setS2}; each state transition is accompanied by a seal that stores into the record of the process performing it the value of $Cnt$ immediately after the transition (line \ref{txn_phi:seq_set}, or line \ref{txn_phi:seq_set2} with the value $nextSeq$ written to $Cnt$ at line \ref{txn_phi:cnt_inc2}), which we call the transition's \emph{sequence number}.
Throughout this appendix, $c$ denotes the value of $Cnt$ at the recovery point of the session under consideration ($c = 0$ for the first session), and the transitions of a session are numbered consecutively from $c+1$ in the order in which they are applied; Lemma~\ref{lem:MCnt} shows that the transition numbered $u$ carries sequence number $u$, and Lemma~\ref{lem:setS} shows that the sequence numbers carried by persisted records are globally unique and that every transition of a session carries a sequence number larger than every sequence number persisted before the session.
For a sequence number $u$ carried by a transition, $S_u$ denotes the value of $S$ immediately after that transition, and $S_c$ denotes the value of $S$ at the recovery point.
The next lemma captures the central synchronization property of the construction: the effect of an operation is never observed by any other process before the operation linearizes.

\begin{lemma}[at most one pending effect] \label{lem:oneVulnerable}
    At any point in time in any session, at most one operation is pending-effect. Moreover, while a pending-effect operation exists, no other operation applies an effect to $S$, and no process reads $S$ outside of the pending-effect operation itself.
\end{lemma}
\begin{proof}
    Effects are applied to $S$ at the commit step of \FPdFAF{} (line \ref{txn_phi:commit}) or at the write to $S$ at line \ref{txn_phi:setS2} of \SPdFAF{}. Consider a pending-effect operation $op$ by a process $p_d$.

    First assume $op$ applied its effect at the commit step of \FPdFAF{}. The committed transaction sealed $op$'s record and set $dirtyP := d$ (line \ref{txn_phi:setDirtyP}) atomically with the effect. We claim that $dirtyP = d$ holds until $A[d]$ is persisted. The value of $dirtyP$ changes only at the following lines.
    (a) The CAS at line \ref{txn_phi:clearDirtyP} succeeds only for the process named by $dirtyP$, and $p_d$ executes it after its own persist of $A[d]$ at line \ref{txn_phi:persist_fp}; a CAS at this line by a process other than $p_d$ -- a process whose own earlier fast-path record was persisted and whose indicator was cleared by a helper, as in (b) -- fails and has no effect.
    (b) The writes at line \ref{txn_phi:clearDirtyP_sp} of \SPdFAF{} and line \ref{txn_phi:clearDirtyP_r} of \resolve{} are executed by a process that read $dirtyP = d$ at line \ref{txn_phi:sp_lastP} or line \ref{txn_phi:r_lastP} and then persisted $A[d]$ at line \ref{txn_phi:persist_sp1} or line \ref{txn_phi:sp_persist}. (The test $lastP \neq i$ that guards these persists can be false only for a value of $dirtyP$ reloaded from persistent memory after a crash, which names no pending-effect operation: within a session, $p_d$ reaches these lines only after returning from \FPdFAF{}, i.e., after persisting $A[d]$ itself.)
    (c) A committed transaction sets $dirtyP$ at line \ref{txn_phi:setDirtyP}, which is impossible while $dirtyP \neq \bot$: every hardware transaction either reads $dirtyP \neq \bot$ at line \ref{txn_phi:ifAbort} and aborts, or is aborted by the conflict between its read set and a write to $dirtyP$.
    Each persist in (a) and (b) is a flush of the sealed record and hence $op$'s linearization point, which establishes the claim.
    While $dirtyP = d$, no \FPdFAF{} applies an effect, by (c), and every \SPdFAF{} and every \resolve{} persists $A[d]$ (and clears $dirtyP$) before reaching any read or write of $S$; so no \SPdFAF{} applies an effect and no process reads $S$ while $op$ is pending-effect.

    Next assume $op$ applied its effect at line \ref{txn_phi:setS2} of \SPdFAF{}. Then $p_d$ holds $RM$ and $anySlow = \KWTrue$ from line \ref{txn_phi:anyslowTrueSP} until line \ref{txn_phi:anyslowFalseSP}, which follows the seal at line \ref{txn_phi:seq_set2} and the persist of $A[d]$ at line \ref{txn_phi:persist_sp2}.
    Mutual exclusion of $RM$ prevents any other \SPdFAF{} and the global-resolution block of any \resolve{} from taking steps in this interval, and $anySlow = \KWTrue$ causes every hardware transaction to abort at line \ref{txn_phi:ifAbort} (or by read-set conflict, as above); hence no other operation applies an effect and no process reads $S$ until $A[d]$ is persisted.

    Finally, the writes to $S$ at lines \ref{txn_phi:rgi_setS}, \ref{txn_phi:rgi_setS2}, and \ref{txn_phi:rgi_setS_ck} of \resolve{} are not effects of any pending operation: as shown in Lemma \ref{lem:setS}, they re-install the value of $S$ determined by records that are already persisted, or by the checkpoint, and therefore create no pending-effect operation.
    Since a new effect can be applied only after the record of the previously pending-effect operation has been persisted, at most one pending-effect operation exists at any time.
\end{proof}

\begin{lemma} \label{lem:globalResolved}
    Assume $t$ is the point in time when a crash occurs. Let $t'$ be the first point in time after $t$ when a process reaches line \ref{txn_phi:anyslowFalse} in \resolve, and assume $[t, t']$ is free of crashes. Then the value of $globalResolved$ at time $t'$ is \KWTrue, and the global-resolution block is executed exactly once in $[t, t']$, by the first \resolve{} call to enter the critical section of $RM$ after $t$.
\end{lemma}
\begin{proof}
    The crash at $t$ resets the volatile flag $globalResolved$ to \KWFalse. Let $\sigma$ be the first \resolve{} call to evaluate the condition at line \ref{txn_phi:if_rgi} after $t$, executed by a process $p$; $\sigma$ exists because some process reaches line \ref{txn_phi:anyslowFalse} at $t'$, and since the block is executed under mutual exclusion of $RM$, $\sigma$ is the first \resolve{} call to enter the critical section after $t$. The only write to $globalResolved$ is at line \ref{txn_phi:rgi_done}, inside the block guarded by line \ref{txn_phi:if_rgi}, which no call has reached in $(t, \sigma)$; hence $p$ finds $globalResolved = \KWFalse$, executes the block, and sets $globalResolved := \KWTrue$ at line \ref{txn_phi:rgi_done} before reaching line \ref{txn_phi:anyslowFalse}. Every later \resolve{} call in the same session finds $globalResolved = \KWTrue$ at line \ref{txn_phi:if_rgi} and skips the block.
\end{proof}

\begin{lemma} \label{lem:setAnySlowResolve}
    Consider a \resolve{} call by a process $p$ that executes the global-resolution block, let $t$ be the point in time when this call executes line \ref{txn_phi:anyslowTrue}, and let $t'$ be the point in time when the same call executes line \ref{txn_phi:persist_resolve}. Then the value of $anySlow$ is \KWTrue{} throughout the time interval $[t, t']$.
\end{lemma}
\begin{proof}
    Both steps belong to the same call, so no crash occurs in $[t, t']$. The process $p$ holds $RM$ throughout $[t, t']$, and $anySlow$ is written only by the holder of $RM$ (at lines \ref{txn_phi:anyslowTrueSP} and \ref{txn_phi:anyslowFalseSP} of \SPdFAF{}, and at lines \ref{txn_phi:anyslowTrue} and \ref{txn_phi:anyslowFalse} of \resolve{}). Since $p$ sets $anySlow$ to \KWTrue{} at $t$ and does not write it again before line \ref{txn_phi:anyslowFalse}, which follows line \ref{txn_phi:persist_resolve}, the value of $anySlow$ remains \KWTrue{} throughout $[t, t']$.
\end{proof}

\begin{lemma} \label{lem:PersistAfterCommit}
    Let $p_i$ be a process executing \FPdFAF, and let $t$ be the point in time when $p_i$ successfully executes line \ref{txn_phi:commit}. Assume $t'$ is the first point in time after $t$ when $A[i]$ is persisted. Then, in $[t, t']$, no update is applied to $S$, to $Cnt$, or to any record $A[j]$ with $j \neq i$ by any process in a \FPdFAF call or a \SPdFAF call.
\end{lemma}
\begin{proof}
    By Lemma \ref{lem:oneVulnerable}, $dirtyP = i$ throughout $[t, t']$. Therefore every \FPdFAF call that starts a transaction in this interval aborts at line \ref{txn_phi:abort} (or by conflict), and every \SPdFAF call that enters the critical section in this interval reads $lastP = i$ at line \ref{txn_phi:sp_lastP} and persists $A[i]$ at line \ref{txn_phi:persist_sp1} before accessing $S$, $Cnt$, or its own record; a \SPdFAF{} call that entered the critical section before $t$ would hold $RM$ with $anySlow = \KWTrue$, contradicting the commit at $t$. Hence $A[i]$ is persisted before any such update.
\end{proof}

The next five lemmas concern a single session; throughout, $c$ denotes the value of $Cnt$ at the session's recovery point, and ``$m$ transitions have been applied'' refers to transitions of the current session.
Recall that the only writes to $Cnt$ outside the global-resolution block are the increment inside the \FPdFAF{} transaction (line \ref{txn_phi:cnt_inc1}) and line \ref{txn_phi:cnt_inc2} of \SPdFAF{}, that the only writes to a field $A[i].Seq$ are the seals at line \ref{txn_phi:seq_set} and line \ref{txn_phi:seq_set2}, and that at the recovery point every record satisfies $A[i].Seq^V = A[i].Seq^P \le c$ (trivially at the start of the execution, and by Lemma~\ref{lem:setS} otherwise).

\begin{lemma} \label{lem:MCnt}
    Let $t$ be the point in time when the $m$-th state transition of a session is applied to $S$. Then $Cnt = c + m$ at $t$, and the transition carries sequence number $c + m$.
\end{lemma}
\begin{proof}
    We prove the claim by induction on $m$. At the recovery point no transition of the session has been applied and $Cnt = c$. Assume the claim for the $k$-th transition, applied at $t_k$ by a process $q$ (or let $t_k$ be the recovery point if $k = 0$), and let $t_{k+1}$ be the time of the $(k+1)$-st transition, applied by a process $r$. We claim that no write to $Cnt$ occurs in $(t_k, t_{k+1})$ other than, possibly, line \ref{txn_phi:cnt_inc2} of $r$'s own \SPdFAF{} call: every write to $Cnt$ is either part of a transition (line \ref{txn_phi:cnt_inc1}) or is executed at line \ref{txn_phi:cnt_inc2} by a \SPdFAF{} call that holds $RM$ with $anySlow = \KWTrue$ and applies its own transition at line \ref{txn_phi:setS2} before any other transition can occur (no transaction commits while $anySlow = \KWTrue$, and no other \SPdFAF{} call holds $RM$). If $r$ applies its transition at the commit step, the committed transaction read $Cnt = c + k$ and wrote $Cnt := c + k + 1$ and $A[r].Seq := c + k + 1$ atomically with the transition. If $r$ applies its transition at line \ref{txn_phi:setS2}, then $r$ read $Cnt = c + k$ at line \ref{txn_phi:nextSeq_set}, wrote $Cnt := c + k + 1$ at line \ref{txn_phi:cnt_inc2} before $t_{k+1}$, and seals its record with the same value at line \ref{txn_phi:seq_set2}. In both cases $Cnt = c + k + 1$ at $t_{k+1}$ and the transition carries sequence number $c + k + 1$.
\end{proof}

\begin{lemma} \label{lem:CntSet}
    If $m$ transitions of the current session have been applied to $S$ by time $t$, then $Cnt \in \{c + m, c + m + 1\}$ at $t$.
\end{lemma}
\begin{proof}
    By Lemma~\ref{lem:MCnt}, $Cnt = c + m$ immediately after the $m$-th transition (or at the recovery point if $m = 0$). As shown in the proof of Lemma~\ref{lem:MCnt}, the only write to $Cnt$ that is not part of a transition is line \ref{txn_phi:cnt_inc2}, which sets $Cnt := c + m + 1$ and is followed, before any other write to $Cnt$, by the $(m+1)$-st transition at line \ref{txn_phi:setS2} of the same call. Hence $Cnt \in \{c + m, c + m + 1\}$ until the $(m+1)$-st transition is applied.
\end{proof}

\begin{lemma} \label{lem:VolPerDiff}
    At any point in time in a session, let $m^V$ and $m^P$ be the largest values of $A[i].Seq^V$ and $A[i].Seq^P$, respectively, over all $i$. Then $m^V - m^P \in \{0, 1\}$.
\end{lemma}
\begin{proof}
    At the recovery point $m^V = m^P$. By Lemma~\ref{lem:MCnt}, each seal increases $m^V$ by one, and we show that the next seal occurs only after the sealed record has been persisted, which restores $m^V = m^P$. If the seal is the commit step of \FPdFAF{} by $p_j$, the same transaction set $dirtyP := j$, and by Lemma~\ref{lem:oneVulnerable} no transaction commits and no \SPdFAF{} reads $S$ -- let alone seals a record -- before $A[j]$ is persisted. If the seal is line \ref{txn_phi:seq_set2} of \SPdFAF{} by $p_j$, then $p_j$ holds $RM$ with $anySlow = \KWTrue$ until after the persist at line \ref{txn_phi:persist_sp2}, so no other process seals a record before $A[j]$ is persisted (at that persist, or earlier by a system flush). Hence $m^V - m^P \in \{0, 1\}$ throughout the session.
\end{proof}

\begin{lemma} \label{lem:CntVol}
    At any point in time in a session, if $m^V$ is the largest value of $A[i].Seq^V$ over all $i$, then $Cnt \geq m^V$.
\end{lemma}
\begin{proof}
    At the recovery point $Cnt = c \geq m^V$. Afterwards, $Cnt$ is incremented at the same time as (line \ref{txn_phi:cnt_inc1}) or before (line \ref{txn_phi:cnt_inc2}) each write to a field $A[i].Seq$, and each such write stores the current value of $Cnt$ (Lemma~\ref{lem:MCnt}); hence the claim.
\end{proof}

\begin{lemma} \label{lem:CntPer}
    At any point in time in a session, if $m^P$ is the largest value of $A[i].Seq^P$ over all $i$, then $Cnt \geq m^P$.
\end{lemma}
\begin{proof}
    This follows from Lemma \ref{lem:VolPerDiff} and Lemma \ref{lem:CntVol}: $m^V \in \{m^P, m^P + 1\}$ and $Cnt \geq m^V$.
\end{proof}

\begin{lemma} \label{lem:HelpSeq_parity}
    Let $t$ be a point in time in some session with recovery-point value $c$, and assume that at $t$, $A[i].Seq^P = m$ for some $m > c$, and that $A[i].Seq^P$ is the largest $A[j].Seq^P$ over all $j$. If $A[i].HelpSeq^P \neq m \bmod 2$ at $t$, then $p_i$ has started, after sealing the transition with sequence number $m$ and before $t$, a \SPdFAF{} call that attempts the transition with sequence number $m + 1$, and the last flush of $A[i]$ before $t$ committed a snapshot taken after the write to $A[i].HelpSeq$ at line \ref{txn_phi:helpSeq_set2} of that call and before its seal at line \ref{txn_phi:seq_set2}.
\end{lemma}
\begin{proof}
    Since $m > c$ and every record satisfies $A[j].Seq^P \le c$ at the recovery point, the snapshot of $A[i]$ that holds $Seq = m$ was taken in the current session, at or after the seal of the transition with sequence number $m$ by $p_i$ (line \ref{txn_phi:seq_set} inside a committed transaction, in which case all fields of $A[i]$ were updated atomically, or line \ref{txn_phi:seq_set2}, which follows the write $A[i].HelpSeq := m \bmod 2$ at line \ref{txn_phi:helpSeq_set2} of the same call). Hence the first flush committing such a snapshot, at some time $t' < t$, yields $A[i].HelpSeq^P = m \bmod 2$.

    After that seal and within the session, $A[i].HelpSeq$ is written only by a subsequent \dFAF{} call of $p_i$: inside a committed \FPdFAF{} transaction, together with a new value of $A[i].Seq$, or at line \ref{txn_phi:helpSeq_set2} of a \SPdFAF{} call. (The writes of \resolve{} at lines \ref{txn_phi:case1}--\ref{txn_phi:case3_persist} do not touch $HelpSeq$, and in any case $p_i$ invokes \resolve{} only in a later session.) A snapshot containing the writes of a committed transaction contains $A[i].Seq > m$, contradicting the maximality of $m$ at $t$, since persisted sequence numbers never decrease. Hence, if $A[i].HelpSeq^P \neq m \bmod 2$ at $t$, the last flush before $t$ committed a snapshot taken after line \ref{txn_phi:helpSeq_set2} and before line \ref{txn_phi:seq_set2} of a subsequent \SPdFAF{} call by $p_i$. It remains to show that this call attempts the transition with sequence number $m + 1$, i.e., that it reads $Cnt = m$ at line \ref{txn_phi:nextSeq_set}. If a transition with sequence number $m' > m$ had been applied before that read, its record would have been persisted before the call read $S$ at line \ref{txn_phi:readS2} (by Lemma~\ref{lem:oneVulnerable}, the call persists the pending record at line \ref{txn_phi:persist_sp1} before reading $S$), so a persisted sequence number $m' > m$ would exist at $t$, contradicting the maximality of $m$. Hence exactly the transitions with sequence numbers up to $m$ have been applied at the read, so $Cnt \in \{m, m + 1\}$ by Lemma~\ref{lem:CntSet}, and $Cnt = m + 1$ is impossible since it would require a \SPdFAF{} call that executed line \ref{txn_phi:cnt_inc2} but not yet line \ref{txn_phi:setS2}, which could only be the call under consideration, and it has not yet reached line \ref{txn_phi:cnt_inc2}. Therefore $nextSeq = m + 1$ and $A[i].HelpSeq^P = (m + 1) \bmod 2$.
\end{proof}

\begin{lemma} \label{lem:HelpSeq}
    Under the hypotheses of Lemma~\ref{lem:HelpSeq_parity}, if $A[i].HelpSeq^P = m \bmod 2$ at $t$, then $A[i].Help^P = S_m$ at $t$.
\end{lemma}
\begin{proof}
    As in the proof of Lemma~\ref{lem:HelpSeq_parity}, the persisted snapshot of $A[i]$ at $t$ was taken at or after the seal of the transition with sequence number $m$ -- hence at or after the write $A[i].Help := S_m$, which is part of the committed transaction (line \ref{txn_phi:helpS}) or precedes the seal at line \ref{txn_phi:seq_set2} (line \ref{txn_phi:helpS2}) -- and before any later seal by $p_i$. The only write to $A[i].Help$ in between is line \ref{txn_phi:helpS2} of a subsequent \SPdFAF{} call by $p_i$, which is preceded in program order by the write $A[i].HelpSeq := (m + 1) \bmod 2$ at line \ref{txn_phi:helpSeq_set2} of the same call (the proof of Lemma~\ref{lem:HelpSeq_parity} shows that such a call attempts the transition with sequence number $m + 1$). A snapshot containing the new value of $Help$ therefore also contains $HelpSeq = (m + 1) \bmod 2$. Since $A[i].HelpSeq^P = m \bmod 2$, the snapshot predates that write, and $A[i].Help^P = S_m$.
\end{proof}

\begin{lemma}[recovery] \label{lem:setS}
    Let $t$ be a point in time when a crash happens, let $c = ckCnt^P$ at $t$, and let $m$ be the largest value of $A[j].Seq^P$ over all processes $j$ at $t$.
    Let $t'$ be the first point in time after $t$ when a process executes line \ref{txn_phi:persist_resolve} in \resolve{}, i.e., the first recovery point after $t$. Then:
    \begin{enumerate}[label=(\roman*),leftmargin=*]
        \item $m \geq c$; every process $j$ with $A[j].Seq^P > c$ at $t$ belongs to $participantSet$ at $t$, and its record was sealed after the most recent recovery point preceding $t$; the persisted sequence numbers exceeding $c$ at $t$ are pairwise distinct; and among the state transitions applied since that recovery point, those whose sealed records were persisted before $t$ are exactly the ones with sequence numbers at most $m$;
        \item at $t'$, $S^V = ckS^V = ckS^P = S_m$ and $Cnt^V = ckCnt^V = ckCnt^P = m$, where $S_m$ is the value of $S$ after the transition with sequence number $m$ if $m > c$, and $S_m = ckS^P$ at $t$ if $m = c$;
        \item at $t'$, every record satisfies $A[j].Seq^V = A[j].Seq^P \le m$, and $participantSet$ is cleared (line \ref{txn_phi:clearSet}) before any process registers in the new session.
    \end{enumerate}
\end{lemma}
\begin{proof}
    We prove by induction on the number of crashes that the following properties hold at every crash $t$, where $c = ckCnt^P$ and $m$ is the largest persisted sequence number at $t$:
    \begin{enumerate}[label=(\alph*),leftmargin=*]
        \item if no persisted record carries a sequence number greater than $ckCnt^P$, then $ckS^P$ is the value of $S$ after the transition with sequence number $ckCnt^P$ ($s_0$ if $ckCnt^P = 0$);
        \item $m \geq c$, every process $j$ with $A[j].Seq^P > c$ is in $participantSet$, and every record with $A[j].Seq^P > c$ was sealed after the most recent recovery point preceding $t$;
        \item the persisted sequence numbers exceeding $c$ are pairwise distinct, and among the state transitions applied since the most recent recovery point preceding $t$, those whose sealed records were persisted before $t$ are exactly the ones with sequence numbers at most $m$.
    \end{enumerate}
    Property (i) is the conjunction of (b) and (c); properties (ii) and (iii) follow from (a)--(c) by the \emph{recovery step} below.

    \emph{State at a recovery point.} Consider a session and its recovery point $t_0$. If the session is the first one, then at $t_0$ all variables hold their initial values: $S = ckS = s_0$, $Cnt = ckCnt = 0$, every $A[j].Seq = 0$, and $participantSet = \emptyset$; moreover the global-resolution block is never executed in this session, since $globalResolved$ is true throughout it. Otherwise $t_0$ is the point at which the first \resolve{} call of the session executes line \ref{txn_phi:persist_resolve}, and we assume that the recovery step below has established, for the crash $t_{-1}$ preceding $t_0$ with largest persisted sequence number $m_{-1}$: $S^V = ckS^V = ckS^P$, $Cnt^V = ckCnt^V = ckCnt^P = m_{-1}$, every record satisfies $A[j].Seq^V = A[j].Seq^P \le m_{-1}$, and the call clears $participantSet$ at line \ref{txn_phi:clearSet} before any other process accesses the shared variables of the object. In both cases, writing $c$ for the value of $Cnt$ at $t_0$: $ckCnt = c$, no record carries a sequence number greater than $c$, $ckS = S$ is the value of $S$ at the recovery point (which is $S_c$ by definition), and $participantSet$ is empty before the first registration of the session.

    \emph{Session step: from the recovery point $t_0$ to the next crash $t$.} The checkpoint is not written between $t_0$ and $t$: the block that writes it has already passed line \ref{txn_phi:persist_resolve}, and by Lemma~\ref{lem:globalResolved} it is executed at most once per session; a spontaneous flush of the checkpoint line commits the same values that were persisted at $t_0$. Hence (a) holds at $t$. By Lemma~\ref{lem:MCnt}, the transitions of the session carry the sequence numbers $c+1, c+2, \ldots$ in order, and by Lemma~\ref{lem:VolPerDiff} the record of the transition with sequence number $u+1$ is sealed only after the record of the transition with sequence number $u$ has been persisted; hence the transitions of the session whose sealed records were persisted before $t$ are exactly those with sequence numbers $c+1, \ldots, m$, where $m \ge c$ is the largest persisted sequence number at $t$: by the state at $t_0$ described above, the largest sequence number carried by any record at $t_0$ is $c$ (it is $0$ in the first session, and otherwise $m_{-1}$, which is carried by a record), persisted sequence numbers never decrease, and every persisted sequence number exceeding $c$ at $t$ was written by the seal of one of these transitions. The persisted sequence numbers exceeding $c$ at $t$ are pairwise distinct: distinct transitions carry distinct numbers, and a record holds a single number, namely that of the last persisted seal of its owner, since a later seal by the same process carries a larger number. A record with $A[j].Seq^P > c$ at $t$ was therefore sealed by $p_j$ during the session, inside a \dFAF{} call that $p_j$ invoked after $t_0$; since $isRegistered[j]$ is reset by every crash, the first such call registered $p_j$ at line \ref{txn_phi:registerThread} (an \sAdd{} operation, which persists its update before returning) after $participantSet$ was cleared and before the seal; as the set is not cleared again in the session, $p_j \in participantSet$ at $t$. This establishes (b) and (c) at $t$. In particular, no persisted sequence number is ever reused: every transition of the session carries a number larger than $c$, and $c$ is at least every number persisted before the session.

    \emph{Recovery step: from the crash $t$ to the recovery point $t'$.} Assume (a)--(c) at $t$, and let $q$ be the process executing the first \resolve{} call that reaches line \ref{txn_phi:rgi_lastP} after $t$. By Assumption~\ref{ass:rme2det} and mutual exclusion of $RM$, no other process accesses the shared variables of the object until this call completes (every other process's first call after the crash is a \resolve{} that waits at $RM$), so no record and no shared variable other than those written by $q$ changes; in particular, the volatile copy of every record equals its persisted copy at $t$ (the copies were reloaded at the crash, and the helper persist at line \ref{txn_phi:sp_persist}, the only access to a record before line \ref{txn_phi:rgi_lastP}, does not modify it). The loop at line \ref{txn_phi:rgi_for} therefore scans every record with $A[j].Seq^P > c$, by (b), and selects $lastP = j^*$ with $A[j^*].Seq = m$ if $m > c$, and $lastP = -1$ if $m = c$ (the maximum is unique by (c)).
    If $m > c$, then $A[j^*].Seq^P = m > c$ is the largest persisted sequence number, so Lemmas~\ref{lem:HelpSeq_parity} and~\ref{lem:HelpSeq} apply to $A[j^*]$ at $t$. If the parity test at line \ref{txn_phi:rgi_helpseq_check} succeeds, $q$ assigns $S := A[j^*].Help = S_m$ at line \ref{txn_phi:rgi_setS}. Otherwise, by Lemma~\ref{lem:HelpSeq_parity}, the persisted snapshot of $A[j^*]$ was taken during a \SPdFAF{} call of $p_{j^*}$ attempting the transition with sequence number $m + 1$, after line \ref{txn_phi:helpSeq_set2} and before line \ref{txn_phi:seq_set2} of that call, so that attempt was never persisted and never linearized. The snapshot contains the write $A[j^*].NextRet := s$ at line \ref{txn_phi:nxret2} of that call, where $s$ is the value read from $S$ at line \ref{txn_phi:readS2}; this value is $S_m$, since by the proof of Lemma~\ref{lem:HelpSeq_parity} exactly the transitions with sequence numbers up to $m$ had been applied at that read, and $p_{j^*}$'s own write to $S$ at line \ref{txn_phi:setS2}, if executed before $t$, does not affect the value recorded at line \ref{txn_phi:nxret2}. Hence $q$ assigns $S := A[j^*].NextRet = S_m$ at line \ref{txn_phi:rgi_setS2}. In both cases $q$ then assigns $Cnt := m$ at line \ref{txn_phi:rgi_setCnt}.
    If $m = c$, then $q$ assigns $S := ckS$ and $Cnt := ckCnt$ at lines \ref{txn_phi:rgi_setS_ck}--\ref{txn_phi:rgi_setCnt_ck}; by (a), $ckS^V = ckS^P = S_c = S_m$ and $ckCnt^V = ckCnt^P = c = m$. (This case covers, in particular, a persisted copy of $S$ that was flushed spontaneously after a fast-path commit whose record was never persisted: the recovered value of $S$ is overwritten regardless of its content.)
    Then $q$ writes $ckS := S_m$ at line \ref{txn_phi:ck_setS}, $ckCnt := m$ at line \ref{txn_phi:ck_setCnt}, and persists both at line \ref{txn_phi:persist_resolve}; if $q$ is not interrupted, this execution of line \ref{txn_phi:persist_resolve} is $t'$, and at $t'$ the volatile and persisted copies of $ckS$ and $ckCnt$ agree, which proves (ii). Moreover, every record satisfies $A[j].Seq^V = A[j].Seq^P \le m$ at $t'$, and $q$ clears $participantSet$ at line \ref{txn_phi:clearSet} before completing, which proves (iii) and establishes the state at the recovery point assumed above (with $m$ in the role of $c$).

    \emph{Interrupted recovery.} Suppose instead that the call by $q$ is interrupted by a crash $t_2$ before it executes line \ref{txn_phi:persist_resolve}. No record and no entry of $participantSet$ has changed since $t$, and no recovery point lies between $t$ and $t_2$, so (b) and (c) hold at $t_2$ with the same $m$ and with $c_2 = ckCnt^P$ at $t_2$ in the role of $c$ (as shown next, $c_2 \in \{c, m\}$), and it remains to verify (a) at $t_2$. Since $ckS$ and $ckCnt$ reside on one cache line and stores to a single cache line reach persistent memory in program order (\Cref{sec:prelim}), the persisted checkpoint at $t_2$ is one of: the old pair, for which (a) holds by assumption; the pair $\bg{S_m, c}$, if a spontaneous flush occurred after line \ref{txn_phi:ck_setS} and before line \ref{txn_phi:ck_setCnt}; or the new pair $\bg{S_m, m}$. In the second case, if $m > c$ then a persisted record carries a sequence number greater than $ckCnt^P = c$ and (a) holds vacuously, and if $m = c$ then $S_m = S_c$ and the pair equals the old one. In the third case $ckCnt^P = m$ is the largest persisted sequence number and $ckS^P = S_m$, so (a) holds. Thus (a)--(c) hold at $t_2$, and the first recovery point after $t$ coincides with the first recovery point after $t_2$, for which the recovery step applies with $c_2 = ckCnt^P$ at $t_2$ and the same $m$; its outcome is the same, since in the third case $m = c_2$ and $q$'s successor installs $ckS^P = S_m$, and otherwise $c_2 = c$ and the scan examines the same records as at $t$, for which the conclusions of Lemmas~\ref{lem:HelpSeq_parity} and~\ref{lem:HelpSeq} established at $t$ still hold. This completes the induction and the proof.
\end{proof}

\begin{lemma} \label{lem:seq_cnt}
    In the setting of Lemma~\ref{lem:setS}, at $t'$, $Cnt^V = ckCnt^V = ckCnt^P = m$, and $m$ is the largest sequence number carried by any record, volatile or persisted.
\end{lemma}
\begin{proof}
    This is part (ii) and part (iii) of Lemma~\ref{lem:setS}.
\end{proof}

\begin{proof}[Proof of \Cref{thm:strict_lin}]
    The linearization points for the operations of the generic construction are summarized in \Cref{tab:lin_point}.
    Recall the dispatch structure: \dFAF{} invokes \FPdFAF{} at most $RETRY\_MAX + 1$ times, returning the first non-$\bot$ result, and otherwise invokes \SPdFAF{} once; \resolve{} runs a single passage through $RM$ and the global resolution block.
    The linearization point of a \dFAF{} call is therefore the linearization point of either its first successful \FPdFAF{} attempt or, if all attempts return $\bot$, its single \SPdFAF{} call.

    It remains to show that the generic construction is strictly linearizable with respect to the linearization points determined in \Cref{tab:lin_point}. Following the proof approach of \cite{detobj}, we investigate the correctness of the generic construction with respect to the implemented object type, which is a subset of Moridi et al.'s UDSS \cite{dss2}.

    We first prove a state invariant in Lemma \ref{lem:state_invariant}.

    \begin{lemma} \label{lem:state_invariant}
        Let $H$ be an arbitrary finite history of the generic construction and let $L$ be the linearization of $H$ with respect to the linearization points determined in Table \ref{tab:lin_point}. Finally, let $(s, \Am, \Tm, \Rm)$ be the abstract state of the implemented object at the end of $L$.
        Recall that $s$ is the state of the underlying non-detectable type (in our case \FAF),
			$\Am[i]$ identifies the signature (in our case the function $\phi$)
			of the last detectable operation by $p_i$ in $L$, $\Tm[i]$ is the tag argument of this operation, and $\Rm[i]$ is the operation's response.
		Recall also that $\Am[i] = \Tm[i] = \Rm[i] = \bot$ if $p_i$ does not have any detectable operation in $L$.
		Then the state $(s, \Am, \Tm, \Rm)$ is related to the variables of the generic construction at the end of $H$ as follows. For every process $p_i$:
        \begin{itemize}
			\item if $A[i].C \in \bc{0, 1}$, and $p_i$ does not have a pending \FPdFAF operation that has committed without its record having been persisted,
			then $\Am[i] = A[i].NextOp$, $\Tm[i] = A[i].NextTag$, and $\Rm[i] = A[i].NextRet$
			\item if $A[i].C = 2$ then $\Am[i] = A[i].PrevOp$, $\Tm[i] = A[i].PrevTag$, and $\Rm[i] = A[i].PrevRet$
			\item if $A[i].C = 3$ and the \SPdFAF operation in which $p_i$ most recently assigned $A[i].C = 3$ at line \ref{txn_phi:C3} has linearized (its record, sealed at line \ref{txn_phi:seq_set2}, has been persisted),
			then $\Am[i] = A[i].NextOp$, $\Tm[i] = A[i].NextTag$, and $\Rm[i] = A[i].NextRet$
			\item if $A[i].C = 3$ and that operation has not linearized,
			then $\Am[i] = A[i].PrevOp$, $\Tm[i] = A[i].PrevTag$, and $\Rm[i] = A[i].PrevRet$
			\item if $A[i].C = 0$ and $p_i$ has a pending \FPdFAF operation whose transaction has committed but whose record has not yet been persisted,
			then $\Am[i] = A[i].PrevOp$, $\Tm[i] = A[i].PrevTag$, and $\Rm[i] = A[i].PrevRet$
		\end{itemize}
		Moreover, $s = S^V$, except possibly (i) while a pending-effect operation exists, i.e., between an operation's write to $S$ and its linearization point -- an interval in which no process reads $S$, by Lemma \ref{lem:oneVulnerable} -- and (ii) in the interval from a crash step until the first subsequent \resolve{} call executes line \ref{txn_phi:persist_resolve}; $s = S^V$ is restored at the linearization point ending interval (i), and at line \ref{txn_phi:persist_resolve} ending interval (ii), where additionally $s = ckS^P = S^V$ holds.
		In other words, the per-process bookkeeping of the generic construction is consistent with the abstract state of the implemented object at the end of any history, and the volatile shared state $S$ agrees with the abstract state at all times except during the unobservable window between an operation's effect and its linearization point, and during the window between a crash and the completion of the global-resolution step of the first \resolve{} that follows it.
		Note the fifth clause: a committed \FPdFAF{} sets $A[i].C := 0$ atomically with its commit, but the operation linearizes only when its record is persisted; until then, $p_i$'s most recent operation in $L$ is still the one described by $Prev{*}$, which the wrapper saved before the attempt.
\end{lemma}
    \begin{proof}
    We proceed by induction on the number of steps, $k$, in the history $H$.
	We will use subscript notation in reference to the value of a program variable or abstract state component at the end of a history, for example denoting the value of $A[i].NextRet$ at the end of $H$ by $A[i].NextRet_H$, or denoting the value of $\Am[i]$ at the end of a linearization $L$ of $H$ by $\Am_L[i]$.

	In the base case $k=0$, and $H = L = \bg{}$.
	Then $A[i].C_H = 0$, $A[i].NextOp_H = A[i].NextTag_H = A[i].NextRet_H = \bot$, and $S_H = s_0$ by initialization.
	Similarly, $\Am_L[i] = \Tm_L[i] = \Rm_L[i] = \bot$ and $s_L = s_0$ by definition of the initial state of the UDSS.
	The lemma holds since $\Am_L[i] = A[i].NextOp_H$, $\Tm_L[i] = A[i].NextTag_H$, $\Rm_L[i] = A[i].NextRet_H$, and $s_L = S_H$.

	Next, choose an arbitrary $k \geq 0$ and suppose for induction that the lemma holds for any history $H$ of length $k$.
	Fix such a history $H$ and let $H'$ be an extension of $H$ by another step $\sigma$ by some process $p_i$.
	Let $L$ and $L'$ denote the strict linearizations of $H$ and $H'$, respectively.
	We proceed by a case analysis on $\sigma$.
	Steps where $p_i$ accesses $RM$, or where $p_i$ merely reads a program variable or any step inside a transaction, are excluded from the analysis since the lemma follows directly from the induction hypothesis in those cases.
	A successful execution of a \FPdFAF transaction is treated as a single atomic step, since hardware transactional memory makes its body indivisible from the standpoint of any other process. We refer to this composite step as the \emph{\FPdFAF commit step}, and its effects are precisely the changes made by the body of the transaction in lines \ref{txn_phi:readS} to \ref{txn_phi:setDirtyP} which are effected at line \ref{txn_phi:commit}. An aborted transaction (line \ref{txn_phi:abort}) does not modify any shared variable and is excluded from the analysis.
	Persist instructions and system flushes are excluded when they affect neither the abstract state nor the invariant; the exceptions are the flush that constitutes an operation's linearization point -- the first persist of a pending operation's sealed record (Cases~E2 and~J2) -- and line \ref{txn_phi:persist_resolve} (Case~S). Updates to variables that do not appear in the invariant ($anySlow$, $dirtyP$, $globalResolved$, $isRegistered$, $participantSet$, $ckS$, and $ckCnt$) and the writes to $Cnt$ at lines \ref{txn_phi:rgi_setCnt} and \ref{txn_phi:rgi_setCnt_ck} are likewise excluded; the values written to the checkpoint are characterized by Lemma \ref{lem:setS}.
	The response step of a completed \resolve{} at line \ref{txn_phi:resret} is its linearization point per \Cref{tab:lin_point} and extends $L$ by one \resolve{} operation; since \resolve{} does not modify the abstract state of the UDSS, no clause of the invariant is affected by this step, and the correctness of the returned triplet is established after the induction.
	Invocation steps, and the response steps of \dFAF{}, change no program variable and carry no linearization point, and are likewise excluded from the analysis.
	Finally, recall from \Cref{tab:lin_point} that a \dFAF{} operation linearizes at the first persist of its sealed record; an operation that has applied its effect to $S$ but whose record has not yet been persisted -- a \emph{pending-effect} operation, of which at most one exists at any time by Lemma \ref{lem:oneVulnerable} -- is not yet in $L$, and if a crash intervenes before its record is persisted, it never enters $L$.
	Consequently $L'$ always extends $L$: no step removes operations from the linearization, and a crash step simply prevents the pending-effect operation, if one exists, from ever entering it (Case~R).

	For brevity, throughout the case analysis we write \emph{``$Next^*$ holds''} as shorthand for the three equalities
		$\Am_L[i] = A[i].NextOp_H$, $\Tm_L[i] = A[i].NextTag_H$, and $\Rm_L[i] = A[i].NextRet_H$,
	and \emph{``$Prev^*$ holds''} for the analogous three equalities with $A[i].PrevOp_H$, $A[i].PrevTag_H$, and $A[i].PrevRet_H$.

	\noindent\underline{Case~A:} $\sigma$ assigns $A[i].C = 1$ at line \ref{txn_phi:C1} of \dFAF.
	By assumption, $p_i$ may only invoke \dFAF{} if it has no pending \resolve{} call, and either this is its first operation invocation or its previous operation was a completed \dFAF{} or \resolve{}. In either case, $A[i].C_H = 0$ holds either by initialization or by the action of $p_i$'s last operation, and so the induction hypothesis states that $\Am_L[i] = A[i].NextOp_H$, $\Tm_L[i] = A[i].NextTag_H$, $\Rm_L[i] = A[i].NextRet_H$, and $s_L = S_H$.
	The lemma requires the same equalities at the end of $H'$ since $A[i].C_{H'} = 1$ falls within the first clause of the invariant.
	The lemma follows from the induction hypothesis since $\sigma$ maintains $L' = L$ and does not affect any variable other than $A[i].C$.

	\noindent\underline{Case~B:} $\sigma$ updates $A[i].PrevSeq$, $A[i].PrevOp$, $A[i].PrevTag$ or $A[i].PrevRet$ at line \ref{txn_phi:prseq} - line \ref{txn_phi:prret} of \dFAF.
	Then $A[i].C_H = 1$ holds by $p_i$'s earlier execution of line \ref{txn_phi:C1}.
	The induction hypothesis states that
		$\Am_L[i] = A[i].NextOp_H$, $\Tm_L[i] = A[i].NextTag_H$, $\Rm_L[i] = A[i].NextRet_H$, and $s_L = S_H$.
	Since $A[i].C_{H'} = 1$, the lemma requires the same equalities at the end of $H'$.
	The lemma follows from the induction hypothesis since $\sigma$ maintains $L' = L$ and does not affect any variable referenced by the first clause of the invariant.

	\noindent\underline{Case~C:} $\sigma$ assigns $A[i].C = 2$ at line \ref{txn_phi:C2} of \dFAF.
	Then $A[i].C_H = 1$ holds by $p_i$'s earlier execution of line \ref{txn_phi:C1}.
	The induction hypothesis states that
		$\Am_L[i] = A[i].NextOp_H$, $\Tm_L[i] = A[i].NextTag_H$, $\Rm_L[i] = A[i].NextRet_H$, and $s_L = S_H$.
	Since $A[i].C_{H'} = 2$, the lemma requires
		$\Am_{L'}[i] = A[i].PrevOp_{H'}$, $\Tm_{L'}[i] = A[i].PrevTag_{H'}$, $\Rm_{L'}[i] = A[i].PrevRet_{H'}$, and $s_{L'} = S_{H'}$.
	Step $\sigma$ maintains $L' = L$ and does not modify any variable other than $A[i].C$,
		and so the lemma holds by $p_i$'s prior execution of line \ref{txn_phi:prop} to line \ref{txn_phi:prret}, which copy $A[i].NextOp$, $A[i].NextTag$, and $A[i].NextRet$ to $A[i].PrevOp$, $A[i].PrevTag$, and $A[i].PrevRet$, respectively.

	\noindent\underline{Case~D:} $\sigma$ updates $A[i].NextOp$ or $A[i].NextTag$ at line \ref{txn_phi:nxop} or line \ref{txn_phi:nxtag} of \dFAF.
	Then $A[i].C_H = 2$ holds by $p_i$'s earlier execution of line \ref{txn_phi:C2}.
	The induction hypothesis states that
		$\Am_L[i] = A[i].PrevOp_H$, $\Tm_L[i] = A[i].PrevTag_H$, $\Rm_L[i] = A[i].PrevRet_H$, and $s_L = S_H$.
	Since $A[i].C_{H'} = 2$, the lemma requires
		$\Am_{L'}[i] = A[i].PrevOp_{H'}$, $\Tm_{L'}[i] = A[i].PrevTag_{H'}$, $\Rm_{L'}[i] = A[i].PrevRet_{H'}$, and $s_{L'} = S_{H'}$.
	The lemma follows from the induction hypothesis since $\sigma$ maintains $L' = L$, preserves $A[i].C = 2$, and does not affect any variable referenced by the second clause of the invariant.

	\noindent\underline{Case~E1:} $\sigma$ is a successful \FPdFAF{} commit step at line \ref{txn_phi:commit} of \FPdFAF{} invoked by $p_i$.
	Then $A[i].C_H = 2$ holds since the \dFAF{} wrapper sets $A[i].C := 2$ at line \ref{txn_phi:C2} prior to entering the retry loop, and \FPdFAF{} does not modify $A[i].C$ outside of a successful transaction (which is what $\sigma$ now performs).
	The induction hypothesis states that
		$\Am_L[i] = A[i].PrevOp_H$, $\Tm_L[i] = A[i].PrevTag_H$, $\Rm_L[i] = A[i].PrevRet_H$, and $s_L = S_H$.
	Step $\sigma$ atomically reads $s := S$, sets $A[i].NextRet := s$, increments $Cnt$, sets $A[i].Seq := Cnt$, $A[i].HelpSeq := Cnt \bmod 2$, applies $S := \phi(s)$, sets $A[i].Help := S$, $A[i].C := 0$, sets $dirtyP := i$, and commits.
	By \Cref{tab:lin_point}, $\sigma$ is \emph{not} the linearization point of $p_i$'s operation: the operation linearizes at the first persist of its record, which $\sigma$ seals. Hence $L' = L$, and the operation is pending-effect from $\sigma$ until that persist; by Lemma \ref{lem:oneVulnerable}, no process reads $S$ in this interval, and Case~R handles a crash occurring in it.
	Since $A[i].C_{H'} = 0$ and $p_i$ now has a pending \FPdFAF{} that has committed without its record being persisted, the lemma requires
		$\Am_{L'}[i] = A[i].PrevOp_{H'}$, $\Tm_{L'}[i] = A[i].PrevTag_{H'}$, $\Rm_{L'}[i] = A[i].PrevRet_{H'}$
		under the fifth clause of the invariant, together with the suspension of the global clause for the duration of the pending effect, which holds by its statement.
	Step $\sigma$ does not modify $A[i].PrevOp$, $A[i].PrevTag$, or $A[i].PrevRet$, so the fifth clause follows from the induction hypothesis.
	Thus, the lemma holds.

	\noindent\underline{Case~E2:} $\sigma$ is the first persist of $A[i]$ after a successful \FPdFAF{} commit by $p_i$, in the same crash-free interval -- at line \ref{txn_phi:persist_fp}, at a helper's line \ref{txn_phi:persist_sp1} or line \ref{txn_phi:sp_persist}, or a system flush of $A[i]$.
	By \Cref{tab:lin_point}, $\sigma$ is the linearization point of $p_i$'s current \dFAF{} operation, and so $L'$ extends $L$ by this one operation; this holds regardless of whether the transition is trivial ($\phi(s) = s$) or not.
	The induction hypothesis (fifth clause, established in Case~E1) states that
		$\Am_L[i] = A[i].PrevOp_H$, $\Tm_L[i] = A[i].PrevTag_H$, $\Rm_L[i] = A[i].PrevRet_H$,
		and the global clause is suspended, with $S_H^V = \phi(s_L)$: the commit of Case~E1 set $S := \phi(s)$ where $s = s_L$ was the value of $S$ at the commit, and by Lemma \ref{lem:oneVulnerable} no process has modified $S$ since.
	Since $A[i].C_{H'} = 0$ and the record is now persisted, the lemma requires
		$\Am_{L'}[i] = A[i].NextOp_{H'}$, $\Tm_{L'}[i] = A[i].NextTag_{H'}$, $\Rm_{L'}[i] = A[i].NextRet_{H'}$, and $s_{L'} = S_{H'}^V$
		under the first clause of the invariant.
	The committed transaction ensured $A[i].NextRet_{H'} = s$, and the wrapper's earlier execution of line \ref{txn_phi:nxop} and line \ref{txn_phi:nxtag} ensured $A[i].NextOp_{H'} = \phi$ (the operation signature) and $A[i].NextTag_{H'} = tag$ (the tag argument).
	By the linearization point defined in \Cref{tab:lin_point} and the definition of the UDSS state transition function $\bar\delta$ applied to the linearized operation, $\Am_{L'}[i] = \phi = A[i].NextOp_{H'}$, $\Tm_{L'}[i] = tag = A[i].NextTag_{H'}$, and $\Rm_{L'}[i] = s_L = s = A[i].NextRet_{H'}$.
	Finally, $s_{L'} = \phi(s_L) = S_H^V = S_{H'}^V$, since $\sigma$ modifies no volatile variable; the global clause is thereby restored, as its statement requires at the linearization point.
	Thus, the lemma holds.

	\noindent\underline{Case~F:} $\sigma$ updates $A[i].NextRet$ at line \ref{txn_phi:nxret2} of \SPdFAF.
	Then $A[i].C_H = 2$ by $p_i$'s earlier execution of line \ref{txn_phi:C2}.
	The induction hypothesis states that
		$\Am_L[i] = A[i].PrevOp_H$, $\Tm_L[i] = A[i].PrevTag_H$, $\Rm_L[i] = A[i].PrevRet_H$, and $s_L = S_H$.
	The lemma requires the same equalities since $A[i].C_{H'} = 2$.
	The lemma follows from the induction hypothesis since $\sigma$ maintains $L' = L$, does not change $A[i].C$, and modifies only $A[i].NextRet$, which is not referenced by the second clause of the invariant.

	\noindent\underline{Case~G:} $\sigma$ assigns $A[i].C = 3$ at line \ref{txn_phi:C3} of \SPdFAF.
	Then $A[i].C_H = 2$ by $p_i$'s earlier execution of line \ref{txn_phi:C2}, since none of the \FPdFAF{} attempts on $p_i$'s current \dFAF{} call committed (otherwise $p_i$ would have returned at line \ref{phi:dfaf_fast_ret} without reaching \SPdFAF{}).
	The induction hypothesis states that
		$\Am_L[i] = A[i].PrevOp_H$, $\Tm_L[i] = A[i].PrevTag_H$, $\Rm_L[i] = A[i].PrevRet_H$, and $s_L = S_H$.
	The lemma requires
		$\Am_{L'}[i] = A[i].PrevOp_{H'}$, $\Tm_{L'}[i] = A[i].PrevTag_{H'}$, $\Rm_{L'}[i] = A[i].PrevRet_{H'}$, and $s_{L'} = S_{H'}$
		since $A[i].C_{H'} = 3$ and since $p_i$ has not yet applied a state transition to $S$ at line \ref{txn_phi:setS2} in the \SPdFAF{} call where $\sigma$ established $A[i].C = 3$.
	The lemma follows from the induction hypothesis since $\sigma$ maintains $L' = L$ and does not affect any variable other than $A[i].C$.

	\noindent\underline{Case~H:} $\sigma$ updates $A[i].HelpSeq$, $A[i].Help$, or $Cnt$ at line \ref{txn_phi:helpSeq_set2}, line \ref{txn_phi:helpS2}, or line \ref{txn_phi:cnt_inc2} of \SPdFAF{}, or seals the record by updating $A[i].Seq$ at line \ref{txn_phi:seq_set2}.
	Then $A[i].C_H = 3$ by $p_i$'s earlier execution of line \ref{txn_phi:C3}, and $p_i$'s current \SPdFAF{} operation has not linearized: its record is sealed only by the write at line \ref{txn_phi:seq_set2} -- which is at most what $\sigma$ performs -- and no flush of $A[i]$ has followed the seal, since $\sigma$ itself is not a flush.
	The induction hypothesis (fourth clause) states that
		$\Am_L[i] = A[i].PrevOp_H$, $\Tm_L[i] = A[i].PrevTag_H$, and $\Rm_L[i] = A[i].PrevRet_H$.
	The lemma requires the same equalities at the end of $H'$ under the fourth clause; if $p_i$ has already applied its effect at line \ref{txn_phi:setS2} (possible only when $\sigma$ is the seal), the global clause is suspended by its statement, and otherwise $s_L = S_H = S_{H'}$ since $\sigma$ does not write $S$.
	The lemma follows from the induction hypothesis since $\sigma$ maintains $L' = L$ and does not affect any variable referenced by the fourth clause.

	\noindent\underline{Case~I:} $\sigma$ updates $ckS$ or $ckCnt$ at line \ref{txn_phi:ck_setS} or line \ref{txn_phi:ck_setCnt} of \resolve, or clears $dirtyP$ at line \ref{txn_phi:clearDirtyP}, line \ref{txn_phi:clearDirtyP_sp}, or line \ref{txn_phi:clearDirtyP_r}.
	None of these variables is referenced by any clause of the invariant, $\sigma$ modifies no other variable, and $\sigma$ maintains $L' = L$; the lemma follows directly from the induction hypothesis.
	(The values written to the checkpoint are characterized by Lemma \ref{lem:setS}, and the role of $dirtyP$ in the synchronization of the two paths is captured by Lemma \ref{lem:oneVulnerable}.)

	\noindent\underline{Case~J1:} $\sigma$ applies a state transition to $S$ at line \ref{txn_phi:setS2} of \SPdFAF.
	$A[i].C_H = 3$ holds by $p_i$'s earlier execution of line \ref{txn_phi:C3}.
	By \Cref{tab:lin_point}, $\sigma$ is \emph{not} the linearization point of $p_i$'s operation: the operation linearizes at the first persist of its record, which is sealed at line \ref{txn_phi:seq_set2} after $\sigma$. Hence $L' = L$, and the operation is pending-effect from $\sigma$ until that persist; by Lemma \ref{lem:oneVulnerable}, no process reads $S$ in this interval, and Case~R handles a crash occurring in it.
	The induction hypothesis (fourth clause) states that
		$\Am_L[i] = A[i].PrevOp_H$, $\Tm_L[i] = A[i].PrevTag_H$, $\Rm_L[i] = A[i].PrevRet_H$, and $s_L = S_H$.
	Since $A[i].C_{H'} = 3$ and the operation has not linearized, the lemma requires the same three equalities under the fourth clause, together with the suspension of the global clause for the duration of the pending effect, which holds by its statement.
	Step $\sigma$ modifies only $S$, so the lemma follows from the induction hypothesis.

	\noindent\underline{Case~J2:} $\sigma$ is the first persist of $A[i]$ after the seal at line \ref{txn_phi:seq_set2} of a \SPdFAF{} call by $p_i$, in the same crash-free interval -- at line \ref{txn_phi:persist_sp2}, or a system flush of $A[i]$.
	By \Cref{tab:lin_point}, $\sigma$ is the linearization point of $p_i$'s current \dFAF{} operation, and so $L'$ extends $L$ by this one operation, regardless of whether the transition is trivial.
	The induction hypothesis (fourth clause) states that
		$\Am_L[i] = A[i].PrevOp_H$, $\Tm_L[i] = A[i].PrevTag_H$, $\Rm_L[i] = A[i].PrevRet_H$,
		and the global clause is suspended, with $S_H^V = \phi(s_L)$: $p_i$ applied its effect at line \ref{txn_phi:setS2} (Case~J1) to the value it read at line \ref{txn_phi:readS2}, and $p_i$ holds $RM$ with $anySlow = \KWTrue$ from before that read until after $\sigma$, so by Lemma \ref{lem:oneVulnerable} no other operation applies a transition in between and the value read equals $s_L$.
	Since $A[i].C_{H'} = 3$ and the operation has now linearized, the lemma requires
		$\Am_{L'}[i] = A[i].NextOp_{H'}$, $\Tm_{L'}[i] = A[i].NextTag_{H'}$, $\Rm_{L'}[i] = A[i].NextRet_{H'}$, and $s_{L'} = S_{H'}^V$
		under the third clause of the invariant.
	It follows from $p_i$'s earlier execution of line \ref{txn_phi:nxop}, line \ref{txn_phi:nxtag}, and line \ref{txn_phi:nxret2} that $A[i].NextOp_{H'} = \phi$, $A[i].NextTag_{H'} = tag$, and $A[i].NextRet_{H'} = s_L$, the value $p_i$ read from $S$ at line \ref{txn_phi:readS2}.
	By the UDSS state transition function $\bar\delta$ applied at the linearization point, $\Am_{L'}[i] = \phi$, $\Tm_{L'}[i] = tag$, and $\Rm_{L'}[i] = s_L = A[i].NextRet_{H'}$.
	Finally, $s_{L'} = \phi(s_L) = S_H^V = S_{H'}^V$, since $\sigma$ modifies no volatile variable; the global clause is thereby restored, as its statement requires at the linearization point (in the trivial case $\phi(s_L) = s_L$ and $S$ was unchanged by the effect, as required).
	Thus, the lemma holds.

	\noindent\underline{Case~K:} $\sigma$ assigns $A[i].C = 0$ at line \ref{txn_phi:C0} of \dFAF{} immediately after $p_i$'s call to \SPdFAF{} returned.
	Since the wrapper reaches line \ref{txn_phi:C0} only after \SPdFAF{} returns at line \ref{txn_phi:sp_return}, which happens only after the persist at line \ref{txn_phi:persist_sp2}, $p_i$'s operation has linearized (Case~J2) prior to $\sigma$. Hence $A[i].C_H = 3$ holds with the operation linearized, and the induction hypothesis (third clause) states that
		$\Am_L[i] = A[i].NextOp_H$, $\Tm_L[i] = A[i].NextTag_H$, $\Rm_L[i] = A[i].NextRet_H$, and $s_L = S_H$.
	Since $A[i].C_{H'} = 0$, the lemma requires the same equalities under the first clause, which likewise prescribes $Next{*}$.
	The lemma follows from the induction hypothesis since $\sigma$ maintains $L' = L$ and does not affect any variable other than $A[i].C$.
	Thus, the lemma holds.

	\noindent\underline{Case~L:} $\sigma$ assigns $A[i].C = 0$ at line \ref{txn_phi:Cr1} of \resolve.
	Then $A[i].C_H = 1$ holds by $p_i$'s earlier execution of line \ref{txn_phi:case1} and branch to line \ref{txn_phi:Cr1}.
	The induction hypothesis states that
		$\Am_L[i] = A[i].NextOp_H$, $\Tm_L[i] = A[i].NextTag_H$, $\Rm_L[i] = A[i].NextRet_H$, and $s_L = S_H$.
	Since $A[i].C_{H'} = 0$, the lemma requires the same equalities at the end of $H'$.
	The lemma follows from the induction hypothesis since $\sigma$ maintains $L' = L$ and does not affect any variable other than $A[i].C$.

	\noindent\underline{Case~M:} $\sigma$ updates $A[i].NextOp$, $A[i].NextTag$, or $A[i].NextRet$ at line \ref{txn_phi:case2op} - line \ref{txn_phi:case2ret} of \resolve.
	Then $A[i].C_H = 2$ holds by $p_i$'s earlier execution of line \ref{txn_phi:case2} and branch to line \ref{txn_phi:case2op}.
	The induction hypothesis states that
		$\Am_L[i] = A[i].PrevOp_H$, $\Tm_L[i] = A[i].PrevTag_H$, $\Rm_L[i] = A[i].PrevRet_H$, and $s_L = S_H$.
	Since $A[i].C_{H'} = 2$, the lemma requires the same equalities at the end of $H'$.
	The lemma follows from the induction hypothesis since $\sigma$ maintains $L' = L$ and does not modify $S$, $A[i].PrevOp$, $A[i].PrevTag$, or $A[i].PrevRet$.

	\noindent\underline{Case~N:} $\sigma$ assigns $A[i].C = 0$ at line \ref{txn_phi:Cr2} of \resolve.
	Then $A[i].C_H = 2$ holds by $p_i$'s earlier execution of line \ref{txn_phi:case2} and branch to line \ref{txn_phi:case2op}.
	The induction hypothesis states that
		$\Am_L[i] = A[i].PrevOp_H$, $\Tm_L[i] = A[i].PrevTag_H$, $\Rm_L[i] = A[i].PrevRet_H$, and $s_L = S_H$.
	Since $A[i].C_{H'} = 0$, the lemma requires
		$\Am_{L'}[i] = A[i].NextOp_{H'}$, $\Tm_{L'}[i] = A[i].NextTag_{H'}$, $\Rm_{L'}[i] = A[i].NextRet_{H'}$, and $s_{L'} = S_{H'}$.
	The lemma follows from the induction hypothesis since $\sigma$ maintains $L' = L$ and does not modify $S$, and from $p_i$'s earlier execution of line \ref{txn_phi:case2op} - line \ref{txn_phi:case2ret}, where $p_i$ restored $A[i].NextOp$, $A[i].NextTag$, and $A[i].NextRet$ from $A[i].PrevOp$, $A[i].PrevTag$, and $A[i].PrevRet$, respectively.

	\noindent\underline{Case~O:} $\sigma$ updates $A[i].NextOp$, $A[i].NextTag$, or $A[i].NextRet$ at line \ref{txn_phi:case3op} - line \ref{txn_phi:case3ret} of \resolve.
	Then $A[i].C_H = 3$ holds by $p_i$'s earlier execution of line \ref{txn_phi:case3} and branch to line \ref{txn_phi:ifCmp}, and the test at line \ref{txn_phi:ifCmp} evaluated to true, so $A[i].Seq_H = A[i].PrevSeq_H$ holds at the end of $H$.
	Since $A[i].C = 3$ only while $p_i$ is executing \SPdFAF{}, and $p_i$ is currently executing \resolve{}, the value $A[i].C_H = 3$ was recovered from persistent memory after a crash that interrupted $p_i$'s most recent \SPdFAF{}; thus $A[i]_H$ equals the last snapshot of $p_i$'s record flushed before that crash, taken after the write $A[i].C := 3$ at line \ref{txn_phi:C3}, and it contains that \dFAF{} call's value of $A[i].PrevSeq$ (written at line \ref{txn_phi:prseq} of the wrapper).
	$A[i].Seq$ is updated only inside a successful \FPdFAF{} commit (which sets $A[i].C := 0$ in the same transaction, contradicting the snapshot's $A[i].C = 3$) or at line \ref{txn_phi:seq_set2} of \SPdFAF{}; therefore $A[i].Seq_H = A[i].PrevSeq_H$ means that no snapshot taken at or after the write to $A[i].Seq$ at line \ref{txn_phi:seq_set2} of the interrupted \SPdFAF{} reached persistent memory, i.e., the record of the interrupted operation was never persisted.
	Consequently the operation never linearized (\Cref{tab:lin_point}): if it applied its effect at line \ref{txn_phi:setS2} before the crash, it was still pending-effect at the crash -- unobserved, by Lemma \ref{lem:oneVulnerable} -- and never entered the linearization (Case~R).
	Under the fourth clause of the invariant, the induction hypothesis states that
		$\Am_L[i] = A[i].PrevOp_H$, $\Tm_L[i] = A[i].PrevTag_H$, $\Rm_L[i] = A[i].PrevRet_H$, and $s_L = S_H$.
	Since $A[i].C_{H'} = 3$ and the operation remains unlinearized, the lemma requires the same equalities at the end of $H'$.
	The lemma follows from the induction hypothesis since $\sigma$ maintains $L' = L$ and does not affect any variable other than $A[i].NextOp$, $A[i].NextTag$, and $A[i].NextRet$, none of which appear in the fourth clause.

	\noindent\underline{Case~P:} $\sigma$ assigns $A[i].C = 0$ at line \ref{txn_phi:Cr3} of \resolve.
	Then $A[i].C_H = 3$ holds by $p_i$'s earlier execution of line \ref{txn_phi:case3} and branch to line \ref{txn_phi:ifCmp}, and as in Case~O, $A[i]_H$ is the last persisted snapshot of $p_i$'s record, taken after the write $A[i].C := 3$ at line \ref{txn_phi:C3} of the \SPdFAF{} interrupted by the preceding crash.
	Since $A[i].C_{H'} = 0$, the lemma requires
		$\Am_{L'}[i] = A[i].NextOp_{H'}$, $\Tm_{L'}[i] = A[i].NextTag_{H'}$, $\Rm_{L'}[i] = A[i].NextRet_{H'}$, and $s_{L'} = S_{H'}$
		under the first clause of the invariant.

	\noindent\underline{Subcase~P1:} $A[i].Seq_H \neq A[i].PrevSeq_H$, i.e., the record of the interrupted \SPdFAF{} was sealed and persisted before the crash.
	By \Cref{tab:lin_point}, the operation linearized before the crash, at the first flush of its sealed record (Case~J2), and it took effect.
	The induction hypothesis (third clause of the invariant) states that
		$\Am_L[i] = A[i].NextOp_H$, $\Tm_L[i] = A[i].NextTag_H$, $\Rm_L[i] = A[i].NextRet_H$, and $s_L = S_H$.
	Since $A[i].Seq_H \neq A[i].PrevSeq_H$, the test at line \ref{txn_phi:ifCmp} evaluated to false, so $p_i$ did not execute line \ref{txn_phi:case3op} - line \ref{txn_phi:case3ret}, and $\sigma$ merely resets $A[i].C$ to $0$ without modifying $Next{*}$.
	The lemma follows from the induction hypothesis since $\sigma$ maintains $L' = L$, does not write $S$, and the first clause prescribes the same equalities as the third.

	\noindent\underline{Subcase~P2:} $A[i].Seq_H = A[i].PrevSeq_H$, i.e., the record of the interrupted \SPdFAF{} was never persisted and, as established in Case~O, the operation never linearized and does not take effect.
	Since the test at line \ref{txn_phi:ifCmp} evaluated to true, $p_i$ executed line \ref{txn_phi:case3op} - line \ref{txn_phi:case3ret} prior to reaching line \ref{txn_phi:Cr3} (Case~O), copying $A[i].PrevOp$, $A[i].PrevTag$, and $A[i].PrevRet$ to $A[i].NextOp$, $A[i].NextTag$, and $A[i].NextRet$, respectively.
	The induction hypothesis (fourth clause of the invariant) states that
		$\Am_L[i] = A[i].PrevOp_H$, $\Tm_L[i] = A[i].PrevTag_H$, $\Rm_L[i] = A[i].PrevRet_H$, and $s_L = S_H$.
	Since $\sigma$ maintains $L' = L$, does not write $S$, and $p_i$'s earlier restoration ensures $A[i].NextOp_{H'} = A[i].PrevOp_{H'} = A[i].PrevOp_H = \Am_L[i] = \Am_{L'}[i]$, and similarly for $NextTag$ and $NextRet$, the first clause holds at the end of $H'$, and the lemma follows.

	\noindent\underline{Case~Q:} $\sigma$ updates $S$ at line \ref{txn_phi:rgi_setS}, line \ref{txn_phi:rgi_setS2}, or line \ref{txn_phi:rgi_setS_ck} of \resolve, executed by some process $q$ in the global-resolution block.
	By Lemma \ref{lem:globalResolved}, and since $globalResolved$ is true throughout the first session, this block runs at most once in every session other than the first, in the first \resolve{} to enter the critical section of $RM$ after the crash that started the session, and never in the first session; and by Assumption~\ref{ass:rme2det} and mutual exclusion of $RM$ no other process applies a shared-variable update between that crash and the completion of this \resolve{} call.
	Let $t_0$ be the most recent recovery point preceding $\sigma$, let $t$ be the first crash after $t_0$, let $c$ be the value of $Cnt$ at $t_0$, which equals $ckCnt^P$ at $t$, and let $m \ge c$ be the largest persisted sequence number at $t$.
	No \dFAF{} call is invoked between $t$ and $\sigma$, because no recovery point lies in this interval; hence, by Lemma~\ref{lem:setS} and its treatment of interrupted recoveries, no record changes between $t$ and $\sigma$, $m$ is also the largest persisted sequence number at every crash between $t$ and $\sigma$, and $\sigma$ sets $S$ to $S_m$.
	If $m > c$, the operation $op_m$ that performed the transition with sequence number $m$ linearized before $t$: its sealed record is persisted, the first flush of a sealed record follows the seal, and the seal follows the operation's write to $S$ (line \ref{txn_phi:setS2}, or the \FPdFAF{} commit); hence $op_m$'s linearization point (Case~E2 or Case~J2) lies before $t$.
	Consequently $op_m \in L$ already, and $s_L = S_m$: the transition with sequence number $m$ is the last one in $L$, since any operation with a later effect was pending-effect at $t$ and never entered the linearization (Case~R), no \dFAF{} operation linearizes between $t$ and $\sigma$, and the operations that linearized before $t_0$ precede in $L$ those of the transitions applied after $t_0$.
	If $m = c$, no record sealed between $t_0$ and $t$ was persisted, so no \dFAF{} operation has linearized since $t_0$ (Case~R); hence $s_L$ equals the abstract state at $t_0$, which by Case~S for $t_0$ (or by initialization, if $t_0$ is the start of the execution) equals $S_c = S_m$.
	In either case, step $\sigma$ merely rewrites the volatile copy of $S$, which the crash reset to a possibly stale persisted value, back to $s_L$; hence $L' = L$, no per-process clause is affected, and $S_{H'}^V = S_m = s_{L'}$, which re-establishes the agreement between $S^V$ and $s$ ahead of line \ref{txn_phi:persist_resolve} (Case~S).
	Which line $\sigma$ executes depends on the checkpoint that is persisted at the crash immediately preceding $\sigma$. If no persisted record exceeds $ckCnt^P$ at that crash -- because $m = c$, or because an interrupted recovery had already advanced the persisted checkpoint to $\bg{S_m, m}$ -- then $\sigma$ is at line \ref{txn_phi:rgi_setS_ck} and installs $ckS = S_m$. Otherwise the parity check at line \ref{txn_phi:rgi_helpseq_check} may pass, with $\sigma$ at line \ref{txn_phi:rgi_setS} assigning $S := A[j^{*}].Help = S_m$ by Lemma \ref{lem:HelpSeq}, or fail, with $\sigma$ at line \ref{txn_phi:rgi_setS2} assigning $S := A[j^{*}].NextRet = S_m$ as shown in the proof of Lemma \ref{lem:setS}; the latter arises when the persisted record of $p_{j^{*}}$ contains the partially persisted prefix of a subsequent \SPdFAF{} attempt that never linearized.
	Thus, the lemma holds.

	\noindent\underline{Case~R:} $\sigma$ is a crash step.
	After $\sigma$, every process loses its private state, and the volatile copy of every shared variable is reset to its persisted copy, so that $var^V = var^P$ holds for every variable $var$ (assumption (I) of the memory model).
	By the recovery assumption of \Cref{sec:model} together with Assumption \ref{ass:rme2det}, the first operation of every process after $\sigma$ is a \resolve{} call, the first of these calls to acquire $RM$ runs the global-recovery part to completion before any other process accesses the shared variables of the object, and no interrupted operation is ever resumed: a process whose operation was interrupted may only invoke fresh operations after recovery.

	First, $L' = L$: no operation linearizes at a crash step, and by \Cref{tab:lin_point} the at most one pending-effect operation (Lemma \ref{lem:oneVulnerable}) -- one that applied its effect to $S$ without its record having been persisted -- never enters the linearization.
	Its erasure is harmless: it produced no response, since every operation's linearization point precedes its response step (\Cref{tab:lin_point}), and by Lemma \ref{lem:oneVulnerable} no process read $S$ between its effect and $\sigma$, so no operation of $L'$ depends on it.
	Interrupted operations that never applied an effect, and interrupted \resolve{} calls, likewise never entered $L$; strict linearizability permits every such interrupted operation to take no effect.
	The global clause of the invariant is exempt from $\sigma$ onward; it is re-established at line \ref{txn_phi:persist_resolve} of the first subsequent \resolve{} (Case~S), whose writes to $S$ are covered by Case~Q.

	It remains to verify the per-process clauses at the end of $H'$.
	Fix a process $p_i$ and let $t_f$ be the time of the most recent flush of the cache line holding $A[i]$ before $\sigma$ (or the start of the execution if no such flush exists).
	Since all fields of $A[i]$ reside on a single cache line, $A[i]_{H'}$ equals the internally consistent point-in-time snapshot of $p_i$'s record taken at $t_f$, and by the induction hypothesis applied to the prefix of $H$ ending at $t_f$, the invariant held at $t_f$.
	Observe also that no operation by $p_i$ linearized after $t_f$: an operation of $p_i$ linearizes only at a flush of $A[i]$, and no such flush occurred after $t_f$ by the choice of $t_f$; in particular no operation by $p_i$ responded after $t_f$ either, since responses follow linearization points.
	Hence $\Am_{L'}[i] = \Am_{L_{t_f}}[i]$ (and similarly for $\Tm$ and $\Rm$).
	We now verify the clauses by cases on the snapshot's checkpoint value $A[i].C_{H'}$.

	If $A[i].C_{H'} \in \{0, 1, 2\}$, then the same checkpoint value was current at $t_f$, and the corresponding clause of the invariant held at $t_f$ over the very field values contained in the snapshot ($Next{*}$ for $C \in \{0, 1\}$, $Prev{*}$ for $C = 2$).
	A subtlety arises only for $C_{H'} = 0$: at $t_f$, either the first clause held (quiescent process) or the fifth (a pending \FPdFAF{} that had committed without its record being persisted); in the latter case the snapshot cannot contain the committed transaction's writes, which reach the record only through a flush of $A[i]$ postdating $t_f$, so the snapshot's $C = 0$ and $Next{*}$ stem from $p_i$'s previous operation, the first clause held at $t_f$ over these fields, and the pending \FPdFAF{} -- absent from $L'$ -- does not disturb $\Am_{L'}[i] = \Am_{L_{t_f}}[i]$.
	Hence the clause holds at the end of $H'$.

	If $A[i].C_{H'} = 3$, the snapshot was taken during a \SPdFAF{} call by $p_i$, after the write at line \ref{txn_phi:C3}, and it contains the values of $A[i].Prev{*}$ and $A[i].PrevSeq$ written in the wrapper of the same \dFAF{} call, as well as $A[i].NextOp = \phi$, $A[i].NextTag = tag$, and the value of $A[i].NextRet$ written at line \ref{txn_phi:nxret2}.
	There are two subcases.
	If $A[i].Seq_{H'} = A[i].PrevSeq_{H'}$, the snapshot precedes the seal at line \ref{txn_phi:seq_set2}, so the record of this \SPdFAF{} was never persisted and the operation never linearized; it is absent from $L'$, whether or not it applied its effect at line \ref{txn_phi:setS2} before $\sigma$.
	At $t_f$ the operation had not linearized, so the fourth clause held at $t_f$: $\Am_{L_{t_f}}[i] = A[i].PrevOp_{H'}$, and similarly for the other two components; since the operation is absent from $L'$, the fourth clause holds at the end of $H'$.
	If $A[i].Seq_{H'} \neq A[i].PrevSeq_{H'}$, the snapshot was taken at or after the seal, so the record of this \SPdFAF{} is persisted and the operation linearized -- at $t_f$ itself if $t_f$ was the first flush after the seal, and at an earlier flush otherwise; in either case its linearization point lies before $\sigma$, and the operation belongs to $L$ and to $L'$.
	Its linearization set $\Am[i] = \phi$, $\Tm[i] = tag$, and $\Rm[i] = A[i].NextRet$ (Case~J2), matching the snapshot's $Next{*}$ fields, so the third clause holds at the end of $H'$.
	Thus the per-process clauses hold for every process at the end of $H'$, which completes Case~R.

	\noindent\underline{Case~S:} $\sigma$ is the persist instruction at line \ref{txn_phi:persist_resolve}, executed in the global-resolution block of the first \resolve{} call following a crash; $\sigma$ is the recovery point of the new session.
	Persist instructions do not modify volatile state, so every per-process clause is unaffected and $L' = L$.
	The purpose of this case is to re-establish the global clause of the invariant, which has been exempt since the first crash after the previous recovery point.
	Let $t_0$ be the previous recovery point, let $t$ be the first crash after $t_0$, let $c$ be the value of $Cnt$ at $t_0$, which equals $ckCnt^P$ at $t$, and let $m \ge c$ be the largest persisted sequence number at $t$.
	By Lemma \ref{lem:setS} and Lemma \ref{lem:seq_cnt}, which cover recoveries interrupted by further crashes between $t$ and $\sigma$, at $\sigma$, $S^V = ckS^V = ckS^P = S_m$ and $Cnt^V = ckCnt^V = ckCnt^P = m$.
	It remains to show that $s_{L'} = S_m$.
	By Case~S for $t_0$ (or by initialization, if $t_0$ is the start of the execution), the abstract state at $t_0$ was $S_c$.
	Between $t_0$ and $t$, records are persisted in transition order: by Lemma \ref{lem:oneVulnerable}, the effect of the transition with sequence number $u + 1$ is applied only after the record of the transition with sequence number $u$ has been persisted, so the transitions whose sealed records were persisted before $t$ are exactly those with sequence numbers $c+1, \ldots, m$ (Lemma~\ref{lem:setS}).
	By Case~R, no operation whose record was unpersisted at $t$ ever entered the linearization, and every operation of the transitions $c+1, \ldots, m$ linearized before $t$, at the first flush of its sealed record; moreover, no \dFAF{} operation linearizes between $t$ and $\sigma$, since \dFAF{} is not invoked between a crash and the next recovery point.
	Hence at the end of $H'$ the linearization contains, beyond the operations linearized by $t_0$, precisely the operations of the transitions $c+1, \ldots, m$ (together with completed \resolve{} calls, which do not change the abstract state), so $s_{L'} = S_m = S^V = ckS^P$, and the global clause is re-established from $\sigma$ until the next crash step, as required.
	Thus, the lemma holds.

	This concludes the case analysis and the proof of Lemma \ref{lem:state_invariant}.

    \end{proof}

	With Lemma \ref{lem:state_invariant} in hand, we now show that the linearization $\mathcal{L}$ defined by \Cref{tab:lin_point} is a legal history of the UDSS.

	\textbf{Correctness of \dFAF{}.}
	Consider any complete \dFAF{} call by $p_i$ with response $r$. Per \Cref{tab:lin_point}, this call linearizes at the first persist of its record: after the \FPdFAF{} commit of the first attempt that returned a value other than $\bot$ (Case~E2), or after the seal inside the \SPdFAF{} that the wrapper invoked after $RETRY\_MAX + 1$ failed fast-path attempts (Case~J2), covering trivial and nontrivial transitions alike.
	In both cases, the response $r$ returned at line \ref{phi:dfaf_fast_ret} or line \ref{phi:dfaf_slow_ret} is the value $p_i$ read from $S$ -- inside the committing transaction at line \ref{txn_phi:readS}, or at line \ref{txn_phi:readS2} of \SPdFAF{} -- and the proofs of Cases~E2 and~J2 established that this value equals $s_L$, the abstract state immediately before the operation in $\mathcal{L}$, since no other operation applies a transition between the read and the linearization point ($dirtyP$ for the fast path; $RM$ and $anySlow = \KWTrue$ for the slow path).
	By the UDSS, the response of a detectable-op invocation of $\phi$ in abstract state $s_L$ is exactly $\rho(s_L, \phi, p_i) = s_L$, so $r = s_L$, and the response is correct.
	Furthermore, every \dFAF{} invocation that takes effect updates the abstract state from $s_L$ to $\phi(s_L)$ at its linearization point, exactly matching the action of $\sigma$ in Cases~E2 and~J2 (with $S$ unchanged in the trivial case as required).
	A \dFAF{} call interrupted by a crash produces no response, so there is no response to validate: per \Cref{tab:lin_point} it either linearized before the crash (its sealed record was persisted) or does not take effect at all.

	\textbf{Correctness of \resolve{}.}
	Per \Cref{tab:lin_point}, a completed \resolve{} call by $p_i$ linearizes at its final read of $A[i]$ at line \ref{txn_phi:resret} and does not modify the abstract state.
	A completed \resolve{} enforces $A[i].C = 0$ by line \ref{txn_phi:resret}: if $A[i].C$ was nonzero when the case analysis began, it was reset at line \ref{txn_phi:Cr1}, line \ref{txn_phi:Cr2}, or line \ref{txn_phi:Cr3} (Cases~L, N, and~P, respectively), and otherwise it was 0 already.
	By the first clause of Lemma \ref{lem:state_invariant}, $\Am_L[i] = A[i].NextOp$, $\Tm_L[i] = A[i].NextTag$, and $\Rm_L[i] = A[i].NextRet$ hold at the linearization point, so the returned triplet $\bg{A[i].NextOp, A[i].NextTag, A[i].NextRet}$ equals $\bg{\Am_L[i], \Tm_L[i], \Rm_L[i]}$, exactly the response prescribed by Axiom~3 of the UDSS for \resolve.
	If $p_i$ has never invoked a detectable operation that took effect (i.e., its first \resolve{} call returns $\bg{\bot, \bot, \bot}$), this matches the initial values of $A[i].NextOp = A[i].NextTag = A[i].NextRet = \bot$ and the UDSS's specified return value for that case.

	\textbf{Strict linearizability.}
	By \Cref{tab:lin_point}, every linearization point falls strictly between the invocation and response of its corresponding operation, or between the invocation and a crash failure that interrupts the operation, in real time; no operation is ever linearized during or after recovery.
	Operations interrupted by a crash that do not take effect -- those that never applied an effect, and the unique pending-effect operation whose record was not persisted (Case~R) -- do not appear in $\mathcal{L}$; since none of them produced a response and none of their effects was observed by any process (Lemma \ref{lem:oneVulnerable}), this satisfies the strict \lin{} requirement that interrupted operations either take effect before the crash or not at all.
	Finally, operations linearize in exactly the order in which their records become durable (Lemma \ref{lem:oneVulnerable}), and by Lemma \ref{lem:setS} the state recovered after a crash is the abstract state at the end of $\mathcal{L}$ as of the crash; hence recovery only re-installs values already written by linearized operations and never introduces effects of its own.
	Combining these observations with the legality of $\mathcal{L}$ established by Lemma \ref{lem:state_invariant} concludes the proof.

\end{proof}

\paragraph{The volatile-lock variant.}
The argument above carries over to the volatile-lock variant of \Cref{sec:universal}, in which the recovery procedure runs alone after each crash and performs the per-process step on behalf of every member of $participantSet$ before clearing the set. The recovery procedure plays the role of the first resolver, and mutual exclusion holds trivially because it runs alone; a process outside $participantSet$ has not started an invocation since the previous recovery, so its record needs no repair; and values of $dirtyP$ and $anySlow$ left over from before the crash are harmless, since they can only make fast-path attempts abort until the first slow-path call resets them.

\newpage
\section{Simulating Fetch-And-$\phi$ using Transactions} \label{app:nvhalt}

\begin{figure}[h!]
\AlFnt
	\begin{flushleft}
		\small
		\textbf{Shared variables:}
		\begin{itemize}\remove{[leftmargin=5mm]}
			\item $S$: read/write register, initialized to the designated initial state $s_0$
			\item $Op[1..N]$, $Tag[1..N]$, $Ret[1..N]$: arrays of read/write registers initialized to $\bot$
		\end{itemize}

\end{flushleft}

\SetKwRepeat{Do}{do}{while}
	\removelatexerror
	\begin{procedure}[H]
		\caption{() \protect \dFAF{}($tag$: integer) for process $p_i$}
\FuncSty{BEGIN\_TRANSACTION()}\;
		$s := S$\;  \nllabel{nvhalt:rdS}
		$Op[i] := \phi$\;
		$Tag[i] := tag$\;
		$Ret[i] := s$\;
		\FuncSty{END\_TRANSACTION()}\;
		\Return $s$\; \nllabel{nvhalt:ret}
	\end{procedure}
	
\begin{procedure}[H]
		\caption{() \protect  \resolve{}() for process $p_i$}
		\Return $\bg{Op[i], Tag[i], Ret[i]}$\;
	\end{procedure}
\caption{Strictly linearizable detectable readable Fetch-And-$\phi$ implementation using transactions.} \label{fig:nvhalt}
\end{figure}

\section{Simulating Fetch-And-$\phi$ from PMwCAS} \label{app:pmwcas}
Wang, Levandoski, and Larson present a persistent multi-word Compare-And-Swap (PMwCAS) in \cite{pmwcas}.
We believe this algorithm is strictly linearizable in the system-wide crash failure model due to its use of a centralized recovery procedure.

A multi-word Compare-And-Swap (MwCAS) operation operates on a list of arbitrary memory locations $M_1, \ldots M_k$.
Given a list of comparison values $C_1, \ldots C_k$, it atomically swaps new values $V_1, \ldots, V_k$ into the memory
	locations if and only if $M_i = C_i$ for \emph{all} $1 \leq i \leq k$, and returns a boolean success indicator.
We describe below how a strictly linearizable MwCAS can be used to simulate a strictly linearizable Fetch-And-$\phi$.

\begin{figure}[h!]
\AlFnt
	\begin{flushleft}
		\small
		\textbf{Shared variables:}
		\begin{itemize}\remove{[leftmargin=5mm]}
			\item $S$: read/write register, initialized to the designated initial state $s_0$
			\item $Op[1..N]$, $Tag[1..N]$, $Ret[1..N]$: arrays of read/write registers initialized to $\bot$
		\end{itemize}

\end{flushleft}

\SetKwRepeat{Do}{do}{while}
		\removelatexerror
		\begin{procedure}[H]
			\caption{() \protect \dFAF{}($tag$: integer) for process $p_i$}
\Do{$succ = \False$}{
				$s := S$\;  \nllabel{pmwcas:rdS}
				$s' := \phi(s)$\;  \nllabel{pmwcas:phi}
				$succ :=$ PMwCAS($\&S,\allowbreak \&Op[i],\allowbreak \&Tag[i],\allowbreak \&Ret[i],\allowbreak s,\allowbreak Op[i],\allowbreak Tag[i],\allowbreak Ret[i],\allowbreak s',\allowbreak \phi,\allowbreak tag,\allowbreak s$)\;  \nllabel{pmwcas:cas}
			}
			\Return $s$\; \nllabel{pmwcas:ret}
		\end{procedure}

\begin{procedure}[H]
			\caption{() \protect  \resolve{}() for process $p_i$}
			\Return $\bg{Op[i], Tag[i], Ret[i]}$\;
		\end{procedure}
\caption{Strictly linearizable detectable readable Fetch-And-$\phi$ implementation from PMwCAS.} \label{fig:pmwcas}
\end{figure}

The construction presented in \Cref{fig:pmwcas} linearizes at the first execution of \lref{pmwcas:cas} where
	the PMwCAS operation returns \True.
When this happens, the value of $S$ read at \lref{pmwcas:rdS} matches the value read at \lref{pmwcas:cas},
	and $S$ transitions from $s$ to $s' = \phi(s)$.
The per-process variables $Op[i]$, $Tag[i]$, $Ret[i]$ are updated atomically with this state transition to hold
	the new operation signature $\phi$, the provided $tag$, and the response $s$ that is returned later at \lref{pmwcas:ret}.
The main loop repeats until the PMwCAS operation succeeds, making the construction lock-free assuming that PMwCAS is atomic.

As an example, consider how the algorithm in \Cref{fig:pmwcas} can be instantiated to simulate a Compare-And-Swap (CAS) operation.\footnote{Unconditional RMW operations are even simpler conceptually.}
Suppose that CAS accepts two arguments---the comparison value $cmp$ and the new value $val$---and returns the value fetched.
The function $\phi(s)$ is implicitly parameterized by $cmp$ and $val$; it returns $val$ if $s = cmp$, and $s$ otherwise.
Both successful and unsuccessful CAS operations take effect when a successful PMwCAS occurs at \lref{pmwcas:cas},
	the only difference being whether $s = cmp$ and $S$ is assigned the new value $val$, versus
	$s \neq cmp$ and $S$ is assigned its old value $s$.

The specific case of an unsuccessful CAS can be optimized by first testing $S$ against the comparison value at \lref{pmwcas:rdS},
	and then updating only the per-process variables $Op[i]$, $Tag[i]$, $Ret[i]$ using a PMwCAS operation.
This avoids applying a trivial state transition to $S$, and reduces contention by decreasing the number of memory locations accessed by the PMwCAS.
Alternatively, the algorithm can maintain shadow copies of the three per-process variables, similarly to \cite{detobj},
	and manipulate them using a non-atomic sequence of single-word operations.
This would make the \dFAF operation more efficient still, at the cost of a more complex \resolve. \fi

\newpage
\begin{thebibliography}{10}

\bibitem{sven}
Marcos~K. Aguilera and S.~Fr{\o}lund.
\newblock Strict linearizability and the power of aborting.
\newblock Technical Report HPL-2003-241, Hewlett-Packard Labs, 2003.

\bibitem{audit}
Hagit Attiya, Antonio~Fern{\'a}ndez Anta, Alessia Milani, Alexandre Rapetti,
  and Corentin Travers.
\newblock Auditable shared objects: From registers to synchronization
  primitives.
\newblock In {\em Proc. of the 39th International Symposium on Distributed
  Computing (DISC)}, pages 8:1--8:18, 2025.

\bibitem{tracking}
Hagit Attiya, Ohad Ben{-}Baruch, Panagiota Fatourou, Danny Hendler, and
  Eleftherios Kosmas.
\newblock Tracking in order to recover - detectable recovery of lock-free data
  structures.
\newblock In {\em Proc. of the 32nd ACM Symposium on Parallel Algorithms and
  Architectures (SPAA)}, pages 503--505, 2020.

\bibitem{nesting}
Hagit Attiya, Ohad Ben-Baruch, and Danny Hendler.
\newblock Nesting-safe recoverable linearizability: Modular constructions for
  non-volatile memory.
\newblock In {\em Proc. of the 37th ACM Symposium on Principles of Distributed
  Computing (PODC)}, pages 7--16, 2018.

\bibitem{rlfl}
Hagit Attiya, Panagiota Fatourou, Eleftherios Kosmas, and Yuanhao Wei.
\newblock Recoverable lock-free locks.
\newblock In {\em Proc. of the International Conference on Principles of
  Distributed Systems {(OPODIS)}}, pages 17:1--17:19, 2025.

\bibitem{rdtlock}
Hagit Attiya, Panagiota Fatourou, Eleftherios Kosmas, and Yuanhao Wei.
\newblock Recoverable lock-free locks.
\newblock In {\em Proc. of the 29th International Conference on Principles of
  Distributed Systems (OPODIS)}, pages 17:1--17:24, 2025.

\bibitem{upperlower}
Ohad Ben{-}Baruch, Danny Hendler, and Matan Rusanovsky.
\newblock Upper and lower bounds on the space complexity of detectable objects.
\newblock In {\em Proc. of the 39th ACM Symposium on Principles of Distributed
  Computing (PODC)}, pages 11--20, 2020.

\bibitem{delayfree}
Naama Ben{-}David, Guy~E. Blelloch, Michal Friedman, and Yuanhao Wei.
\newblock Delay-free concurrency on faulty persistent memory.
\newblock In {\em Proc. of the 31st ACM Symposium on Parallel Algorithms and
  Architectures (SPAA)}, pages 253--264, 2019.

\bibitem{lockfreelock}
Naama Ben-David, Guy~E. Blelloch, and Yuanhao Wei.
\newblock Lock-free locks revisited.
\newblock In {\em Proc. of the 27th ACM Symposium on Principles and Practice of
  Parallel Programming (PPoPP)}, pages 278--293, 2022.

\bibitem{berry}
Ryan Berryhill, Wojciech Golab, and Mahesh Tripunitara.
\newblock Robust shared objects for non-volatile main memory.
\newblock In {\em Proc. of the 19th International Conference on Principles of
  Distributed Systems (OPODIS)}, pages 20:1--20:17, 2016.

\bibitem{briggs:sparse}
Preston Briggs and Linda Torczon.
\newblock An efficient representation for sparse sets.
\newblock {\em {ACM} Letters on Programming Languages and Systems},
  2(1-4):59--69, 1993.

\bibitem{cgw:rmermr2}
David Yu~Cheng Chan, George Giakkoupis, and Philipp Woelfel.
\newblock Word-size {RMR} tradeoffs for recoverable mutual exclusion.
\newblock In {\em Proc. of the 42th ACM Symposium on Principles of Distributed
  Computing (PODC)}, pages 79--89, 2023.

\bibitem{cw:rmermr1}
David Yu~Cheng Chan and Philipp Woelfel.
\newblock Tight lower bound for the {RMR} complexity of recoverable mutual
  exclusion.
\newblock In {\em Proc. of the 40th ACM Symposium on Principles of Distributed
  Computing (PODC)}, pages 533--543, 2021.

\bibitem{nvhalt:code}
G.~Coccimiglio, T.~Brown, and S.~Ravi.
\newblock Nv-halt.
\newblock \url{https://gitlab.com/Coccimiglio/ptmbench}, 2022.

\bibitem{cocci25nvhalt}
G.~Coccimiglio, T.~Brown, and S.~Ravi.
\newblock Persistent hytm via fast path fine-grained locking.
\newblock In {\em Proc. of the 37th ACM Symposium on Parallel Algorithms and
  Architectures (SPAA)}, page 413–428, 2025.

\bibitem{logging}
Nachshon Cohen, Michal Friedman, and James~R. Larus.
\newblock Efficient logging in non-volatile memory by exploiting coherency
  protocols.
\newblock {\em Proceedings of the ACM on Programming Languages {(PACMPL)}},
  1({OOPSLA}):67:1--67:24, 2017.

\bibitem{condit}
Jeremy Condit, Edmund~B. Nightingale, Christopher Frost, Engin Ipek,
  Benjamin~C. Lee, Doug Burger, and Derrick Coetzee.
\newblock Better {I/O} through byte-addressable, persistent memory.
\newblock In {\em Proc. of the 22nd {ACM} Symposium on Operating Systems
  Principles (SOSP)}, pages 133--146, 2009.

\bibitem{pmemfaq}
Intel Corporation.
\newblock Persistent memory faq, 2020.
\newblock [last accessed 2/17/2021].
\newblock URL:
  \url{https://software.intel.com/content/www/us/en/develop/articles/persistent-memory-faq.html}.

\bibitem{verifpersist}
John Derrick, Simon Doherty, Brijesh Dongol, Gerhard Schellhorn, and Heike
  Wehrheim.
\newblock Verifying correctness of persistent concurrent data structures: a
  sound and complete method.
\newblock {\em Formal Aspects of Computing}, 33:547--573, 2021.

\bibitem{detobj}
Sahil Dhoked, Ahmed Fahmy, Wojciech Golab, and Neeraj Mittal.
\newblock Rmr-efficient detectable objects for persistent memory and their
  applications.
\newblock In {\em Proc. of the 28th International Conference on Principles of
  Distributed Systems (OPODIS)}, pages 5:1--5:26, 2024.

\bibitem{rme:mod}
Sahil Dhoked, Wojciech Golab, and Neeraj Mittal.
\newblock Modular recoverable mutual exclusion under system-wide failures.
\newblock In {\em Proc. of the 37th International Symposium on Distributed
  Computing (DISC)}, pages 17:1--17:24, 2023.

\bibitem{dhomit:adaptiverme}
Sahil Dhoked and Neeraj Mittal.
\newblock An adaptive approach to recoverable mutual exclusion.
\newblock In {\em Proc. of the 39th ACM Symposium on Principles of Distributed
  Computing (PODC)}, pages 1--10, New York, NY, USA, 2020.
\newblock \href {https://doi.org/10.1145/3382734.3405739}
  {\path{doi:10.1145/3382734.3405739}}.

\bibitem{pathdl}
Emanuele D'Osualdo, Azalea Raad, and Viktor Vafeiadis.
\newblock The path to durable linearizability.
\newblock {\em Proceedings of the {ACM} on Programming Languages}, 7(POPL),
  2023.

\bibitem{illusive}
Ahmed Fahmy, Adrian Jendo, and Wojciech Golab.
\newblock The illusive failure-atomic double-width compare-and-swap.
\newblock In {\em Proc. of the Workshop on Advanced tools, programming
  languages, and PLatforms for Implementing and Evaluating algorithms for
  Distributed systems (ApPLIED)}, pages 12--16, 2024.

\bibitem{combper}
Panagiota Fatourou, Nikolaos~D. Kallimanis, and Eleftherios Kosmas.
\newblock The performance power of software combining in persistence.
\newblock In {\em Proc. of the 27th {ACM} {SIGPLAN} Symposium on Principles and
  Practice of Parallel Programming {(PPoPP)}}, pages 337--352, 2022.

\bibitem{flat:code}
Panagiota Fatourou, Nikolaos~D. Kallimanis, and Eleftherios Kosmas.
\newblock The performance power of software combining in persistence.
\newblock
  \url{https://github.com/ConcurrentDistributedLab/PersistentCombining}, 2022.

\bibitem{fhmp2017detect}
Michal Friedman, Maurice Herlihy, Virendra~J. Marathe, and Erez Petrank.
\newblock Brief announcement: {A} persistent lock-free queue for non-volatile
  memory.
\newblock In {\em Proc. of the 31st International Symposium on Distributed
  Computing (DISC)}, volume~91, pages 50:1--50:4, 2017.

\bibitem{fhmp18}
Michal Friedman, Maurice Herlihy, Virendra~J. Marathe, and Erez Petrank.
\newblock A persistent lock-free queue for non-volatile memory.
\newblock In {\em Proc. of the 23rd {ACM} {SIGPLAN} Symposium on Principles and
  Practice of Parallel Programming (PPoPP)}, pages 28--40, 2018.

\bibitem{recon}
Wojciech Golab.
\newblock The recoverable consensus hierarchy.
\newblock In {\em Proc. of the 32nd {ACM} Symposium on Parallelism in
  Algorithms and Architectures (SPAA)}, pages 281--291, 2020.

\bibitem{gh:rme2}
Wojciech Golab and Danny Hendler.
\newblock Recoverable mutual exclusion in sub-logarithmic time.
\newblock In {\em Proc. of the 36th ACM Symposium on Principles of Distributed
  Computing (PODC)}, pages 211--220, 2017.

\bibitem{gr:rme}
Wojciech Golab and Aditya Ramaraju.
\newblock Recoverable mutual exclusion.
\newblock In {\em Proc. of the 35th ACM Symposium on Principles of Distributed
  Computing (PODC)}, pages 65--74, 2016.

\bibitem{gr:rme:j}
Wojciech Golab and Aditya Ramaraju.
\newblock Recoverable mutual exclusion.
\newblock {\em Distributed Computing}, 32(6):535--564, 2019.

\bibitem{gkmz:mcas}
Rachid Guerraoui, Alex Kogan, Virendra~J. Marathe, and Igor Zablotchi.
\newblock Efficient multi-word compare and swap.
\newblock In {\em Proc. of the 34th International Symposium on Distributed
  Computing (DISC)}, pages 4:1--4:17, 2020.

\bibitem{robem}
Rachid Guerraoui and Ron~R. Levy.
\newblock Robust emulations of shared memory in a crash-recovery model.
\newblock In {\em Proc. of the 24th International Conference on Distributed
  Computing Systems (ICDCS)}, pages 400--407, 2004.

\bibitem{hw:linear}
M.~Herlihy and J.~M. Wing.
\newblock Linearizability: A correctness condition for concurrent objects.
\newblock {\em ACM Transactions on Programming Languages and Systems},
  12(3):463--492, July 1990.

\bibitem{waitfree}
Maurice Herlihy.
\newblock Wait-free synchronization.
\newblock {\em ACM Transactions on Programming Languages and Systems},
  13(1):124--149, 1991.

\bibitem{durablelin}
Joseph Izraelevitz, Hammurabi Mendes, and Michael~L. Scott.
\newblock Linearizability of persistent memory objects under a
  full-system-crash failure model.
\newblock In {\em Proc. of the 30th International Symposium on Distributed
  Computing (DISC)}, pages 313--327, 2016.

\bibitem{jjj:disc23}
Prasad Jayanti, Siddhartha Jayanti, and Sucharita Jayanti.
\newblock Durable algorithms for writable {LL/SC} and {CAS} with dynamic
  joining.
\newblock In {\em Proc. of the 37th International Symposium on Distributed
  Computing (DISC)}, pages 25:1--25:20, 2023.

\bibitem{jjj:locks}
Prasad Jayanti, Siddhartha Jayanti, and Anup Joshi.
\newblock Constant {RMR} system-wide failure resilient durable locks with
  dynamic joining.
\newblock In {\em Proc. of the 35th ACM Symposium on Parallel Algorithms and
  Architectures (SPAA)}, pages 227--237, 2023.

\bibitem{jjj:sublog}
Prasad Jayanti, Siddhartha~V. Jayanti, and Anup Joshi.
\newblock A recoverable mutex algorithm with sub-logarithmic {RMR} on both {CC}
  and {DSM}.
\newblock In {\em Proc. of the 38th ACM Symposium on Principles of Distributed
  Computing (PODC)}, pages 177--186, 2019.

\bibitem{rdswap}
Tomer~Lev Lehman, Hagit Attiya, and Danny Hendler.
\newblock Recoverable and detectable self-implementations of swap.
\newblock In {\em Proc. of the 27th International Conference on Principles of
  Distributed Systems {(OPODIS)}}, pages 24:1--24:22, 2023.

\bibitem{dss}
Nan Li and Wojciech Golab.
\newblock Detectable sequential specifications for recoverable shared objects.
\newblock In {\em Proc. of the 35th International Symposium on Distributed
  Computing}, volume 209 of {\em DISC}, pages 29:1--29:19, 2021.

\bibitem{mcs}
John~M. Mellor{-}Crummey and Michael~L. Scott.
\newblock Algorithms for scalable synchronization on shared-memory
  multiprocessors.
\newblock {\em ACM Transactions on Computer Systems}, 9(1):21--65, 1991.

\bibitem{dss2}
Mohammad Moridi, Erica Wang, Amelia Cui, and Wojciech~M. Golab.
\newblock A closer look at detectable objects for persistent memory.
\newblock In {\em Proc. of the Workshop on Advanced tools, programming
  languages, and PLatforms for Implementing and Evaluating algorithms for
  Distributed systems (ApPLIED)}, pages 56--64, 2022.

\bibitem{rfdaa}
Liad Nahum, Hagit Attiya, Ohad Ben{-}Baruch, and Danny Hendler.
\newblock Recoverable and detectable fetch{\&}add.
\newblock In {\em Proc. of the 25th International Conference on Principles of
  Distributed Systems {(OPODIS)}}, pages 29:1--29:17, 2021.

\bibitem{wsp}
Dushyanth Narayanan and Orion Hodson.
\newblock Whole-system persistence.
\newblock In {\em Proc. of the 17th International Conference on Architectural
  Support for Programming Languages and Operating Systems (ASPLOS)}, pages
  401--410, 2012.

\bibitem{persistency}
Steven Pelley, Peter~M. Chen, and Thomas~F. Wenisch.
\newblock Memory persistency: Semantics for byte-addressable nonvolatile memory
  technologies.
\newblock {\em {IEEE} Micro}, 35(3):125--131, 2015.

\bibitem{trinquad}
Pedro Ramalhete, Andreia Correia, and Pascal Felber.
\newblock Efficient algorithms for persistent transactional memory.
\newblock In {\em Proc. of the 26th {ACM} {SIGPLAN} Symposium on Principles and
  Practice of Parallel Programming {(PPoPP)}}, pages 1--15, 2021.

\bibitem{pmemprog}
Andy Rudoff.
\newblock Persistent memory programming.
\newblock {\em login Usenix Mag.}, 42(2), 2017.

\bibitem{pmdk}
Andy Rudoff and the Intel PMDK~Team.
\newblock Persistent memory development kit, 2020.
\newblock [last accessed 2/11/2021].
\newblock URL: \url{https://pmem.io/pmdk/}.

\bibitem{rfcomb}
Matan Rusanovsky, Hagit Attiya, Ohad Ben{-}Baruch, Tom Gerby, Danny Hendler,
  and Pedro Ramalhete.
\newblock Flat-combining-based persistent data structures for non-volatile
  memory.
\newblock In {\em Proc. of the 23rd International Symposium on Stabilization,
  Safety, and Security of Distributed Systems {(SSS)}}, pages 505--509, 2021.

\bibitem{second}
Gal Sela and Erez Petrank.
\newblock Durable queues: The second amendment.
\newblock In {\em Proc. of the 33rd ACM Symposium on Parallel Algorithms and
  Architectures (SPAA)}, pages 385--397, 2021.

\bibitem{pmwcas:code}
Tianzheng Wang, Justin Levandoski, and Paul Larson.
\newblock {PMwCAS}: Practical lock-free multi-word compare-and-swap on
  persistent memory.
\newblock \url{https://github.com/microsoft/pmwcas}, 2020.

\bibitem{pmwcas}
Tianzheng Wang, Justin~J. Levandoski, and Per{-}{\AA}ke Larson.
\newblock Easy lock-free indexing in non-volatile memory.
\newblock In {\em Proc. of the 34th {IEEE} International Conference on Data
  Engineering (ICDE)}, pages 461--472, 2018.

\bibitem{flit}
Yuanhao Wei, Naama Ben{-}David, Michal Friedman, Guy~E. Blelloch, and Erez
  Petrank.
\newblock Flit: a library for simple and efficient persistent algorithms.
\newblock In {\em Proc. of the 27th {ACM} {SIGPLAN} Symposium on Principles and
  Practice of Parallel Programming}, PPoPP, pages 309--321, 2022.

\bibitem{lupin}
Zhiting Zhu, Newton Ni, Yibo Huang, Yan Sun, Zhipeng Jia, Nam~Sung Kim, and
  Emmett Witchel.
\newblock Lupin: Tolerating partial failures in a cxl pod.
\newblock In {\em Proc. of the 2nd Workshop on Disruptive Memory Systems
  {(DIMES)}}, pages 41--50, November 2024.

\end{thebibliography}
\end{document}